\PassOptionsToPackage{dvipsnames,table}{xcolor}
\documentclass[a4paper,11pt]{article}
\usepackage[T1]{fontenc}
\usepackage{ae,aecompl}
\usepackage{graphicx}	% Including figure files
\usepackage{amsmath}	% Advanced maths commands
\usepackage{amssymb}	% Extra maths symbols   
\usepackage{subfigure}
\usepackage{tikz}
\usetikzlibrary{arrows.meta,calc,decorations.markings,math,arrows.meta}
\usepackage[backend=bibtex]{biblatex}
\usepackage{hyperref}
\hypersetup{colorlinks=true, citecolor=blue, linkcolor=red, urlcolor=teal}

\title{IceCube candidate neutrino emitter PKS\,1413+135 is gravitationally lensed on pc-scales}
\author{
\parbox{\textwidth}{
    \raggedright
S. Britzen,$^{1}$ M. Zaja\v{c}ek,$^{2,1,3}$ C. Fendt,$^{4}$ H. Best,$^{2}$ F. Jaron,$^{5,1}$ I. N. Pashchenko,$^{6,7}$
T. Pl\v{s}ek,$^{2}$ G. Seidel,$^{4,8}$ A. Tursunov,$^{9,10,1}$
\\
\small $^{1}$Max Planck Institute for Radio Astronomy, Auf dem Hügel 69, 53121 Bonn, Germany\\
\small $^{2}$Department of Theoretical Physics and Astrophysics, Faculty of Science, Masaryk University, Kotlá\v{r}ská 2, 611 37 Brno, Czech Republic\\
\small $^{3}$I. Physikalisches Institut der Universit\"at zu K\"oln, Z\"ulpicher Str. 77, 50937 K\"oln, Germany\\
\small $^{4}$Max Planck Institute for Astronomy, K\"onigstuhl, Heidelberg, Germany\\
\small $^{5}$Department of Geodesy and Geoinformation, TU Wien, Wiedner Hauptstra{\ss}e 8-10, 1040 Vienna, Austria\\
\small $^{6}$Laboratory of Relativistic Astrophysics, Moscow Institute of Physics and Technology, Institutskyy per.~9, Dolgoprudnyy, 141700, Russia\\
\small $^{7}$Lebedev Physical Institute, Leninsky prospekt 53, 119991 Moscow, Russia\\
\small $^{8}$SEIKA Mikrosystemtechnik GmbH, Söllerweg 1, 87487 Wiggensbach, Germany\\
\small $^{9}$Institute of Physics of the Czech Academy of Sciences, Na Slovance 1999/2, Prague 8, Czech Republic\\
\small $^{10}$Research Centre for Theoretical Physics and Astrophysics, Institute of Physics, Silesian University in Opava, CZ-74601 Opava, Czech Republic}}
\date{}

\begin{document}
\maketitle
\begin{abstract}
Several atypical but well-defined dips in the radio light-curve of the BL Lac object J1415+1320 (PKS\,1413+135) have been observed. 
These dips were explained by gravitational milli-lensing by a subhalo condensate or black holes situated within intervening galaxies. 
So far, the redshift of PKS\,1413+135 and its location in or behind an intervening spiral galaxy were unknown. 
We find the jet to be modulated into ring-like shapes at S- and L-band with radii of $22.1 \pm 3.7$\,mas, and 82.3$\pm 9.3$ mas, respectively around the core region of PKS\,1413+135. 
Modeling reveals both radio rings to be caused by strong gravitational lensing by the intervening spiral galaxy ($ 3\times 10^{10} M_\odot$). 
The L-band Einstein ring provides the critical curve for lensing of the radio structure of the BL Lac Object.
PKS\,1413+135 thus lies \textit{behind} the spiral galaxy at a redshift of $z=0.253 \pm 0.001$. The radio core of PKS\,1413+135 is found to lie on both of the rings, and is subject to significant magnification (magnification factor: 10-20). The delensed radio jet is rather straight.
The observed counter-jet components can most likely be identified with lensed images. 
The 1999-2000 dip in flux-density is produced by a sequential drop of flux of the closest (lensed) counter-jet component to the (lensed) core of the BL Lac object, which might have crossed a caustic in 1999-2000. We find an indication for jet precession based on precession-model fitting to jet component position angles and apparent velocities. An IceCube neutrino (IC 220205A) is detected at the onset of $\gamma$-ray flaring and a drop in X-rays.
\end{abstract}

\section{Introduction}
\label{sec:intro}
PKS\,1413+135 is an unusual BL Lac object which is either located within or behind a spiral galaxy ($z=0.247$, see \cite{Beichman,Carilli,McHardy,Perlman2002,readhead,stocke}).
Atypical for a BL~Lac object, PKS\,1413+135 has a two-sided jet structure with a rather long counter-jet. 
An earlier classification as compact symmetric object (CSO) \cite{Perlman1996, Gugliucci2005} has recently been abandoned \cite{readhead}. 

PKS\,1413+135 raised interest by another atypical phenomenon: dips have been detected in the long-term light-curves obtained at radio frequencies \cite{Vedanthama, Vedanthamb}. 

\begin{figure*}
\centering
\includegraphics[width=0.98\textwidth]{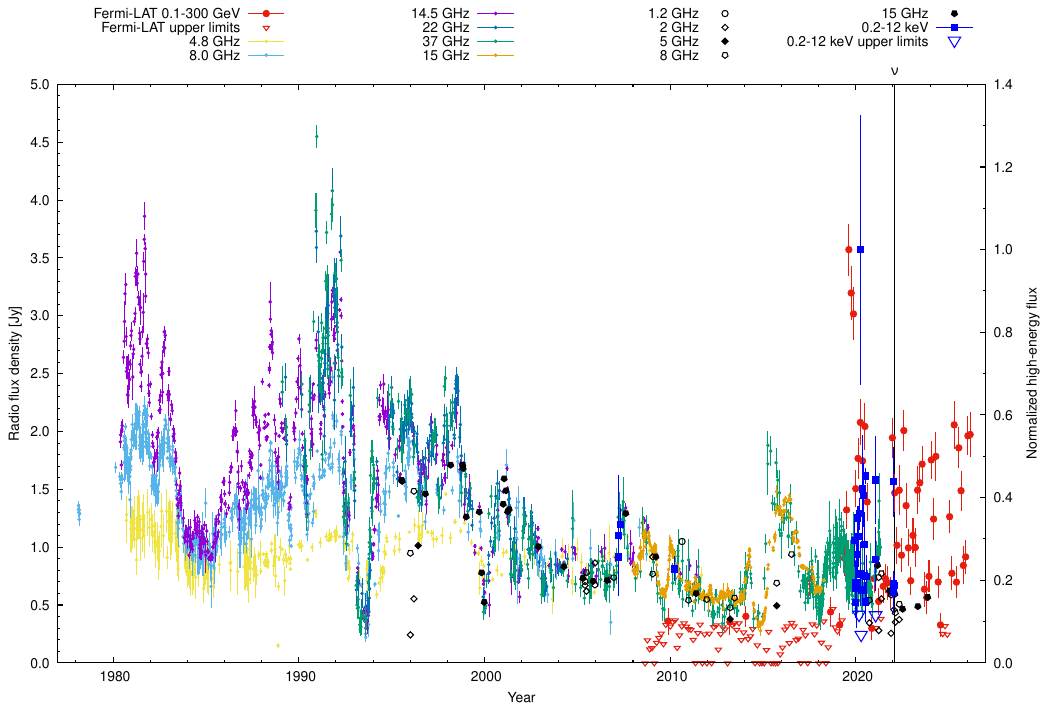}
\caption{Radio light-curves obtained at 14.5, 8.0, and 4.8$\,$GHz within the Michigan Monitoring Program, 22 and 37 GHz with Mets\"ahovi, and 15 GHz with OVRO. In addition, geodetic flux densities (1.2, 2, 5, 8) and flux densities derived from MOJAVE data (15 GHz) are plotted. The \textit{Fermi}-LAT data shown here have a fixed sampling rate of 45~days. X-ray data are observed by Swift-XRT and XMM-Newton. The time of the IceCube neutrino detection is marked by a vertical black line.}
\label{aller}
\end{figure*}

The character of the dip-variability is that of symmetric achromatic variability (SAV) according to \cite{Vedanthama}. Four dips have been detected in radio light-curves obtained between 15 and 234 GHz by \cite{Vedanthama, Vedanthamb}.
Although the dips remind of the signature of extreme scattering events (ESE; \cite{Fiedler}), this explanation could be ruled out due to the observed achromaticity of the observed dips \cite{Vedanthamb}. 
Figure~\ref{aller} shows a compilation of radio, X-ray, and $\gamma$-ray light-curves for reference.

The pc-scale jet of PKS\,1413+135 has been imaged with different VLBI arrays. \cite{Perlman1996} showed detailed images of the radio morphology of the jet obtained at 18, 13, 6, and 3.6$\,$cm observing wavelength. The images reveal a complex, two-sided pc-scale jet. \cite{Perlman1996} do not find any evidence for superluminal motion and conclude that the source is not a product of relativistic beaming. Further maps at 7\,mm, 1.3\,cm, 2\,cm and 3.6\,cm (all from September 19, 1999) are shown by \cite{readhead}.

The kinematics of the VLBI-jet in PKS\,1413+135 has been studied within the MOJAVE survey \cite{Lister2016}. They find apparent motions of maximum value of 1.48$\pm$0.9$c$ (95$\pm$6${\mu}$as/yr) and a median value of 0.29$\pm$0.21$c$ (18$\pm$13${\mu}$as/yr) based on seven moving features. Five of the apparent speeds have been derived for jet components and two of the apparent speeds were determined based on the counter-jet feature movement.

\subsection{Scope of this paper}
The scope of this paper is
to explore the origin of the dips in the radio light-curve by performing a detailed study of the jet-kinematics on pc-scales. 

PKS\,1413+135 is an IceCube neutrino emitting candidate blazar \cite{garrappa}.
We briefly discuss the implications of the gravitational lensing phenomenon for neutrino detections.

The paper is organized in the following way. We first present the observational data and their analysis in section \ref{observations}. Phenomenological evidence for the presence of gravitational lensing along with their statistical significance is presented in section \ref{images_lensing}. In section \ref{section:jet_kinematics} we introduce the results of the jet kinematical analysis. In this section we also show first evidence for apparent superluminal motion in the jet of PKS 1413+135. In the same section, the flux dip is recognized to be due to gravitational lensing. While signatures of gravitational lensing are found, we also find effects which might be due to jet precession. We therefore, in section \ref{bbh}, introduce a precession model for PKS\,1413+135. In section \ref{lensing_theory} we calculate gravitational lensing effects (e.g., Einstein ring size, microlensing, delensing). The IceCube neutrino detection and potential relation to gravitational lensing are discussed in section \ref{neutrinos}. Section \ref{conclusions} highlights the Conclusions. Additional material is provided in the Appendices \ref{statistics}-\ref{MCMC_appendix}.

Throughout this paper we adopt the following cosmology: $\Omega_{\rm m}$=0.27, $\Omega_{\Lambda}$=0.73, and $H_{0}$=71 km s$^{-1}$ Mpc$^{-1}$. This yields an angular size distance scale of 3.84 pc/mas for $z=0.247$, 3.91 pc/mas for $z=0.253$, and 6.08 pc/mas for $z=0.5$.
Furthermore, the angular diameter distance of the spiral galaxy at $z$ = 0.247 is 824 Mpc, and if the radio source is a component in this galaxy, it must have an angular diameter distance difference $\leq 30$ kpc.
Alternatively, if the radio source lays beyond the spiral galaxy, the angular diameter distance difference is $\leq 320$ Mpc~\cite{Vedanthamb}.

%%%%%%%%%%%%%%%%%%%%%%%%%%%%%%%%%%%%%%%%%%

\begin{figure}
\centering
\includegraphics[trim = 10mm 51mm 1mm 52mm,width=8.3cm, clip]{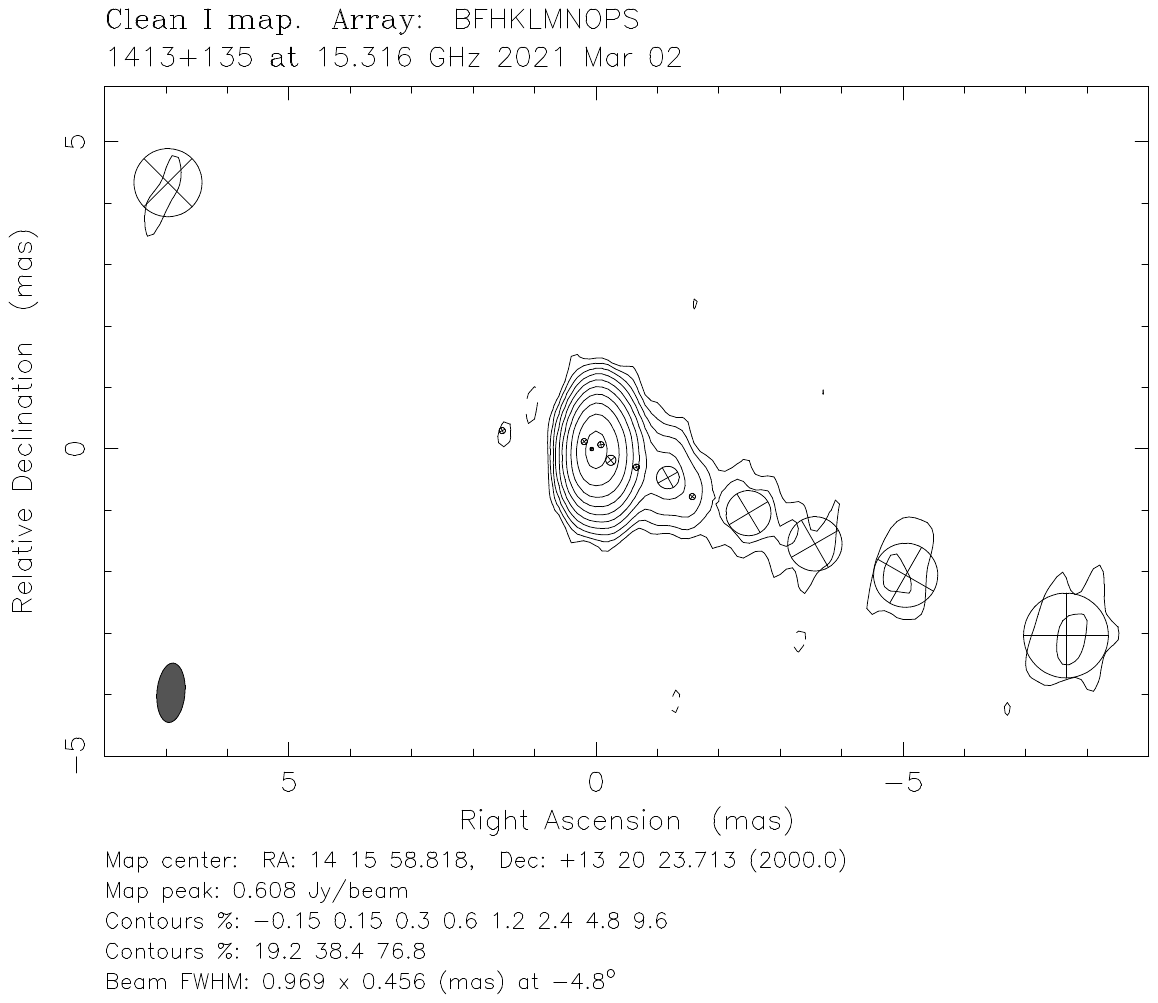}
\caption{Typical jet morphology of PKS\,1413+135 at 15 GHz (2021/03/02). Superimposed are the \textit{Difmap} modelfit components.}
\label{map_15}
\end{figure}

%%%%%%%%%%%%%%%%%%%%%%%%%%%%%%%%%%%%%%%%%%
\section{Observations and Data analysis}
\label{observations}
\subsection{VLBA data analysis}
We re-modeled and re-analyzed 23 VLBA observations (15$\,$GHz, MOJAVE\footnote{https://www.cv.nrao.edu/MOJAVE/}) performed between July 1995 and May 2011. These data are explored to understand the nature of the dip in the light-curve observed between 1999 and 2000.
We re-modeled and re-analyzed further 10 MOJAVE data sets observed between 2021/03/02 and 2024/11/26 to explore the relation between the radio data and the pronounced $\gamma$-ray flaring setting in around 2019. 
In addition, one $L$-band (1.4\,GHz) epoch (2010/08/23), ten epochs of $S$-band (2.3\,GHz) data (1996/03/13-2022/05/04), and 17 epochs of $X$-band (7.6\,GHz)  data (1996/03/13-2022/05/04) from the astrogeo\footnote{https://astrogeo.org/vlbi\_images/} webpage were re-analyzed.

Gaussian circular components were fitted to the data to obtain the optimum set of parameters within the {\it Difmap}-modelfit programme \cite{shepherd}.
Several identification schemes were tested to most reliably trace the components through the epochs. Special care was taken to correctly identify the core component in every individual data set. 

At the scales on which we study the jet, we consider a smooth transition between the jet component positions from one epoch to the next epoch to be the most physical and reliable one.
A similar data re-analysis has already been described and performed in e.g., \cite{britzen_0735, britzen_3c84, britzen_mrk501, britzen_2233}.

To estimate the uncertainties of the model parameters, we employed the approach of \cite{10.1093/mnras/staf343}, who calibrated the standard expressions for uncertainties \cite{1999ASPC..180..301F,2008AJ....136..159L,2012A&A...537A..70S} using the tight dependence of the jet component brightness temperature on the component size observed in some sources from the MOJAVE monitoring program \cite{lister2019}. The method is similar to that of \cite{lister2009} for estimating the positional uncertainties of the model components from the fit of the multi-epoch kinematic data. To account for the uncertainty in the amplitude scale left after a self-calibration, we added an additional 5\% error to the estimated flux errors in quadrature \cite{lister2018}.

\subsection{X-ray data analysis}
\label{subsec_xray_data}

For this study of PKS\,1413+135, we have revisited all recent archival X-ray observations (Swift-XRT, XMM-Newton, Chandra X-ray Observatory). In the case of Swift-XRT, spectra from 21 observations in the photon counting (PC) mode were retrieved using the \textit{Build XRT Products}\footnote{https://www.swift.ac.uk/user\_objects/} online tool \cite{2009MNRAS.397.1177E}. Processed spectra extracted from 5 XMM-Newton EPIC-pn observations (0854590101, 0854590201, 0854590301, 0891400101, 0891400101) were obtained from the XMM-Newton Science Archive\footnote{https://nxsa.esac.esa.int/nxsa-web/\#search}. In the case of the Chandra X-ray Observatory, 6 archival ACIS-S observations (7875, 22914, 22915, 22916, 22917, 22918) were downloaded and processed using standard CIAO 4.17 routines (\cite{2006SPIE.6270E..1VF}).

The spectral fitting was performed with the PyXspec 2.1.4 package (\textsc{XSPEC} 12.14.1; \cite{1996ASPC..101...17A}). % We assumed the standard flat $\Lambda$CDM cosmology, with $H_0 = 70$\:km s$^{-1}$ Mpc$^{-1}$, $q_0 = 0$, $\Omega_{\Lambda,0} = 0.73$.
All obtained spectra were fitted with an absorbed powerlaw model:

\begin{center}
    \texttt{phabs(zphabs(powerlaw))},
\end{center}
where \texttt{phabs} corresponds to the photoelectric absorption in our Galaxy and \texttt{zphabs} accounts for the intrinsic absorption of the source. The Galactic hydrogen column density was fixed to $0.0175 \times 10^{22} \: \text{cm}^{-2}$ \cite{Willingale2013} and the redshift was set to the value of 0.247\footnote{With redshift fixed to $z=0.5$, most spectral parameters remained consistent, while the column density increased by a factor of $\sim1.5$.}. For each instrument, we performed a simultaneous fit across all OBSIDs, keeping the photon index and intrinsic hydrogen column density tied together, while allowing only the normalization of the power-law component to vary for each OBSID.
The spectra were binned to at least one count per bin and fitted using Cash statistics (\texttt{cstat}; \cite{1979ApJ...228..939C}). 
The uncertainties are expressed in the 1$\sigma$ credible interval and were estimated from posterior distributions obtained from MCMC simulations.

The resulting values of hydrogen column density $N_{\text{H}}$ of the intrinsic absorber and photon index $\Gamma$ of the powerlaw component are listed in Table \ref{tab:xray_properties}. The photon index estimated from different instruments is consistent within uncertainties, whereas the hydrogen column density shows slight discrepancies\footnote{We note, however, that for Swift-XRT, the spectrum below 1 keV is already background-dominated, which affects the estimation of $N_{\text{H}}$.}. For individual observations, we have also estimated absorbed fluxes in the $0.2-12$ keV range, and their normalised version can be found in Figure \ref{aller}. The average X-ray flux in the $0.2-12$ keV range from all instruments was estimated to $(0.7\pm0.2)\times10^{-12}$ erg/s/cm$^2$, and the maximal flux of $(2.8\pm0.9)\times10^{-12}$ erg/s/cm$^2$ was measured by Swift-XRT during the flare in 2020.

\begin{table}
    \centering
    \caption{Comparison of estimates for the hydrogen column density $N_{\text{H}}$ of the intrinsic absorber and for the photon index $\Gamma$ of the powerlaw component for various X-ray instruments.}
    \begin{tabular}{c|c|c}
        \hline
        \hline
         Instrument & $N_{\text{H}}$ [$10^{22}$ cm$^{-2}$] & $\Gamma$ \\
         \hline
         Chandra ACIS-S & $4.8 \pm 0.6$ & $2.05\pm0.19$ \\
         XMM-Newton EPIC-pn & $4.0 \pm 0.3$ & $1.93\pm0.08$ \\
         Swift-XRT & $5.6 \pm 0.9$ & $2.25\pm0.27$ \\
         \hline
    \end{tabular}
    \label{tab:xray_properties}
\end{table}

\subsection{\textit{Fermi}-LAT data analysis}

We downloaded the Pass-8 photon data for a region with radius 15\textdegree{} around PKS\,1413+135 from the \textit{Fermi} Science Support Center, covering the time span from 2008/08/04 until 2026/04/01. In order to generate a light curve from these data, we divided them into time bins of the width of 45~days and applied unbinned maximum likelihood analysis to each of these time bins. The source PKS\,1413+135 is included in the \textit{Fermi}-LAT point source catalog \cite{Ballet2023} with a spectral model of a log-parabola,
\begin{equation}
    \frac{\mathrm{d}N}{\mathrm{d}E} = N_0\left(\frac{E}{E_b}\right)^{-[\alpha + \beta\ln(E/E_b)]},
\end{equation}
where the normalization factor $N_0$ was left free for the fit, and the break energy $E_b$ and the spectral parameters $\alpha$ and $\beta$ were fixed to their catalog values. The normalization of sources until a radius of 5\textdegree{} were also left free for the fit. Sources until a radius of 25\textdegree{} were included in the model with all of their parameters fixed to the catalog values. The resulting light curve is plotted as the red data points in Fig.~\ref{aller}. 

%%%%%%%%%%%%%%%%%%%%%%%%%%%%%%%%%%%%%%%%%%
\begin{figure}
\centering
\subfigure[]{\includegraphics[trim = 1mm 15mm 3mm 24mm, width=6.2cm, clip]{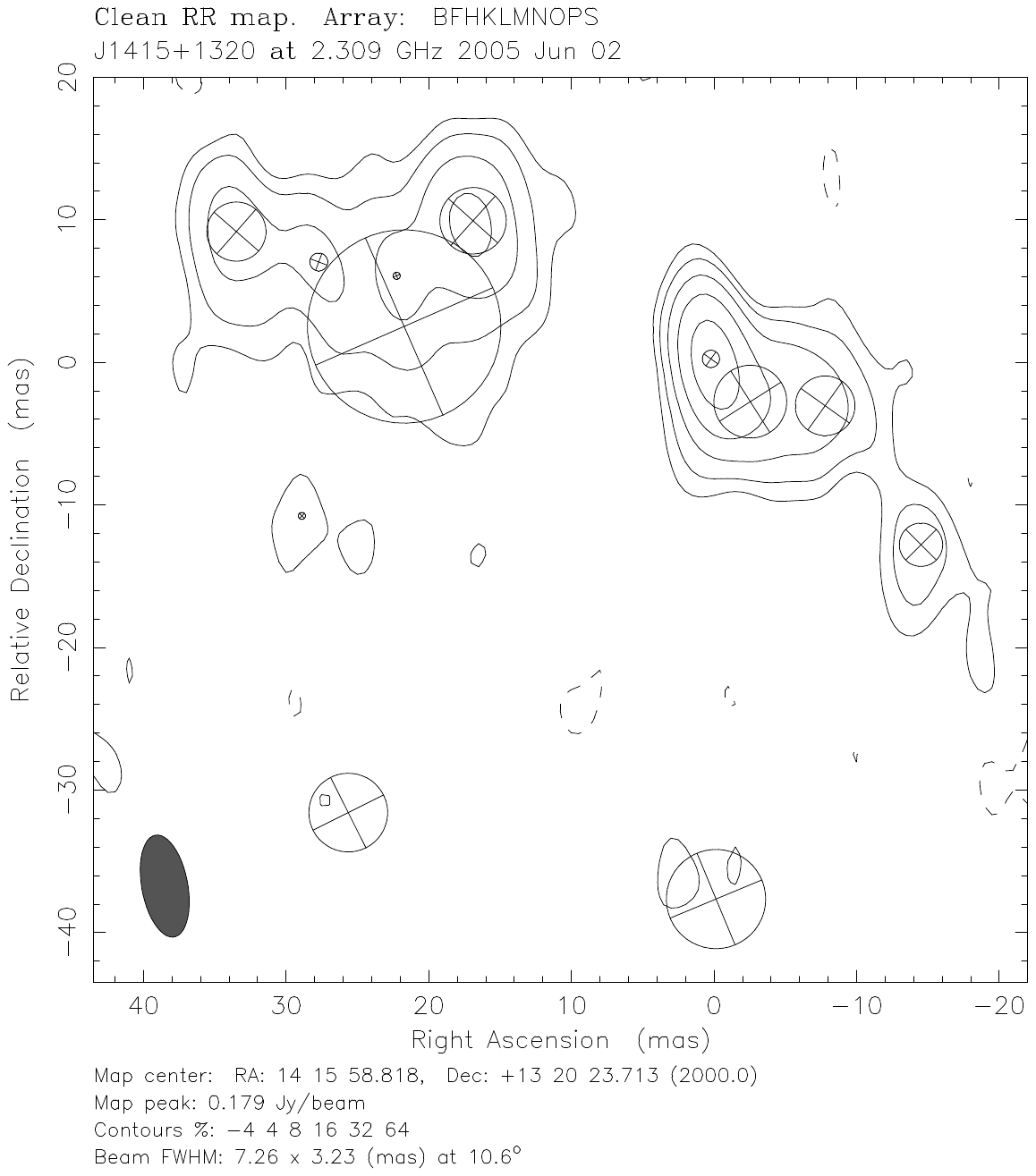}}
\subfigure[]{\includegraphics[trim = 1mm 15mm 3mm 24mm, width=6.2cm, clip]{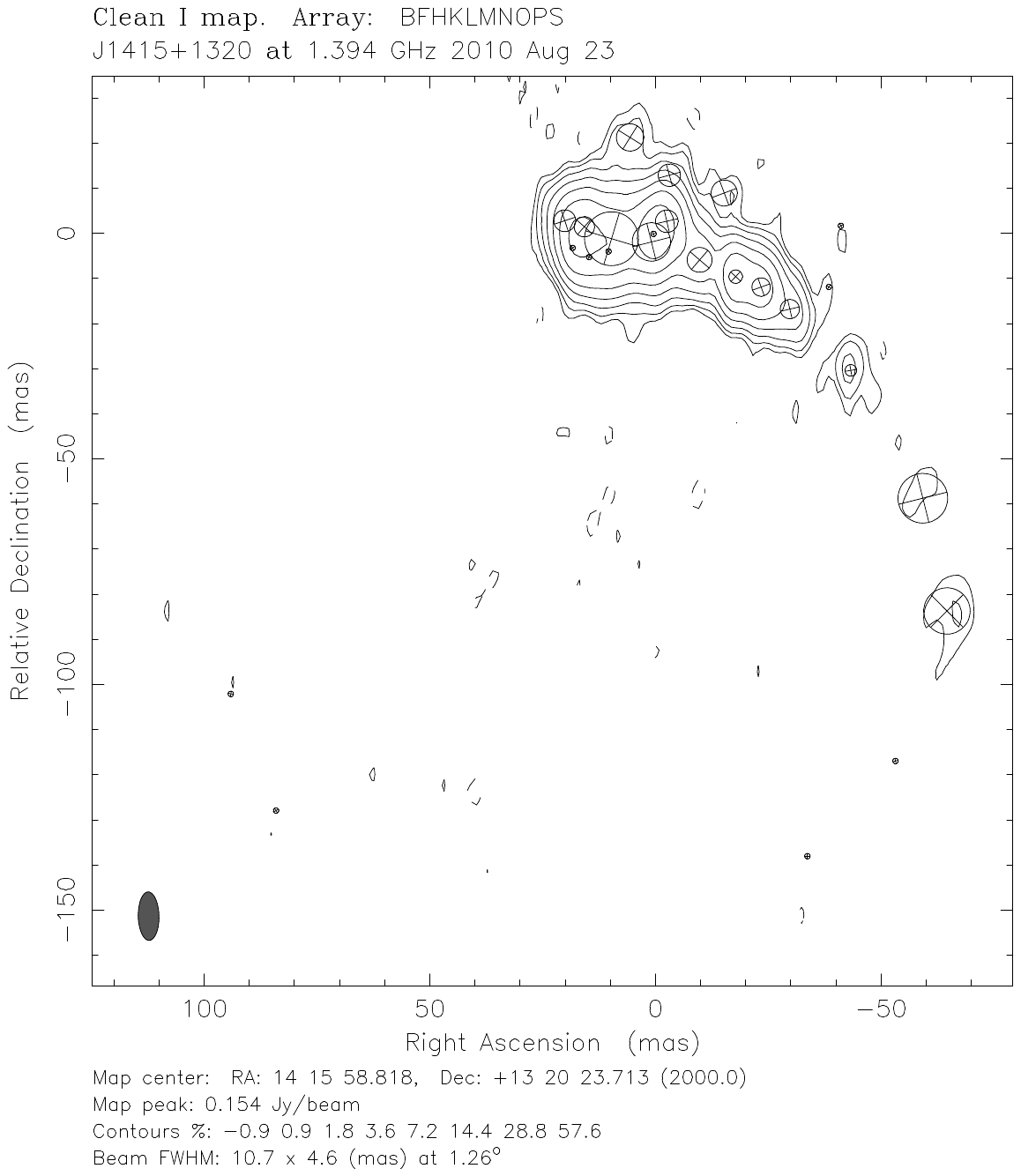}}
\caption{VLBA image at S-band (epoch 2005/06/02) (a) and at L-band (epoch 2010/08/23) (b) with Gaussian components superimposed. Part of the components at both bands seem to trace a ring-like structure. 
%Jet feature \textbf{d} reveals atypical motion at 15 GHz and will be discussed further in Sect.\,\ref{signatures}. {\textbf{d}} appears to be part of the ring at S-band. \textcolor{magenta}{Silke: make ring less prominent}
}
\label{lensing_S_L}
\end{figure}
%%%%%%%%%%%%%%%%%%%%%%%%%%%%%%%%%%%%%%%%%%
\begin{figure}
\centering
\includegraphics[width=0.98\textwidth]{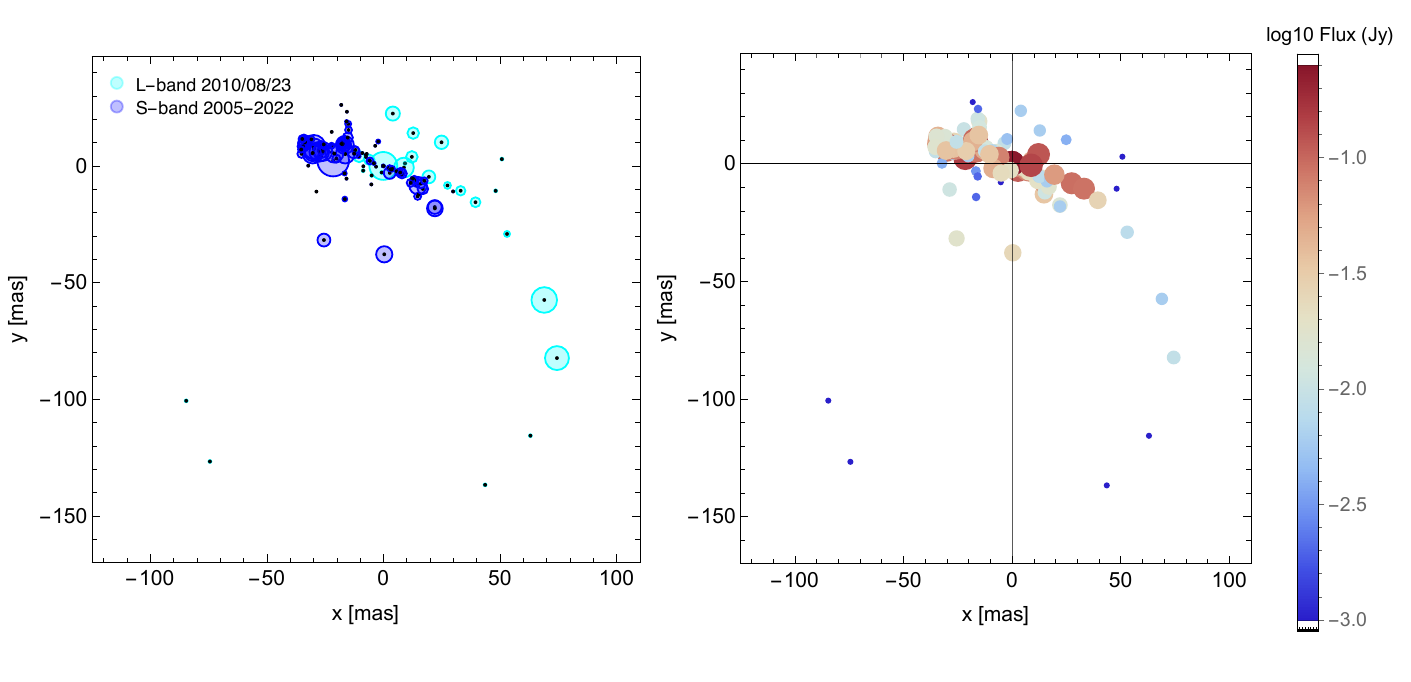}
    \caption{Left panel: Observed component positions for the L-band (2010/08/23; cyan) and S-band (2005--2022; blue) with black dots marking the \textit{Difmap} model-fitted component centers and circle diameters (Gaussian FWHM). Right panel: the same components with both colors and sizes representing the flux density on a logarithmic scale.}
    \label{arman_lens_flux}
\end{figure}

%%%%%%%%%%%%%%%%%%%%%%%%%%%%%%%%%%%%%%%%%%
\begin{figure}
\centering
\includegraphics{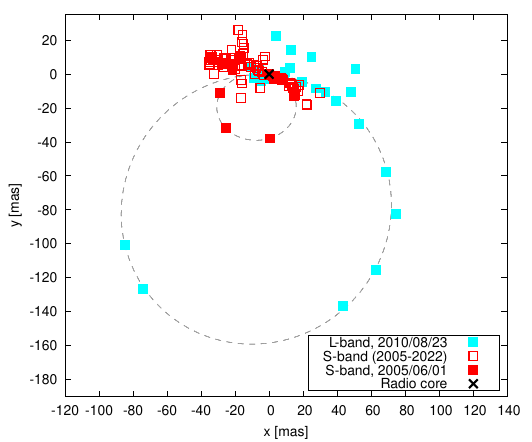}
\caption{Jet component positions derived via model-fitting of S-, and L-band data. Jet components at S- and L-band seem to arrange along a ring-like structure. The dashed gray rings are the results of least-squares fitting of ellipses to the data.}
\label{collage}
\end{figure}
%%%%%%%%%%%%%%%%%%%%%%%%%%%%%%%%%%%%%%%%%%

\section{Evidence for Gravitational lensing in VLBA images}
\label{images_lensing}

\cite{peirson} discuss the possibility that PKS\,1413+135 might be lensed by a foreground spiral galaxy. We test this hypothesis in this manuscript by exploring VLBA data obtained at Q- ($15.3$ GHz), S- ($2.3$ GHz), and L-band ($1.4$ GHz). 

The typical jet morphology of PKS\,1413+135 at U-band (15 GHz) is that of an extendend, two-sided jet structure. 
The double sided jet is particularly prominent at lower frequencies. In Fig.\,\ref{map_15}\, we display a typical map with \textit{Difmap} model fit components superimposed. 
Atypically for BL~Lac Objects, emission is seen from the counter-jet side as well. 
The brighter jet is dominant compared to the significantly fainter counter-jet.

Figure\,\ref{lensing_S_L}\,{a) displays the S-band morphology of PKS\,1413+135 at epoch 2005/06/02. Here, the radio jet appears clearly double-sided and the counter-jet emission pronounced. 
In addition to the jet- and counter-jet emission, faint radio emission - seemingly arranged along a ring southward of the main radio jet emission - is also found. 

Emission at even larger scales is explored in Fig.\,\ref{lensing_S_L} (b). 
The L-band data (2010/08/23) exhibit, in addition to the curved jet structure, very faint radio emission on a ring with a radius of about 80 mas. Counter-jet emission close to the core is detected and appears to be curved as well. 

The ring-like impression is even more clear when looking at Fig.\,\ref{arman_lens_flux} where the observed component positions are shown (left panel) and the flux-densities (right panel) of both S- and L-band maps.

While the jet of PKS\,1413+135 appears straight at 15 GHz, it reveals quite strong bending into a ring at lower frequencies (S- and L-band). In addition, the (unexpected and atypical) counter-jet emission appears brighter at lower frequencies.

In Fig.\,\ref{collage} we superimpose the results of the model-fitting for S- and L-band data into one plot. In addition, this plot contains the least-squares fitted ellipses (dashed lines). Clearly visible are the two rings, however, with significantly different sizes. Common to both rings is, that the radio core and base of the counter-jet appear to lie on both rings. In Sections\,\ref{statistics} and \ref{monte_carlo}, we verify the statistical significance of the ring-structures and determine the sizes of the rings for further derivation of the redshift of PKS\,1413+135.
 
The VLBA data have not been taken continuously and the ring-features at S- and L-band are detected at faint levels in the images. It might thus well be, that we missed to detect further rings in the data, especially those at even lower flux levels.

The here reported rings could be the long sought-after gravitational lensing signatures of the intervening spiral galaxy acting as a lens on the BL Lac Object PKS\,1413+135. We will discuss this further in Section \,\ref{lensing_theory}.

\section{Jet kinematics within the lensed central region}
\label{section:jet_kinematics}
In the previous section, we reported, that the S- and L-band images of PKS\,1413+135 seem to be gravitationally lensed. Later, in Section\,\ref{lensing_theory}, we provide lensing models for this source and show that PKS\,1413+135 is gravitationally lensed and lies behind the spiral galaxy. The derived redshift (see Section\,\ref{sec:redshift}) is 0.253$\pm$0.001.

In this section, we make use of the fact that lensing provides a magnified view on the central region e.g., \cite{vernardos}. To study the nature of the dip in the light-curve of this BL Lac Object, we examine the jet kinematics close to the active nucleus under the zooming effect of the lens.

Our study of the jet kinematics focuses on the time around a dip observed in the radio light-curve between 1999 and 2000. We analyze 15 GHz VLBA data observed between July 1995 and May 2011 and examine the nature of this dip.

\subsection{Superluminal motion in the PKS\,1413+135 jet (15 GHz)}
\label{subsec_jet_component}
%
%We confirm the general source structure reported earlier, with an elongated jet and - dependent on time and frequency - bright counter-jet features.

The jet reveals a complex motion scenario of features moving away from the central region (named with c+number) as well as jet features remaining at similar core separations but moving perpendicular to the jet-axis (a, b, c, d). We show all the jet components which could be traced through the epochs in the core separation versus time plot in Fig.\,\ref{xy}\,(a).

12 fast moving features could be identified and traced. Their parameters, calculated for the redshifts of 0.247, 0.253, and 0.5, are listed in Table \ref{speeds}. Interestingly, we find an almost continuous and steady increase in the apparent speeds between C0 and C7 from 1.91$\pm$0.06$c$ to 5.98$\pm$0.27$c$ for $z=0.247$, and between 3.63$\pm$0.12$c$ and 11.40$\pm$0.51$c$ for $z=0.5$. 
The values we find are higher compared to those found by \cite{lister19} for the MOJAVE data. Based on seven moving features they find an average apparent speed of 1.72$\pm$0.11$c$. The redshift of PKS\,1413+135 assumed to be 0.247.

Fig.\,\ref{xy}\,(b) displays the $xy$-coordinates of the individual jet features. In Figs.~\ref{xy}\,(c) and (d) we draw the linear regression fits to the component paths in $xy$-coordinates; the panel (d) shows a zoom into those jet component paths which are closest to the core. This shall help to visualize, how the paths evolve with time.

Components C10 and C11 seem to move on a path which is significantly displaced compared to the path of the more recent components C0 to C9. It is thus possible that the earlier component paths were different.
C1 and C5 seem to mark the ``outer edges" of the precession cone. From our data we get an estimate for the time the jet took to move between these two outer edges of $\sim$ 10 years for this kind of motion. 

In addition, we find that the jet component paths seem to move up and down on a timescale of roughly three years. This time scale has been estimated based on the core separation versus time plot for the time between the appearance of C5 and C3. We find some indication for motion on a shorter time scale as well. 
%%%%%%%%%%%%%%%%%%%%%%%%%%%%%
\begin{figure}
%\centering
\subfigure[]{\includegraphics[trim=5mm 13mm 35mm 30mm,width=7.5cm, clip]{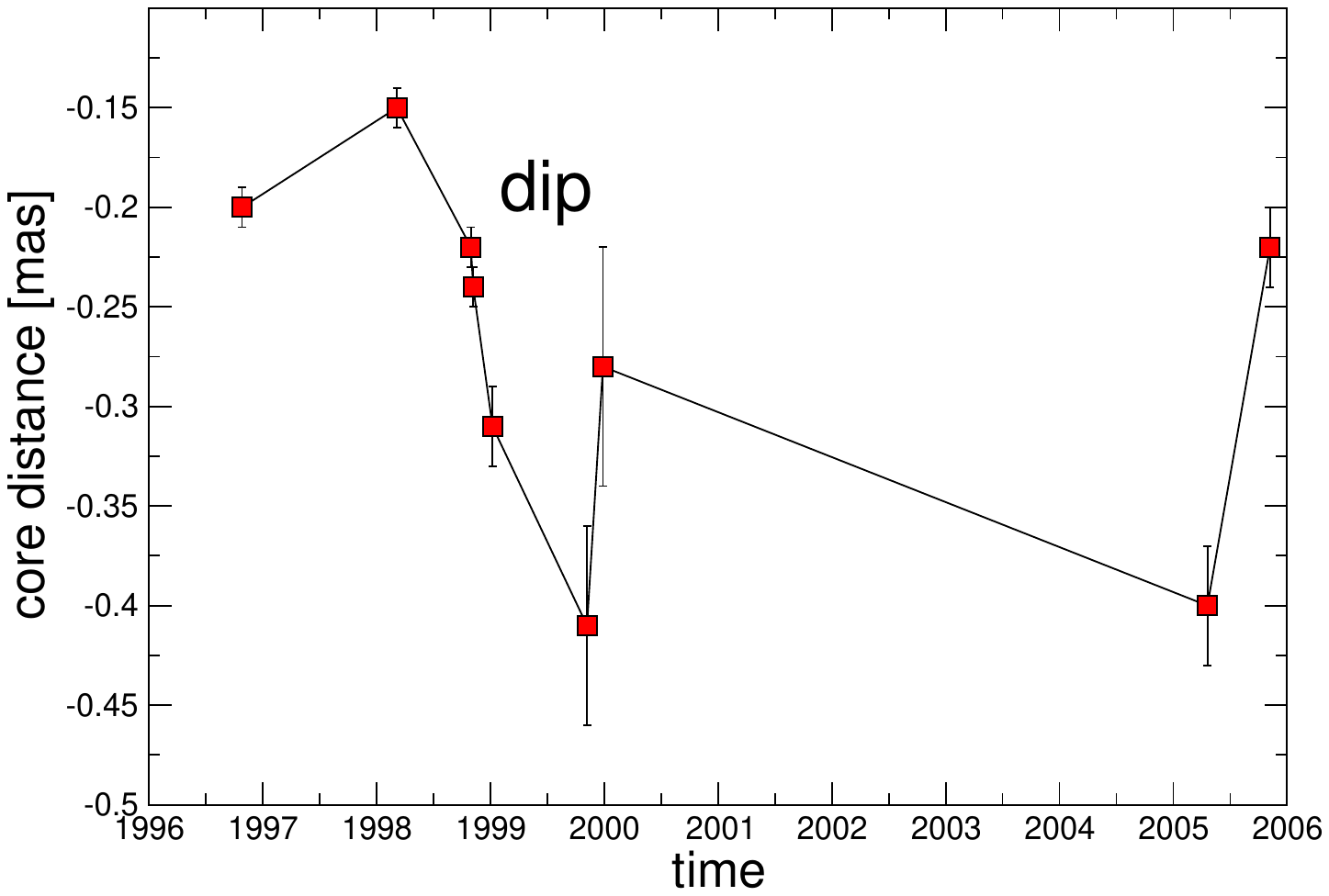}}
\subfigure[]{\includegraphics[trim=5mm 13mm 35mm 30mm,width=7.5cm,clip]{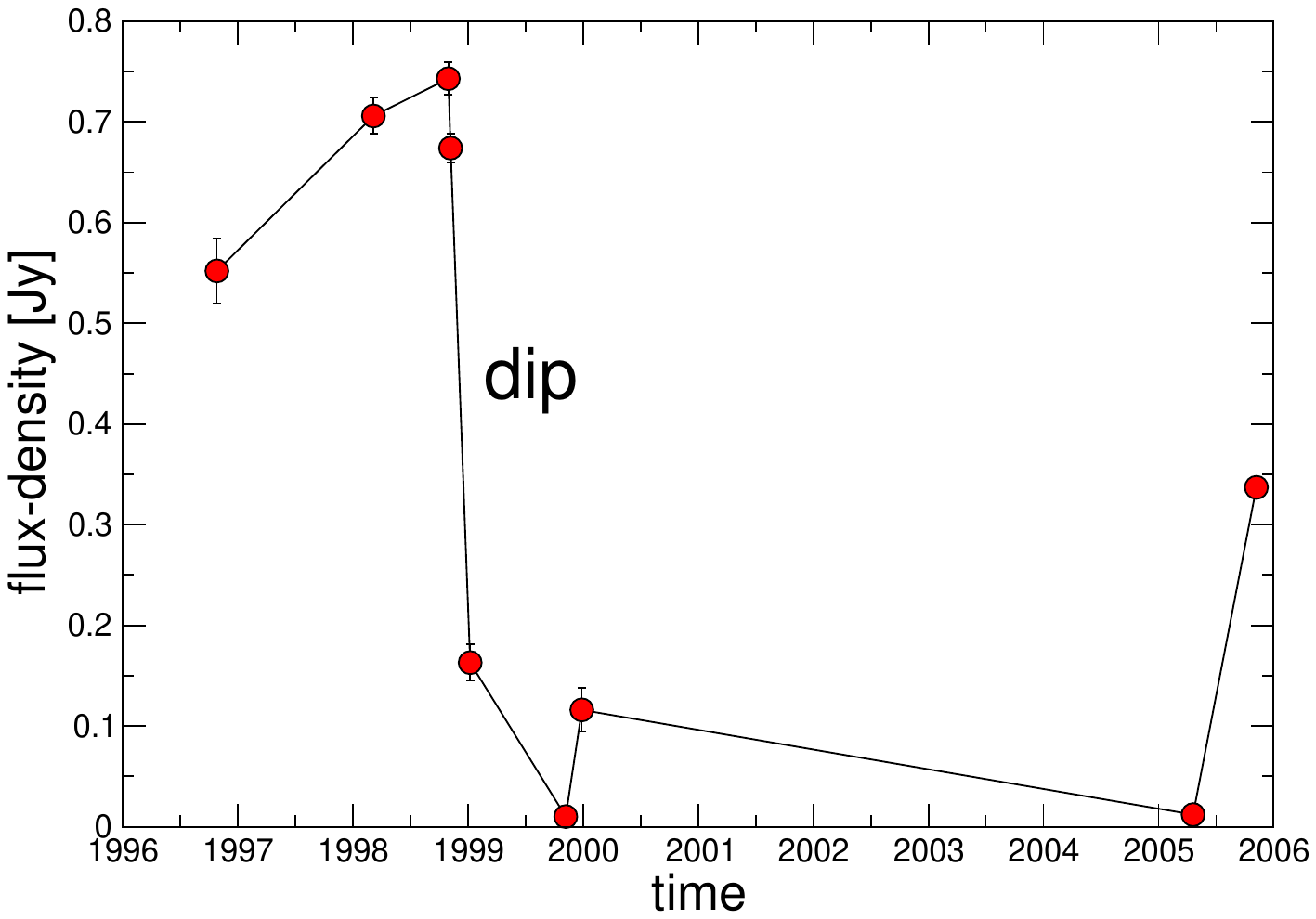}}
\caption{Data of the counter-jet component CC1 (at 15 GHz) at the time of the 1999-2000 dip: core distance of CC1 as function of time (a), and the flux-density evolution of CC1 (15 GHz) in the same period (b).}
\label{counterjet}
\end{figure}
	      
\begin{figure}
%\centering
\subfigure[]{\includegraphics[trim=5mm 13mm 22mm 30mm,width=7.4cm,clip]{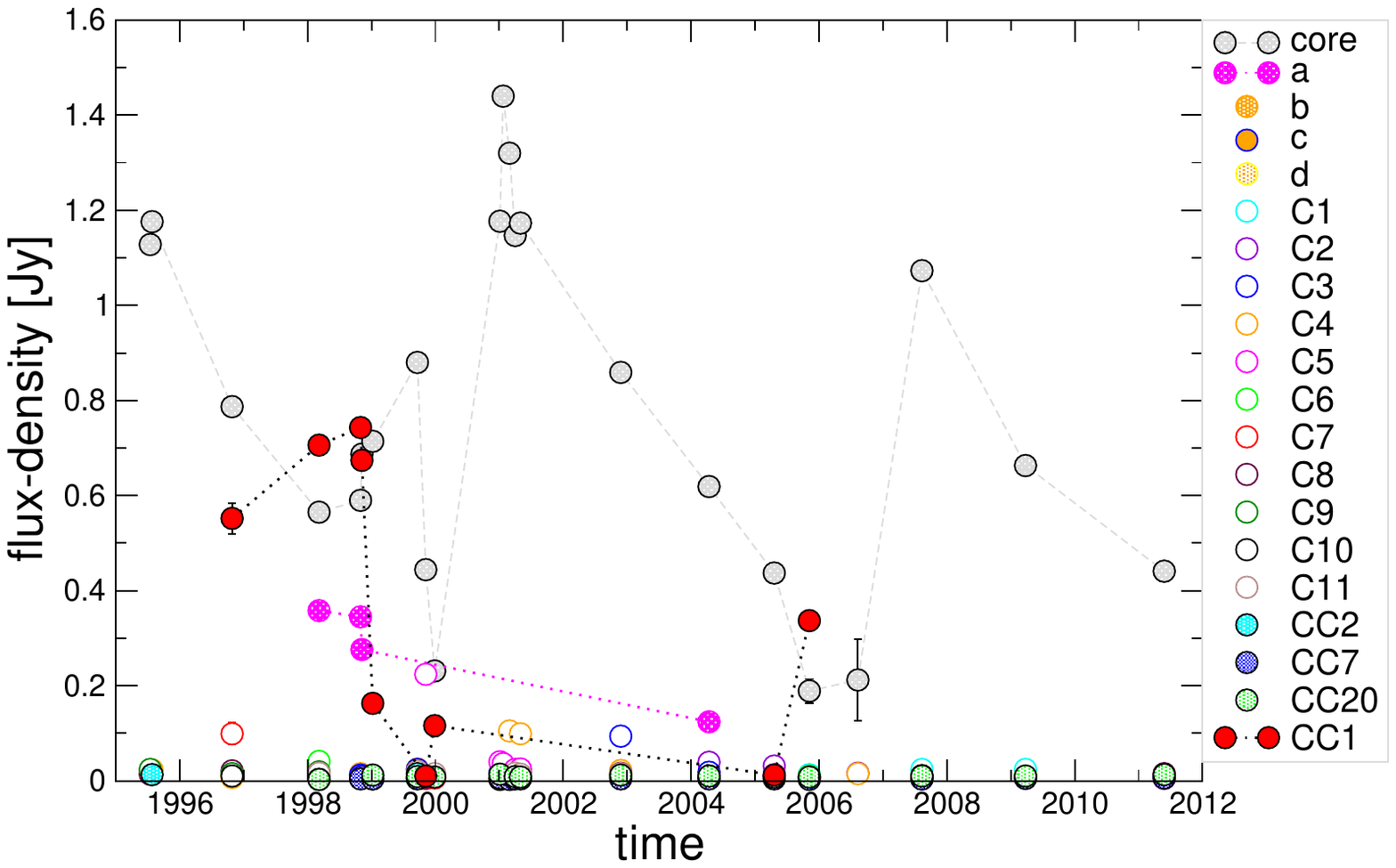}}
\subfigure[]{\includegraphics[trim=5mm 13mm 22mm 30mm,width=7.4cm,clip]{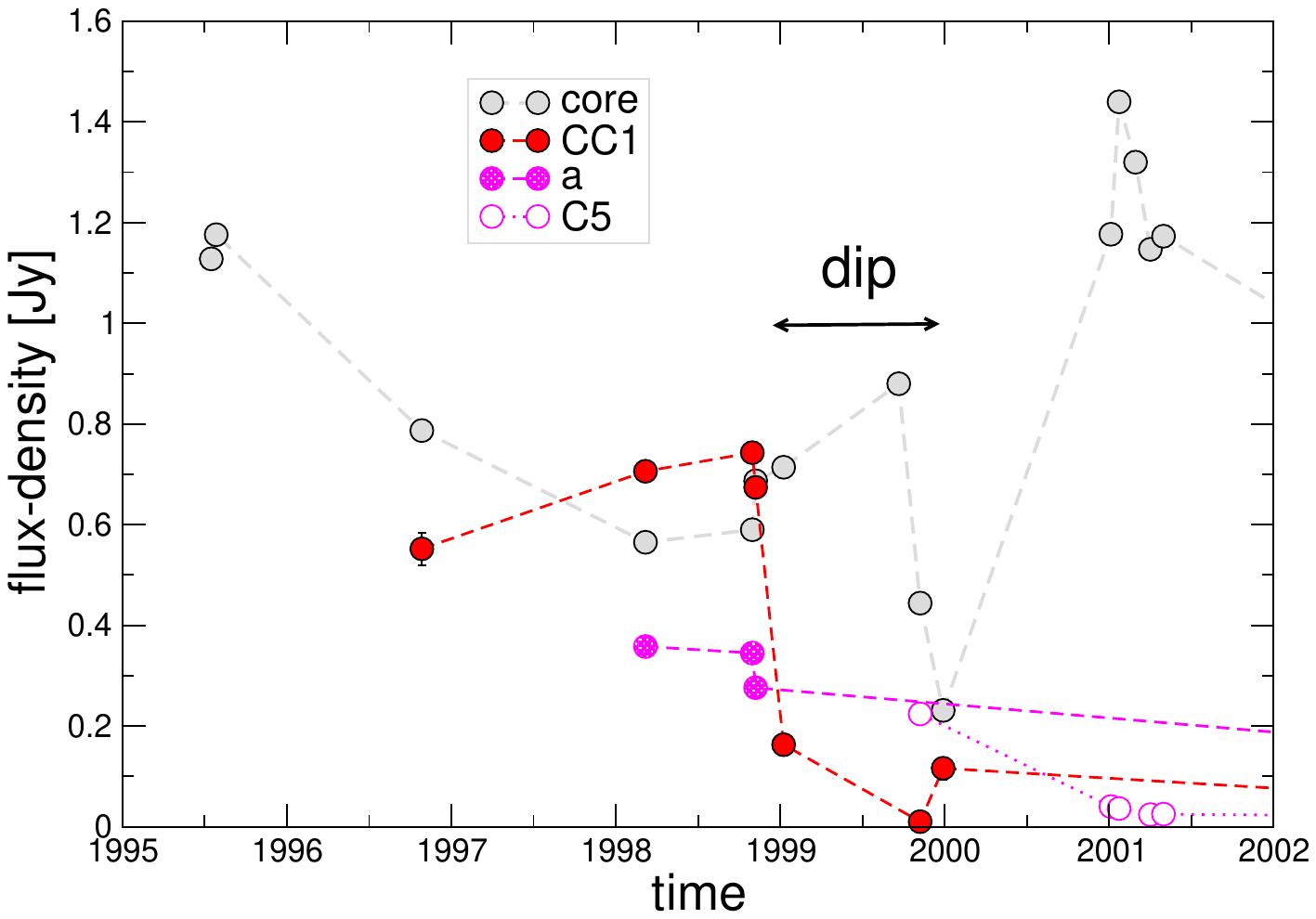}}
\caption{(a) Flux-density evolution (at 15 GHz) of all the components identified in the jet. The dominant contribution comes from the core, CC1, and a. (b) Zooming into the time of the dip in (a). Flux-density evolution (at 15 GHz) of the components that dominate during the dip of 1999-2000: the core (grey), the first counter-jet component CC1 (red), the first stationary component a (magenta), jet feature C5.}
\label{counterjetucore}
\end{figure}

\subsection{Further signatures of gravitational lensing: Bow-like paths of "stationary" jet features}
\label{signatures}
Quite in contrast, some components (a, b, c, d), in the core distance versus time plot (Fig.\,\ref{xy}\,(a)), seem to remain at similar separations from the core. In the $xy$-plot (Fig.\,\ref{xy}\,(b)) these components seem to move on atypical paths, e.g., either perpendicular to the jet and around the jet-axis. These paths do not trace the general main jet ridge line but seem to follow sections of rings in Fig.\,\ref{xy}\,(b). This is most likely another signature of gravitational lensing. 

%The time scales derived are $\sim$ 2.5$\,$yrs for {\bf c} and 4$\,$yrs for {\bf b}. 
The components a, b, and c are detected between 1996 and 2004, while the component d is visible for the whole investigated time span (1995 to 2012). Comparing the time of detectability of these atypical features with the light curve in Fig.\,\ref{aller} shows that a, b, and c are detectable when the flux-density at 15 GHz is higher (e.g., compared to 2012). This could mean that the flux-density at this time is magnified by lensing and these atypical features are related to lensing as well.

In addition, the component d can most likely be identified with a jet feature which is part of the S-band ring (Fig.\,\ref{lensing_S_L}\,(a)). In 2004.28 this feature at 15 GHz is found at a distance of 7.76 mas from the core at a position angle of -110.30 deg. At S-band, in 2005.42 a feature at 8.65 mas core distance and position angle of -112.30 deg is found in model-fitting. These two features most likely are identical, assuming some frequency dependent offset.

The counter-jet component closest to the core shows significant motion on a time scale of about one year (see Fig.\,\ref{counterjet}\,(a)). We will explore the motion and properties of this first counter-jet feature in more detail in section \ref{flux drop}, as this counter-jet feature seems to cause the drop in the light-curve. As a counter-jet feature is not expected to be seen in BL Lac Objects, we assume that this feature is due to gravitational lensing as well.

In addition to detecting apparent superluminal motion, which seems to increase rather continuously with time, we find several signatures of gravitational lensing in the kinematic analysis of jet component motion.

\subsection{1999-2000 Dip due to flux-drop in Counter-jet Component }
\label{flux drop}
PKS\,1413+135 has a known counter-jet, quite atypical for a BL Lac object.
The jet component closest to the core on the counter-jet side (CC1) shows significant motion on the timescale of a year during the 1999-2000 dip (Fig.\,\ref{counterjet}\,(a)). Simultaneous with this motion (apparently away from the core region), the counter jet component CC1 brightens significantly and then shows a sharp drop in flux-density during the dip-event (see Fig.\,\ref{counterjet}\,(b)).

The significant drop in the flux-density is seen again for the core component several months later (see Fig.\,\ref{counterjetucore}\,(a)). In Fig.\,\ref{counterjetucore}\,(a) we show the flux-density evolution for all the components. The dominant contributions come from CC1, the core, and a. The dip, observable in the UMRAO light-curve in the time span of 1999-2000 \cite{Vedanthama} is thus mainly produced by the counter-jet component CC1, and the core (Fig.\,\ref{counterjet}\,(b), Figs.~\ref{counterjetucore}\,(a), and (b)).

The flux contributions of CC1, the core, a, and C5 add up to the flux-density observed within the UMRAO programme at 15 GHz (Fig.\,\ref{aller}). 
%%%%%%%%%%%%%%%%%%%%%%%%%%%%%%%%%%%
%%%%%%%%%%%%%Precession%%%%%%%%%%%%%%%
\section{Precession model for PKS\,1413+135}
\label{bbh}
The magnification related to the lensing provides us with a better resolved view on (at least part of) the jet. We thus can study jet precession, which would - without gravitational lensing - be difficult to detect.

As reported before (section\,\ref{subsec_jet_component}), we find evidence for a displacement of the jet on large scales, for motion perpendicular to the jet and around the jet-axis, which might be an indication for jet rotation. The time scales for this kind of rotation are about 2.5 yr for jet component c and 4 yr for jet component b. These jet components c and b have been introduced in section\,\ref{subsec_jet_component}

In this section we explore, whether these kinematic findings can be caused by precession. Jet precession can be caused either by Lense-Thirring precession, or a binary black hole (e.g., \cite{britzen_oj287, britzen_var}). 

In an analogous way as for the jet components of OJ\,287 \cite{britzen_oj287,britzen_var}, we fit the precession model to the apparent velocities as well as to the position angles of the components of PKS\,1413+135 at the time of their ejection; see the list of the parameters of detected components in Table~\ref{speeds}.
We assume that the jet undergoes the bulk precession, i.e. its footpoint precesses around the precession axis and the whole inner jet changes the direction in space as a function of time.
In Table~\ref{speeds}, we list the component identification, the estimated time of their ejection (in years), proper motions, calculated apparent velocities, and ejection position angles, respectively, for the redshifts of $z=0.247$, $z=0.253$, and $z=0.5$. 
In the following, given the evidence for lensing by the spiral galaxy (see Section~\ref{source_plane_reconstruction}), we adopt the apparent velocity values for $z=0.253$, i.e. the blazar is located behind the spiral galaxy.
The basic geometry of the precession model is illustrated in Fig.\,\ref{fig_precession_model}, with corresponding notation of quantities involved in the model.

\begin{figure}
 \centering
  \includegraphics[width=8.5cm,clip]{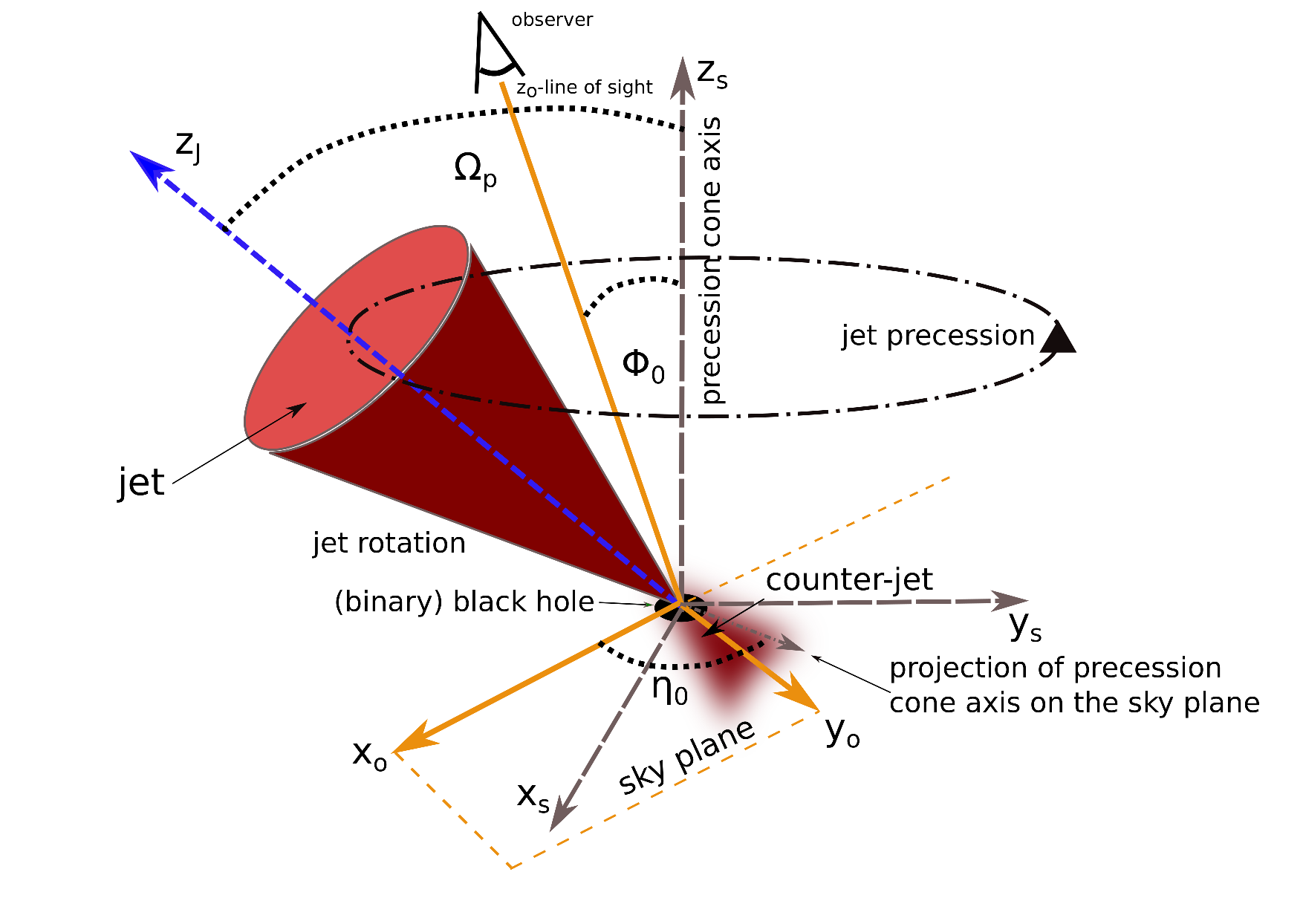}
   \caption{An illustration of the basic set-up of the jet precession model of J1415+1320.}
    \label{fig_precession_model}
    \end{figure}

Using the jet precession model introduced in \cite{britzen_var}, we first fit component position angles $\eta$ as a function of time, based on which we can infer the reference epoch $t_0$, precession period $P_{\rm p}$, the half-opening angle of the precession cone $\Omega_{\rm p}$, the angle between the precession cone axis and the line-of-sight $\Phi_0$, and the projected angle of the cone axis in the plane of the sky $\eta_0$. We use the Bayesian Markov Chain Monte Carlo (MCMC) algorithm to infer the precession parameters, for which the likelihood function $\mathcal{L}$ reaches the maximum. The natural logarithm of the likelihood function is defined as
  \begin{equation}
    \ln{\mathcal{L}}=-\frac{1}{2}\sum_{i=1}^{N}\left[ \frac{[q_{i}(t)^{\rm obs}-q_{i}^{\rm theor}(t,\mathbf{p})]^2}{s_{\rm i}^2}+\ln{(2 \pi s_{i}^2)}\right]\,,
    \label{eq_likelihood_function}
\end{equation}
where $q_i^{\rm obs}$ is the observed quantity, $q_{i}^{\rm theor}(\mathbf{p})$ is the quantity value calculated using the precession model that depends on the parameters $\mathbf{p}$. The variance $s_{i}^2=\sigma^2_{i,q}+\exp{(2\ln{f})}(q_{i}^{\rm theor})^2$ depends on the measurement uncertainties $\sigma_{i,q}$ of the quantity $q^{\rm obs}$ as well as on the underestimation factor $\ln{f}$ that we infer together with the precession parameters $\mathbf{p}$. To infer the posterior marginalized precession parameter distributions from the flat prior distributions, we use the MCMC implementation in the \texttt{python}-based solver \texttt{emcee} to maximize the likelihood function in Eq.~\eqref{eq_likelihood_function}. 

For the first case when we fit jet component position angles at the time of ejection, we have $q^{\rm obs}=\eta$ and $\mathbf{p}=\{t_0, P_{\rm p}, \Omega_{\rm p}, \Phi_0, \eta_0 \}$. In Fig.~\ref{fig_corner_eta}, we show marginalized posterior one-dimensional precession parameter distributions and two-dimensional parameter contours. The median values of the inferred parameters are listed in Table~\ref{precession_parameter_best_fit} in the third column including their corresponding uncertainties. 

When we utilize the apparent velocities of the ejected components, see Table~\ref{speeds}, we have $q^{\rm obs}=\beta_{\rm app}$ and $\mathbf{p}=\{t_0, P_{\rm p}, \gamma, \Omega_{\rm p}, \Phi_0, \eta_0 \}$; hence, in addition to the previous precession parameters, we can also infer the Lorentz factor $\gamma$ of the moving jet plasma components. In Fig.\,\ref{fig_corner_beta}, we depict the inferred marginalized one-dimensional precession parameter distributions and two-dimensional parameter contours. We list the median values of the constrained parameters in Table~\ref{precession_parameter_best_fit} (fourth column) including their corresponding uncertainties.

For both position angles and apparent velocities, we note whether the inferred precession parameter in Table~\ref{precession_parameter_best_fit} is strongly (s) or only weakly (w) constrained. For the case when the same parameter is strongly constrained in both inferences, we calculate its mean value since the parameter values are also consistent within 1$\sigma$ uncertainties. For the other cases, when only one inference yields strong constraints or the only available constraints (as for the Lorentz factor), we adopt only the strongly constrained parameters for the further analysis. The final parameters are listed in the last (fifth) column in Table~\ref{precession_parameter_best_fit}. 

%%%%%%%%%%%%
\begin{table*}
%\centering
\scriptsize
  \caption{Best-fit parameters based on the precession model for PKS\,1413+135. 
  From left to right, we list the parameter names, their corresponding notation, 
  the best-fit values for the inference based on the position angles, 
  the best-fit values for the inference based on the apparent velocities, 
  while the last column lists final (average) values. 
  The ``s'' and ``w'' in parantheses indicate whether the parameter constraints are stronger or weaker.}
  \label{precession_parameter_best_fit}
  \begin{tabular}{ccccc}
     \hline
     \hline
     Parameter & Notation &  Best-fit value & Best-fit value & Final\\
     &&($\eta$) &($\beta_{\rm app}$) &(best value or mean)\\
     \hline
     Reference epoch [yr] & $t_0$ & $1985.60^{+0.99}_{-0.99}$ (s) & $1984.36^{+0.70}_{-0.44}$ (s) & $1984.98
^{+1.21}_{-1.08}$\\
     Precession period [yr] & $P_{\rm p}$ & $23.66^{+1.53}_{-1.64}$ (s) & $25.69^{+0.74}_{-0.55}$ (s)& $24.68
^{+1.70}_{-1.73}$\\
     Lorentz factor & $\gamma$ & - & $4.81^{+0.38}_{-0.40}$ (s) & $4.81^{+0.38}_{-0.40}$\\
     Half-opening angle of precession cone [$^{\circ}$] & $\Omega_{\rm p}$ & $25.10^{+12.78}_{-13.21}$ (w) & $8.62^{+2.06}_{-2.56}$ (s)& $8.62^{+2.06}_{-2.56}$\\
     Angle between precession axis and l.o.s. [$^{\circ}$] & $\Phi_0$ & $97.59^{+34.94}_{-37.18}$ (w) & $8.60^{+2.11}_{-2.51}$ (s) & $8.60^{+2.11}_{-2.51}$\\
     Projected angle of cone axis in plane of sky [$^{\circ}$] & $\eta_0$ & $-79.01^{+7.54}_{-8.55}$ (s) & $-84.05^{+23.31}_{-23.87}$ (w) & $-79.01^{+7.54}_{-8.55}$\\
     \hline
  \end{tabular}
\end{table*}  

%%%%%%%%%%%%%%%%%%%%%%%%%%%%
For the case of the precession parameter inference based on the position angles of the jet components at the time of ejection, the angle between the precession cone axis and the line of sight $\Phi_0$ is not well constrained. In comparison, for the inference based on the apparent velocities, the position angle of the precession-cone axis projected on the sky plane $\eta_0$ is not constrained, while the angle $\Phi_0$ is well constrained. Thus, by combining both inferences, we can obtain satisfactory constraints for all the precession parameters. 

To demonstrate the overall applicability of the precession model to the BL Lac PKS\,1413+135, we compare the position angle and the apparent velocity evolution based on the jet precession model with the actual VLBI data (listed in Table~\ref{speeds}), see Fig.\,\ref{fig_temp_evolution_eta_bapp}. We depict the temporal evolution based on the median parameter values with a solid black line. To highlight the model parameter uncertainties, we select 1000 samples of parameter chains, for which we use the precession model to calculate the predicted evolution with time (gray lines). The comparison is shown in Fig.\,\ref{fig_temp_evolution_eta_bapp} for both the position angles and the apparent velocities in the left and the right panels, respectively, where the VLBI data points are depicted in red. In general, the precession model is consistent with the temporal evolution of observed jet component position angles and apparent velocities. %However, the number of detected moving radio components is \textcolor{red}{high - this is a quite long jet} relatively low (C0-C11) and it will be required to test this model further with more detections in the future so that the precession parameters can be constrained further.  

\subsection{Potential mechanisms for jet precession}

In the previous section we showed that the position angle and the apparent velocity evolution of the detected radio components are consistent with the precession of the jet that is characterized with the precession period of $P_{\rm p}=24.68^{+1.70}_{-1.73}$ years in the observer's frame of reference. 
During that time the jet circumscribes the cone with a half-opening angle of $\Omega_{\rm p}=8.62^{+2.06}_{-2.56}$ degrees, whose axis is positioned at $\Phi_0=8.60^{+2.11}_{-2.51}$ degrees with respect to the line of sight and its projection on the sky is at $\eta_0=-79.01^{+7.54}_{-8.55}$ degrees. 
For the adopted redshift of $z=0.253$, the inferred Lorentz factor of the intrinsic motion of plasma components is $\gamma=4.81^{+0.38}_{-0.40}$. 
The precession period of $\sim 25$ years is approximately consistent with the jet movement between the outer edges marked by the jet components C1 and C5, see Fig.~\ref{xy} [d]. 
This movement takes about $\sim 10$ years, which would represent half of the precession period (see Section~\ref{subsec_jet_component} for discussion). 

Although the jet precession model is purely kinematical, broad constraints on the potential dynamical mechanisms driving the precession are possible. Here we assume that the jet precession is efficiently linked to the precession of the underlying accretion flow. The accretion-disk precession is reflected in the jet precession, which is supported by the 3D general relativistic magnetohydrodynamical simulations \cite{2018MNRAS.474L..81L} that show that the magnetized jet direction follows the inner disc rotation axis rather than the SMBH spin axis until the alignment is reached. In BL Lac hosts a plausible mechanisms for the jet precession involves a binary supermassive black hole on subparsec scales, which will be discussed in Subsection~\ref{subsec_binary}.

Another mechanism could involve a Lense-Thirring torque acting on an accretion disc misaligned with respect to the SMBH spin, see Subsection~\ref{subsec_LT}  
(see also \cite{britzen_oj287} and \cite{britzen_var} for the comparison of both plausible mechanisms behind the jet precession on subparsec scales).

\subsubsection{Binary SMBH model: parameter constraints}
\label{subsec_binary}

For the further calculations, we assume a simplified but realistic setup where the primary SMBH with the mass $M_{\rm p}$ is orbited by a secondary SMBH with the mass $M_{\rm s}$, while the total mass of the system is $M_{\rm tot}=M_{\rm p}+M_{\rm s}$. We define the corresponding mass fractions $x_{\rm p}=M_{\rm p}/M_{\rm tot}$ and $x_{\rm s}=M_{\rm s}/M_{\rm tot}=1-x_{\rm p}$ for the primary and secondary SMBH, respectively.

As the primary SMBH surrounded by an accretion flow launching the jet is orbited by a secondary SMBH at a certain inclination $\theta$, the secondary drives the torque acting on the primary accretion disc. When averaged over the orbital period, the mean torque results in the precession motion of the disc in an opposite sense as the disc rotation. At the same time a periodic nutation torque is present that is applied at the synodic period derived from the precession and the orbital motion. The nutation torque has the same magnitude as the precession torque, however its amplitude is smaller by the ratio of precession and orbital frequencies. 

The frequency of the nutation torque is related to the frequency of the precession torque and the orbital frequency simply as \cite{1982ApJ...260..780K,2013MNRAS.428..280C},
\begin{equation}
    \omega_{\rm n}=2(\omega_{\rm orb}-\omega_{\rm p})\,,
    \label{eq_nutation_freq}
\end{equation}
where the sign of the precession frequency should be negative due to the opposite sense with respect to the orbital frequency. From the detected rotation of the jet inferred from stationary components on the timescale of 2.5-4 years, we set the nutation period to $P_{\rm n}^{\rm obs}\sim 3.25$ years. In combination with the inferred precession period of $P_{\rm p}^{\rm obs}=24.68$ years, we can estimate the orbital period of the SMBH binary from Eq.~\eqref{eq_nutation_freq} using,
\begin{equation}
    P_{\rm orb}^{\rm obs}=\frac{2P_{\rm n}^{\rm obs}P_{\rm p}^{\rm obs}}{P_{\rm p}^{\rm obs}-2P_{\rm n}^{\rm obs}}\sim 8.82\,\text{years}\,,
\end{equation}
which is expressed in the observer's frame of reference. In the BL Lac rest frame, the SMBH binary orbital period is $P_{\rm orb}=P_{\rm orb}^{\rm obs}/(1+z)\sim 7.04$ years for $z=0.253$. The orbital semi-major axis or the mutual distance of the binary components can be derived from the Kepler's third law as follows,
\begin{align}
    \frac{r_{\rm ps}^3}{P_{\rm orb}^2} =\frac{GM_{\rm tot}}{4\pi^2}, \,\quad
%    \notag\\ 
    r_{\rm ps} = 8.3\,\left(\frac{P_{\rm orb}}{7.04\,\text{years}} \right)^{2/3} \left(\frac{M_{\rm tot}}{10^8\,M_{\odot}} \right)^{1/3}{\rm mpc}\,,\label{eq_rps}
\end{align}
where we scaled the total SMBH binary mass to $10^8\,M_{\odot}$. For the total mass of $10^9\,M_{\odot}$, we get $r_{\rm ps}=17.8\,{\rm mpc}$. Hence, considering the total SMBH binary mass in the range $M_{\rm tot}=10^8-10^9\,M_{\odot}$, the binary separation is $r_{\rm ps}=8.3-17.8\,{\rm mpc}$, which corresponds to the angular scale of $\theta_{\rm ps}\approx r_{\rm ps}/D_{\rm A}\sim 2.1 - 4.5\,{\rm \mu as}$ for the adopted redshift of $z=0.253$, for which the angular diameter distance is $D_{\rm A}\simeq 813.6 \,{\rm Mpc}$. With the VLBI observations presented in this paper, the binary components would therefore remain unresolved within the core region.

In the following, we investigate how the size of the allowed parameter space among the mutual component distance $r_{\rm ps}$, the primary SMBH mass fraction $x_{\rm p}$, and the observed orbital period $P_{\rm orb}^{\rm obs}$ changes with $M_{\rm tot}$. We set two limitations for the disc-jet precession driven by the secondary SMBH, assumed to be present in the system.

(i) Firstly, with the assumption of the rigid-body primary disc precession, the outer disc radius needs to be smaller than the mutual distance between the secondary and the primary SMBH, $r_{\rm d}^{\rm out} < r_{\rm ps}$. In this case, the gravitational torque by the secondary can effectively drive it to precess with the observed precession period of $P_{\rm p}^{\rm obs}$. When the secondary orbits the primary SMBH at an inclination of $\theta$ with respect to the accretion disc midplane, the outer radius of the precessing disc may be expressed as \cite{1995MNRAS.274..987P,1997MNRAS.290..490L},
    \begin{equation}
        r_{\rm d}^{\rm out}=\left[\frac{8\pi}{3}\left(\frac{5-n}{7-2n} \right) \frac{(1+z)}{P_{\rm disc}^{\rm obs}\cos{\theta}} \frac{r_{\rm ps}^3}{\sqrt{GM_{\rm tot}}}  \right]^{2/3} \frac{x_{\rm p}^{1/3}}{(1-x_{\rm p})^{2/3}}\,.
        \label{eq_outer_disc_radius}
    \end{equation}
    In Eq.~\eqref{eq_outer_disc_radius} we associate the observed disc precession with the inferred observed jet precession, $P_{\rm disc}^{\rm obs}\approx P_{\rm p}^{\rm obs}$, which is justified by the efficient disc-jet coupling. The orbital inclination of the secondary is approximately equal to the half-opening angle of the precession cone, $\theta\approx \Omega_{\rm p}$. The polytropic index $n$ is set to the non-relativistic value of 3/2 for the following estimates.

(ii) Secondly, since the binary SMBH loses orbital energy via gravitational waves, the merger of both components will take place on the gravitational merger timescale $\tau_{\rm merge}$ in the rest frame of the source (here we neglect non-gravitational effects, such as the hydrodynamical drag due the passages of the secondary through the accretion disc). The basic condition is that the components cannot be in the final stage of the merger -- otherwise we would not be able to monitor the blazar and detect the signs of the jet precession. Hence we require that the merger timescale is larger than the orbital period of the SMBH binary, $\tau_{\rm merge}>P_{\rm orb}$ (in the rest frame of the source; this may be considered to be the necessary condition since based on the overall likelihood, the merger timescale is larger than the orbital period by several orders of magnitude). The gravitational-wave merger timescale, expressed using the primary SMBH mass fraction $x_{\rm p}$ and the total binary SMBH mass $M_{\rm tot}$, is the following \cite{1964PhRv..136.1224P},
    \begin{equation}
        \tau_{\rm merge}=\frac{5c^5}{256 G^3}\frac{r_{\rm ps}^4}{x_{\rm p}(1-x_{\rm p})M_{\rm tot}^3}\,.
        \label{eq_merger_timescale}
    \end{equation}

We assume that the primary SMBH is the more massive one, hence $x_{\rm p} \in (0.5,1)$, and we consider two cases for the total SMBH binary mass of $M_{\rm tot}=[10^8, 10^9]\,M_{\odot}$. In Fig.\,\ref{fig_obs_orbital_period}, we show the allowed set of the parameter values in the volume $\log{x_{\rm p}}-\log{r_{\rm ps}} - P_{\rm orb}^{\rm obs}$ considering two different values for $M_{\rm tot}$ in the left and the right panels, respectively. The set becomes smaller for the larger total SMBH mass. The inferred observed orbital period of the binary, $P_{\rm orb}^{\rm obs}=8.82$ years, which is based on the detected jet rotation (nutation), is consistent with the observed jet precession for a certain range of the primary SMBH mass, which we summarize in Table~\ref{tab_bin_params}. For both of the total mass values, the $x_{\rm p}$ range is comparable, $x_{\rm p}\in (0.50,0.65)$, while the mutual distance is given by Eq.~\eqref{eq_rps} and it is about $r_{\rm ps}\sim 10\,{\rm mpc}$. The merger timescale can be numerically estimated as follows,
\begin{equation}
    \tau_{\rm merge}\simeq 11.1\,\left(\frac{r_{\rm ps}}{8.3\,{\rm mpc}} \right)^4 \left(\frac{x_{\rm p}}{0.5} \right)^{-1}\left(\frac{x_{\rm s}}{0.5} \right)^{-1} \left(\frac{M_{\rm tot}}{10^8\,M_{\odot}} \right)^{-3}{\rm Myr}\,,
\end{equation}
and it becomes clear that it can differ by one and half orders of magnitudes, becoming progressively smaller towards larger total SMBH binary masses. We show the change in the merger timescale for a different total SMBH binary mass in Fig.\,\ref{fig_obs_orbital_period} (bottom panels), where in an analogy to the orbital period of the binary (in the observer's frame), we consider the merger timescale of the system as a function of the primary SMBH mass fraction $x_{\rm p}$ and of the mutual distance of the components $r_{\rm ps}$. We show the merger timescale in the observer's frame in the bottom panels of Fig.\,\ref{fig_obs_orbital_period} for the two values of the total SMBH binary mass ($10^8$, $10^9\,M_{\odot}$) in the left and the right panels, respectively.  

\begin{table}
    \centering
    \caption{Summary of the SMBH binary parameters that are consistent with the observed precession and nutation (rotation) timescales. We include (from the left to the right): the total SMBH binary mass, the range for the primary SMBH mass fraction $x_{\rm p}=M_{\rm p}/M_{\rm tot}$, the distance of the components $r_{\rm ps}$, the observed orbital period $P_{\rm orb}^{\rm obs}$, and the merger timescale $\tau_{\rm merge}$. }
    \begin{tabular}{c|c|c|c|c}
    \hline
    \hline
     $M_{\rm tot}\,[M_{\odot}]$    & $x_{\rm p}$ range & $r_{\rm ps}$ [mpc] & $P_{\rm orb}^{\rm obs}$ [yrs] & $\tau_{\rm merge}$ [yrs] \\
     \hline 
     $10^8$    & (0.50,0.65)   &  8.3   & 8.82  &  $(11.1 - 12.2)\times 10^6$  \\
     $10^9$    & (0.50,0.65)  &  17.9  & 8.82   &  $(2.4-2.6)\times 10^5$  \\
     \hline    
    \end{tabular}
    \label{tab_bin_params}
\end{table}

\subsubsection{Misaligned accretion flow: Lense-Thirring precession}
\label{subsec_LT}

Another source of the accretion disc precession could be a small misalignment between the disc plane and the equatorial plane of the single SMBH, which is equivalent to saying that the accretion disc orbital momentum is misaligned with respect to the SMBH spin. The misalignment by the angle $\psi$ could be caused by specific boundary conditions beyond the outer radius of the accretion disc, such as the preferential feeding of the accretion flow within a narrow range of inclinations due to the disc-like distribution of stars in the nuclear star cluster \cite{2009ApJ...697.1741B,2014ApJ...783..131Y,2020ApJ...896..100A,2022ApJ...932L...6V}, which can supply a significant amount of the accretion rate at the Bondi radius for advection-dominated accretion flows \cite[ADAFs;][]{2018MNRAS.478.3544R,2020ApJ...896L...6R}.

Due to the misalignment, the accretion disc is driven to precess by differential Lense-Thirring (LT) torques that induce warps in the flow. For a geometrically thick disc, warps propagate as bending waves at approximately the local sound speed, and hence the timescale of propagation is smaller than the viscous timescale. Because of the effectively fast propagation throughout the whole disc body, the induced precession proceeds similarly as for a rigid body. In that case, we can express the Lense-Thirring precession period as \cite{2012PhRvL.108f1302S},

\begin{align}
    P_{\rm p}^{\rm LT}(a_{\bullet}) =2 \pi \sin{\psi} \left(\frac{J}{N} \right)
    %\,\notag\\
    =\frac{\pi GM_{\bullet}(1+2s)}{c^3 a_{\bullet}(5-2s)} \frac{r_{\rm out}^{5/2-s}r_{\rm in}^{1/2+s}[1-(r_{\rm in}/r_{\rm out})^{5/2-s}]}{1-(r_{\rm in}/r_{\rm out})^{1/2+s}}\,,
\end{align}
where $J$ is the total angular momentum of the disc, $N$ is the integrated Lense-Thirring torque across the whole disc, $a_{\bullet}$ is the dimensionless SMBH spin, $r_{\rm in}$ and $r_{\rm out}$ are the inner and the outer radii of the accretion disc, respectively, and $s$ stands for the slope of the radial dependence of the accretion-disc surface density, $\Sigma(r) \propto r^{-s}$. The main goal of this analysis is to verify whether the inferred precession period of the jet $P_{\rm p}$ could be consistent with the LT precession period for the realistic accretion flow radial extent, its surface-density profile, the SMBH spin and its mass.

A number of parameters needs to be constrained.
For the precessing inner accretion flow we assume an outer radius in the range $r_{\rm out}\simeq 10-1000\,r_{\rm g}$, 
we hence adopt the representative values of $r_{\rm out} \in \{10, 100, 1000\}\,r_{\rm g}$ with
the gravitational radius $r_{\rm g}=GM_{\bullet}/c^2$.
For the black hole mass we consider a range $M_{\bullet}=10^8-10^9\,M_{\odot}$.

For the inner disc radius $r_{\rm in}$ we assume that it is associated with the innermost stable circular orbit for massive particles, 
$r_{\rm in}=r_{\rm ISCO}(a_{\bullet})=\xi_{\rm ISCO}(a_{\bullet})r_{\rm g}$.
Hence it depends on the SMBH dimensionless spin, defined via the angular momentum of the SMBH, $J_{\bullet}=GM_{\bullet}^2|a_{\bullet}|/c^2$.
We adopt the values in the range $-1\leq a_{\bullet} \leq +1$, where negative values correspond to a retrograde disc rotation with respect to the SMBH spin.

For the dimensionless ISCO radius we adopt $\xi_{\rm ISCO}=3+A_2 \mp [(3-A_1)(3+A_1+2A_2)]^{1/2}$,
where $A_1=1+(1-a_{\bullet}^2)^{1/3}[(1+a_{\bullet})^{1/3}+(1-a_{\bullet})^{1/3}]$ and $A_2=(3a_{\bullet}^2+A_1^2)^{1/2}$. 
The '-' sign corresponds to the prograde SMBH spin, while the '+' sign represents the retrograde SMBH rotation. 
Hence, for $a_{\bullet} \in \{-1,0,+1\}$, $\xi_{\rm ISCO} \in \{9,6,1\}$. 

Finally, for the slope of the disc surface density we assume a power-law, considering that for BL Lac sources the relative accretion rate is typically 
sub-Eddington, and,
as a consequence, the accretion flow is typically advection-dominated and geometrically thick \cite{britzen_oj287,britzen_var}. 
Such a magnetized, advection-dominated accretion flow (ADAF, \cite{2014ARA&A..52..529Y}) can support the disc outflow, its collimation and acceleration, 
and the formation of a relativistic jet (see e.g. for 2D and 3D GRMHD simulations \cite{2021ApJ...917...43S}). 
For an ADAF, the accretion rate is $\dot{M}\sim 4\pi r h v_{\rm r}(r) \rho_{\rm ADAF}(r)$, 
with the radial velocity typically $v_{\rm r}\sim \alpha \sqrt{GM_{\bullet}/r}$ 
and a scale-height is $h\approx r$, 
so that the scale-height-to-radius ratio at any point is approximately unity. 
Considering these relations and also the conservation of mass accretion flux along the disk, $\dot{M}\approx \text{const}$, 
we obtain $\rho_{\rm ADAF}(r)\propto r^{-3/2}$, 
from which $\Sigma\approx \rho h\propto r^{-1/2}$, hence $s\approx 1/2$. 
This slope may be shallower, for example when a disc outflow is present \cite{2014ARA&A..52..529Y}, 
however, here we adopt $s=1/2$, corresponding to the accretion-only case.

In Fig.\,\ref{fig_LT_period} we compare the Lense-Thirring precession period $P_{\rm p}^{\rm LT}$ with the inferred precession period in the rest frame (red line; $P_{\rm p}\approx19.7$ years) 
for two different SMBH masses, $M_{\bullet}=10^8\,M_{\odot}$ and $M_{\bullet}=10^9\,M_{\odot}$ (in the left and the right panels, respectively),
and three different outer radii of the accretion disc. 
We see that best consistency is reached for $r_{\rm out}\sim 100\,r_{\rm g}$ when the SMBH spin is $a_{\bullet}\sim +0.0756$ and $a_{\bullet}\sim -0.0828$ for $M_{\bullet}=10^8\,M_{\odot}$ and $a_{\bullet}\sim +0.532$ for $M_{\bullet}=10^9\,M_{\odot}$. 
For the smaller radial extent of the disc, the SMBH spin would be too low, while for larger outer radii the SMBH spin would need to be progressively higher. 
For $r_{\rm out}\sim 10^3\,r_{\rm g}$ we find no overlap between the LT precession period and the inferred jet precession period for both SMBH masses. 
Considering the inferred jet precession of $P_{\rm p}\simeq 24.69/(1+0.253)\sim 19.7$ years in the rest frame, allows us to place an upper limit on the size of the precessing ADAF-like accretion 
flow considering the maximum allowed spin of $|a_{\bullet}|=1$. 
For $M_{\bullet}=10^8\,M_{\odot}$, we obtain $r_{\rm out}=294-900\,r_{\rm g}$, corresponding to the maximum retrograde and prograde SMBH spin, respectively. 
For a larger SMBH mass, $10^9\,M_{\odot}$, the possible range for the outer disc radius becomes narrower, $r_{\rm out}=90-280\,r_{\rm g}$, see also Fig.\,\ref{fig_LT_period} for comparison.

%--------------------------------------------------------------------------

In Fig.\,\ref{fig_prec_nut_lc}, we show the best-fit model of the 15 GHz radio emission evolution with the reduced $\chi_{\rm r}^2=824$ for the total degrees of freedom of 1019.

\begin{figure}
    \centering
    \includegraphics[width=11cm]{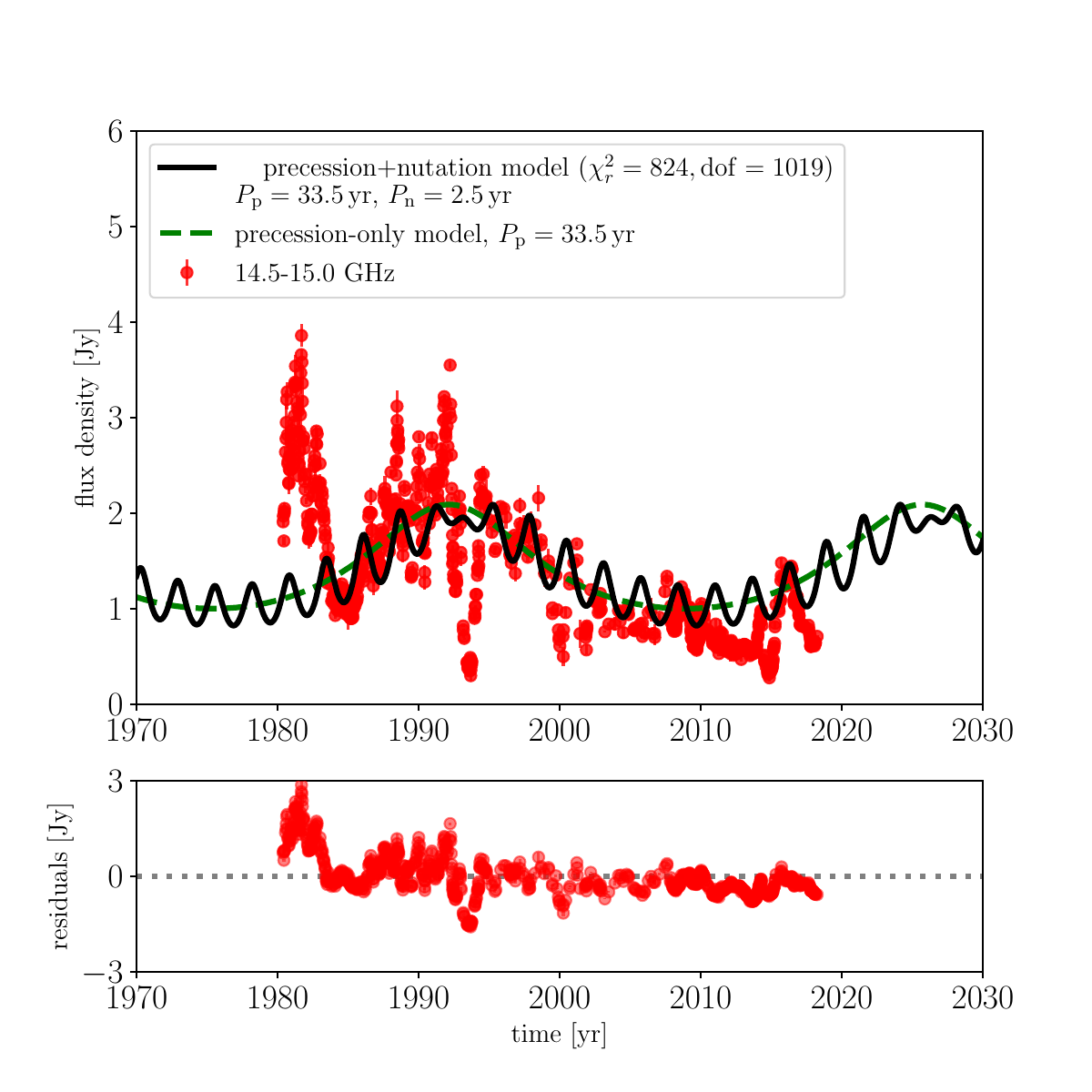}
    \caption{Best-fit precession and nutation model (solid black line) for the 15 GHz radio light curve (red points). 
    The inferred precession period is $P_{\rm p}\simeq 33.5$ years while the best-fit nutation period is $P_{\rm n}\simeq 2.5$ years. 
    The green dashed line stands for the precession-only model, for which we fixed all the parameters, except for the jet base flux and the reference epoch.
    The bottom panel shows the best-fit residuals in Jy.}
    \label{fig_prec_nut_lc}
\end{figure}

%%%%%%%%%%%%%Precession%%%%%%%%%%%%%%%

\section{Gravitational lensing of the BL Lac object}
\label{lensing_theory}
As reported in Section~\ref{images_lensing}, we find observational evidence for gravitational lensing of PKS\,1413+135. 
%{\textcolor{red}{\bf CF: I find this a contradiction, "possibility" and "evidence".}}
Gravitational lensing of a source (our radio source) by an intervening galaxy (the spiral galaxy) results from the curvature of space due to the gravitational potential of the massive galaxy~\cite{Wambsganss}.
As photons travel from a distant source along this warped spacetime, the change in alignment of the photon paths may cause multiple images to appear, commonly referred to as strong lensing.
The multiplicity, separation, and magnification of these images will differ depending on the alignment and distances.
Many known lenses with large image separation (e.g. $\geq$ 1 arcsec) have lens and source at significantly different redshifts.
In certain, very rare cases, one may even have 3 aligned galaxies~\cite[e.g. the "Jackpot" lens J0946+1006][]{Jackpot}.
However, there are likely many lens and source pairs which have similar redshifts and therefore a low image separation.

The size scales of gravitational lensing by galaxies may be estimated by the Einstein radius of the lens in the source plane, but requires some knowledge of the distances to the lens and the source.
For a compact object, the angular Einstein radius is given as
\begin{equation}
\label{einstein_radius}
    \Theta_{\rm E} = \sqrt{\frac{4 G M}{c^2} \frac{D_{\rm LS}}{D_{\rm OS} D_{\rm OL}}} ,
\end{equation}
where $M$ is the mass of the lens enclosed within the Einstein radius, $G$ and $c$ are the gravitational constant and the speed of light, respectively.
The angular diameter distances $D_{\rm{i, j}}$ in a flat universe between either two of observer, source, or lens are given as
\begin{equation}
    \label{angular_diameter_distance}
    D(z_{1}, z_{2}) = \frac{c}{(1 + z_{2})}\int_{z_{1}}^{z_{2}} \frac{dz'}{H_{0} \sqrt{ \Omega_{\rm{m}, 0} (1 + z')^{3} + \Omega_{\Lambda, 0}}} ,
\end{equation}
\cite{Peebles93},
where $z_{1}, z_{2}$ is the redshift of objects labeled 1 and 2, respectively, $H_{0}$ is the Hubble constant, and $\Omega_{i, 0}$ represents the $i$-th component's (e.g. baryonic matter, dark energy, curvature, etc.) energy fraction in the Universe at our current epoch.
This also defines the angular diameter distance difference when $z_{1}$ is the redshift of the lens and $z_{2}$ is the redshift of the source.
We note that the angular diameter distance difference on cosmological scales often differs from the simple difference of angular diameter distances due to the expansion of the Universe over the light travel time.

\begin{figure}
    \centering
    \includegraphics[width=0.5\linewidth]{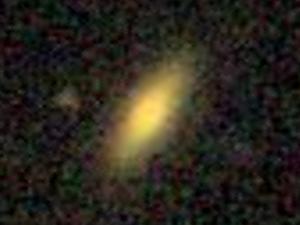}
    \caption{DESI optical image of PKS\,1413+135 from DESI legacy survey DR 10, image provided by \href{https://alasky.cds.unistra.fr/hips-image-services/hips2fits}{https://alasky.cds.unistra.fr/hips-image-services/hips2fits}. The image size is 22 x 17 arcsec.}
    \label{fig_desi_dr10_PKS1413}
\end{figure}

Observations of PKS\,1413+135 in optical bands may help constrain the size of the lensed blazar.
Imaging from DESI Legacy Survey DR10 has shown that there are no identifiable lensing features on the arcsec scale as evident in Fig.~\ref{fig_desi_dr10_PKS1413}.
However, this does not rule out that it may be an unresolved gravitational lens with image separation on the sub-arcsec scale.

We use two approaches to modeling the lensing of PKS\,1413+135 within this work to understand if it provides an explanation to our observations. 
We briefly discuss the power of an Einstein ring and what we can learn about the system, and the possibility of how microlensing may impact our results.
Our first model fits two Single Isothermal Ellipsoid (SIE) lenses and a S\'{e}rsic elliptical light profile using \href{https://github.com/lenstronomy/lenstronomy}{Lenstronomy}~\cite{lenstronomy1, lenstronomy2}, a publicly available lensing software written in Python that is fully documented and well tested. 
Using a Monte-Carlo Markov Chain (MCMC) optimization we constrained various lensing parameters based on the observed S-band components at all epochs, under the priors that the blazar is at a redshift of 0.5 as discussed in~\cite{lamer1999} and~\cite{Vedanthamb}, the lens is the spiral galaxy at 0.247, and the blazar is a single jet in the source plane.

Our second model inverted the lensing equation to trace the L-band and S-band components back to the source plane under the assumption of a single lens (either a point source lens, singular isothermal sphere, and a cored isothermal sphere) located at the center of the apparent L-band ring.
This allowed us to trace back the de-lensed components and constrain a mass of the spiral galaxy and a redshift of the blazar.

\subsection{Einstein ring considerations}

Applying Equation (\ref{einstein_radius}) to our system while considering the size of the ring structure, we may solve for the required distance between the gravitational lens and the radio source:
\begin{equation}
\label{einstein_radius_for_our_source}
    \Theta_{\rm E} = \left(\frac{M}{10^{11.09}\rm M_{\odot}}\right)^{1/2} 
                     \left(\frac{D_{\rm OL} D_{\rm OS} / D_{\rm LS}}{1 \rm Gpc} \right)^{-1/2} {\rm arcsec} .
\end{equation}
Solving for the radio source distance $D_{\rm{OS}}$, one finds

\begin{equation}
   \left( \frac{D_{\rm OS}}{\rm Gpc}\right) = \left[ \left( \frac{D_{\rm OL}}{\rm Gpc}\right)^{-1} 
                           - 5\times10^{-5}\left( \frac{\Theta_{\rm E}}{\rm 20 mas}\right)^2 
                             \left( \frac{M}{10^{12} \rm M_{\odot}}\right)^{-1} \right]^{-1},
\end{equation}
or, in brief,
\begin{equation}
    D_{\rm OS} = \frac{1}{1-a}\,{\rm Gpc}
\end{equation}

with $a$ being the numerical value on the right of the right parenthesis, here $a = 5\times 10^{-5}$. 
Of course, $a$ is eventually a function of the lensing mass (see below).
Considering a value of $a = 0.5$ implies $D_{\rm{OS}}$ = 2 Gpc, leading to the source being far behind the lensing galaxy. 
For values $a = 0.01, 10^{-5}$, the source distances would be $D_{\rm{OS}} = 1.01, 1.00001$ Gpc, respectively. 
As $a$ approaches small values, the radio source gets closer to the lensing galaxy, and eventually must be inside the spiral galaxy.
We note that, as the radio source gets closer to the lens the thin-lens approximation used to derive equation (\ref{einstein_radius}) breaks down (e.g. a source within the lens will not be lensed in the same way).

We now consider Equation (\ref{einstein_radius_for_our_source}) for $a$ as a function of lens mass,
\begin{equation}
    a = 5\times10^{-5}\left( \frac{\Theta_E}{\rm 20\,mas}\right)^2 
                             \left( \frac{M}{10^{12} \rm M_{\odot}}\right)^{-1}.
\end{equation}
and find $a = 5 \times 10^{-2}, 5 \times 10^{-3}, 5 \times 10^{-6}$ for $M = 10^{9}, 10^{10}, 10^{13} M_{\odot}$, respectively.

The general trend shows that increasing the lens' mass decreases the radio source distance.
Therefore, a large lens mass corresponding to a galactic DM halo of $\sim 10^{13} \rm M_{\odot}$, is not compatible with the distance $D_{LS}$ derived together with the measured dimension of the Einstein ring.
A smaller mass corresponding to a supermassive black hole in the center of the lensing galaxy of $\mathcal{O} (10^{9}) \rm M_{\odot}$ would correspond to a source distance of 1.05 Gpc, thus a distance $D_{\rm LS} \simeq \rm 50\,Mpc$, which means the radio source lays beyond the spiral galaxy.
We extend this calculation to determine various Einstein radii for various lens masses and radio source redshifts, and present them in Table~\ref{table_einstein_radii} in units of mas.

\begin{table}
    \centering
    \caption{Selected Einstein radii of compact objects (in [mas]) located at $z = 0.247$ for various source planes. $R_{\rm{e}}$ scale with $\sqrt{M_{\text{o}}}$ and may be interpolated/extrapolated.}
    \begin{tabular}{l|c|c|c|c|c}
        \hline
        \hline
        $M_{\text{o}} / M_{\odot}$ & $z_{\rm{s}} = 0.25$ & 0.3 & 0.5 & 1.0 & 4.0 \\
        \hline
        $10^{4}$ & 0.03 & 0.13 & 0.21 & 0.27 & 0.30 \\
        $10^{6}$ & 0.34 & 1.30 & 2.19 & 2.67 & 2.96 \\
        $10^{7}$ & 1.07 & 4.10 & 6.93 & 8.43 & 9.36 \\
        $10^{10}$ & 33.8 & 130 & 219 & 267 & 296 \\
        $10^{11}$ & 107 & 410 & 693 & 843 & 936 \\
        \hline         
    \end{tabular}
    \label{table_einstein_radii}

\end{table}

As described in \cite{lamer1999} and \cite{Vedanthamb}, the redshift of the BL Lac must be relatively close to the spiral galaxy. 
The angular offset of the radio core with respect to the photo-center of the spiral is only $\sim$ 13 mas, and no additional images are observed.
If we assume the total mass of the spiral galaxy is relatively small, $\mathcal{O} (10^{10}) M_{\odot}$, we would expect to see at least one secondary image even when the BL Lac is at the upper limit proposed in \cite{Vedanthamb} of $z_{\rm{BL LAC}} = 0.5$. 
The separation between these images may be on the sub-arcsec scale, but this separation scales with the mass of the spiral galaxy.
However, it is also possible that the second image is de-magnified and not detectable.
We do not investigate whether or not there are additional images of the radio core which we expect to be well separated, and focus on the assumption that the redshift of the BL Lac has an upper limit of 0.5.
In some epochs, we observe radio emission in unexpected positions.
Figs.~\ref{lensing_S_L} and~\ref{collage} show radio emission near an arc which could be associated with the Einstein radius of a compact object.

\begin{figure}
    \centering
     \hspace*{-0.8cm}\includegraphics[width=14cm]{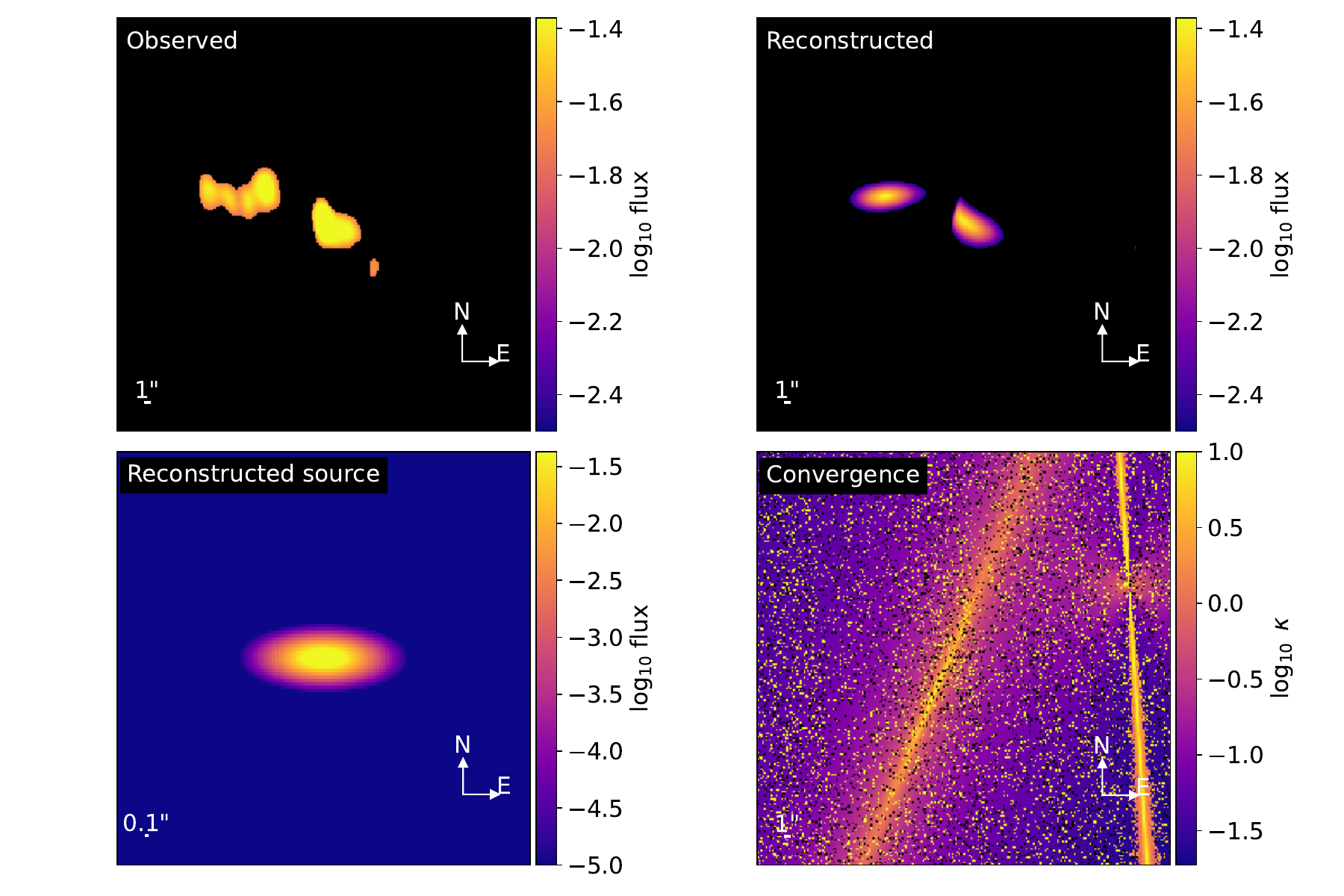}
    \caption{Best fit lens model of a small single source which is split into two apparent jet components. The upper-left panel represents the observed gaussian components of the data in the S-band with the core placed in the center of the image. The upper-right panel represents the reconstruction of these components using the best-fit parameters derived from the posteriors presented in Fig.~\ref{fig_jet_splitting_model_posteriors}. The lower-left panel represents the source morphology used to create the reconstructed image. The lower-right panel represents the convergence of the lensing model. }
    \label{fig_jet_splitting_model}
\end{figure}

\subsection{Model 1: The BL Lac counter-jet is due to gravitational lensing}
\label{subsection_lensing_creates_counterjet}

Typically, BL Lac objects are thought to be AGN with a relativistic jet aligned with our line of sight.
This relativistically boosts the emission observed from the jet and overpowers emission lines typical of AGN.
However, the observed configuration is puzzling because we do not expect to see the counter jet component in objects such as PKS\,1413+135 due to de-boosting.
To explain this, we explored the possibility that gravitational lensing can create a second image of the jet.
We did not consider fitting the full structure of the jet as this is associated with different size scales in different wavelengths, and the exact jet structure might be dependent on many nuances of the accretion flow, precession, and local environment.
Thus we opted to fit the brightest core and counter core components to show that gravitational lensing is a feasible solution.

To test this, we performed MCMC fitting of a small single source to the data observed in Fig.\,\ref{lensing_S_L}\,a).
Most importantly, we aimed to show that strong lensing by a highly elliptic object (e.g. the spiral galaxy) has the ability to create an apparent jet and counter jet with a gap separating the components.
Through initial tests, we found that a single lens would have the ability to arc the source but would not cause a separation between the two components.

By introducing a second lens we were able to produce a second distinct image.
In essence, the second lens breaks the smooth lensing potential and allows an additional distinct image to be created at the desired position.
We note that this may also be done by applying an external shear, though we wished to take advantage of explicitly modeling this lens to determine if it could also be a compact object within the spiral galaxy.
Furthermore, this second lens is well motivated by the two circular features observed in the L-band and S-band in Fig.~\ref{collage}, where the lenses are located in close proximity along our line-of-sight.

%There was some degeneracy {\cfn \bf "There was" needs to be improved, I don't understand the meaning. Could we resolve it? is it still there?} 
%between the major axis of the highly elliptic main lens and the position of the other lens.
During the fitting process, we found the model to be unable to distinguish between two configurations of the lenses.
The major axis of the most massive lens was found to either be directly parallel or perpendicular with the jet and counter-jet components, and the less massive lens was found to be nearby such that the gap between jet and counter-jet components formed.
We found that the source morphology is poorly constrained, but this is likely due to the high complexities of the true system.
In particular, we used two lenses with very different Einstein radii to simulate the gravitational potential of the spiral galaxy and a second compact object.
We asserted that the secondary lens must have a mass less than 10 per cent of the more massive lens in order to remove aliasing in MCMC chains which could interchange the roles of the two lenses.

Fig.\,\ref{fig_jet_splitting_model} illustrates the results of our fitting procedure.
The S-band data is presented in the top left panel, and our modeled image is illustrated in the top right panel. 
This model does not capture all intricacies of the data but shows the one important feature: gravitational lensing of a single source can create two features resembling the observed jet and counter-jet components. 
The bottom left panel represents the reconstructed source morphology, which was constrained to a small and elliptical object to approximate the expected morphology of the jet core.
The bottom right panel represents the convergence of the lenses, which is proportional to the projected mass distribution.

The main lens was found to take a highly eccentric mass profile, similar to what is expected of an edge-on spiral galaxy.
We limited the secondary lens mass to have an effective mass of a small fraction of the primary lens mass, and note that the secondary lens does not provide any flux or spectrum visible over the spiral galaxy or radio source. 
This leaves us without information regarding its distance or even association with the spiral galaxy.
It could be a supermassive black hole offset from the spiral galaxy, a massive dark matter halo, or some other over-dense region.
The true lensing configuration is likely much more complex, but we use this to illustrate that gravitational lensing has the potential to produce jet and counter jet like components from a single jet source.

The posteriors of this MCMC fitting process with 2000 walkers for 20000 iterations after a burn-in time of 30000 iterations for selected parameters are illustrated in Fig.~\ref{fig_jet_splitting_model_posteriors}, which we place in the Appendix~\ref{MCMC_appendix} for readability.
The full set of posteriors contains 16 parameters, though we draw the reader's attention to five important parameters.
These are (i) the approximate size of the reconstructed source $R_{\rm{s}}$, the Einstein radius of (ii) the main lens and (iii) the additional lens $\theta _{\rm{E, l1}}$ and $\theta_{\rm{E, l2}}$, respectively, and the ellipticities of the main lens, (iv) $e1_{\rm{l1}}$ and (v) $e2_{\rm{l2}}$.
The remainder of the posteriors are presented in Appendix~\ref{MCMC_appendix}.

The source radius and the Einstein radii are in units of mas.
The ellipticities are dimensionless such that $e1 = (1-q)/(1+q)\cos(\phi) \text{ and } e2 = (1-q)/(1+q)\sin(\phi)$, where $q$ is the ratio of minor to major axes, and $\phi$ is the orientation angle.
We set our priors on these parameters such that $R_{\rm{s}} \in (0, 5)$ mas, $\theta _{\rm{E, l1}} \in (2, 1000)$ mas,
$\theta _{\rm{E, l2}} \in (0, 20)$ mas, $e1_{\rm{l1}} \in (-5, 5)$, and $e2_{\rm{l2}} \in (-5, 5)$.

The posteriors over these parameters represent tens of millions of lensing models, where a goodness of fit is computed between each model output and the true data.
The posterior for $\theta _{\rm{E, l1}}$ represents the Einstein radius of the major lens (e.g. the lensing potential of the spiral galaxy), where we found this to be 603.86 $^{+236.45}_{-153.23}$ mas, corresponding to a mass of $M_{\rm{spiral}} = 10^{10.88_{-0.25} ^{+0.29}} M_{\odot}$.
The secondary lens was found to have an Einstein radius $\theta_{\rm{E, l2}} = 11.71^{+5.13}_{-3.67}$ mas, corresponding to a mass of $10^{7.46^{+0.32}_{-0.33}} M_{\odot}$.

We found $R_{\rm{s}} = 3.17^{+0.73}_{0.93}$ mas corresponding to $19.27^{+4.44}_{-5.65}$ pc for the source at redshift 0.5.
The ellipticities of the main lens inform us that the axis ratio between the major and minor axes may be described as $q = \frac{1 - \sqrt{e1^{2} + e2^{2}}}{1 + \sqrt{e1^{2} + e2^{2}}} = 0.18$, but the uncertainty ranges are extremely large.
Notably, the ellipticity parameter $e1_{\rm{l1}}$ may have a bimodal distribution at $\approx \pm 2$, hinting of a degeneracy due to symmetry.

\subsection{Model 2: Source-plane reconstruction}
\label{source_plane_reconstruction}
To investigate the origin of the unusual radio morphology of PKS\,1413+135, we reconstructed the source-plane positions of the VLBI model components under three simple axisymmetric lens models: a point-mass lens (PML), a singular isothermal sphere (SIS), and a cored isothermal sphere (CIS; also referred to as a non-singular isothermal sphere).
The results are presented in Fig.~\ref{fig:reconstruction}. 
In all cases the reconstruction is based on the lens equation
%\begin{equation}
$\boldsymbol{\beta}=\boldsymbol{\theta}-\boldsymbol{\alpha}(\boldsymbol{\theta})$,
%\label{eq:lens_equation_general}
%\end{equation} 
where $\boldsymbol{\beta}$ is the source-plane angular position of the source component, $\boldsymbol{\theta}$ is the observed image-plane angular position, and $\boldsymbol{\alpha}$ is the deflection angle caused by the lens. 
We define the vector relative to the lens centre $\boldsymbol{\theta}_{\rm L}$ as $\boldsymbol{x}=\boldsymbol{\theta}-\boldsymbol{\theta}_{\rm L}$. 
So, that the deflection angles for the three considered models are given by 
\begin{equation}
\boldsymbol{\alpha}_{\rm PML}=
\frac{ \theta_{\rm E}^{2} \boldsymbol{x}}{x^{2}}, \quad 
\boldsymbol{\alpha}_{\rm SIS}=
\frac{\theta_{\rm E} \boldsymbol{x}}{x}, \quad 
\boldsymbol{\alpha}_{\rm CIS}=
\frac{\theta_{\rm E}\boldsymbol{x}}{\sqrt{x^{2}+\theta_{\rm c}^{2}}}, 
\label{eq:deflection}
\end{equation}
where $\theta_{\rm E}$ is the Einstein radius and $\theta_{\rm c}$ is the lens core radius. 
In the limit $\theta_{\rm c}\rightarrow 0$, CIS model reduces to the SIS case. The CIS model therefore preserves the overall geometry of an isothermal lens while removing the singular behavior at the center. 

The lens position is inferred from the circular L-band morphology (shown as well in Fig.\,\ref{arman_lens_flux}), which follows a nearly perfect circle centered at ${\theta}_{\rm L}\approx(-7,-80)$ mas with an Einstein radius of $\theta_{\rm E}\approx 80$ mas. For the CIS model we adopted a core radius $\theta_{\rm c}=20$ mas.
As could be seen from Fig.~\ref{fig:reconstruction}, all three models map the observed components into a comparable elongated and compact source-plane configuration, with the PML giving the most elongated and the CIS model giving the most compact delensed source.

%%%%%%%%%%%%%%%%%%%%%%%%%%%%%%%%%%%%

\begin{figure}
    \centering
\subfigure{\includegraphics[width=14cm]{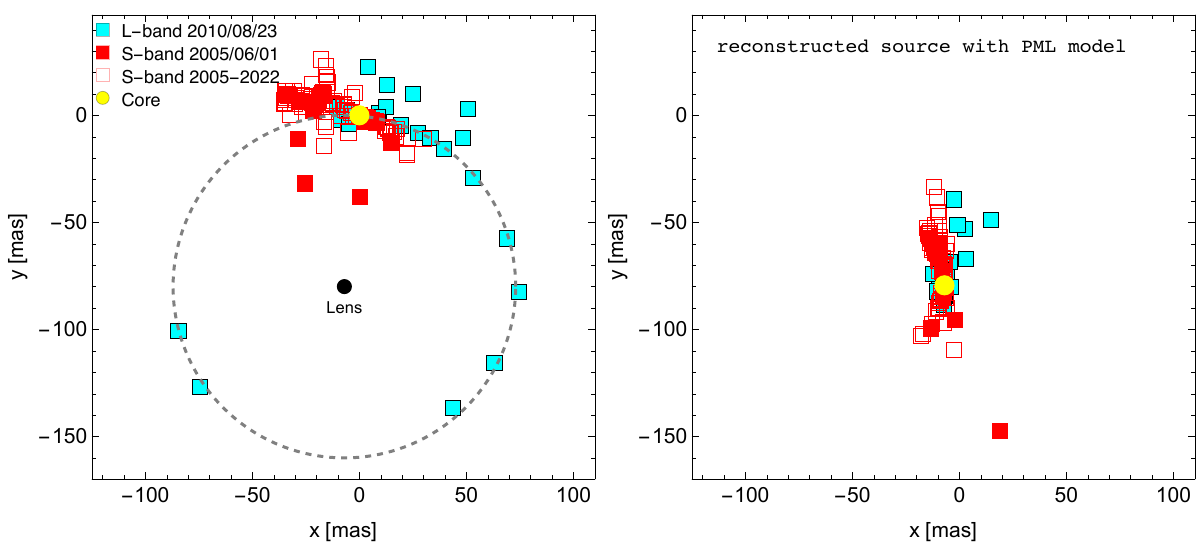}}\\
\subfigure{\includegraphics[width=14cm]{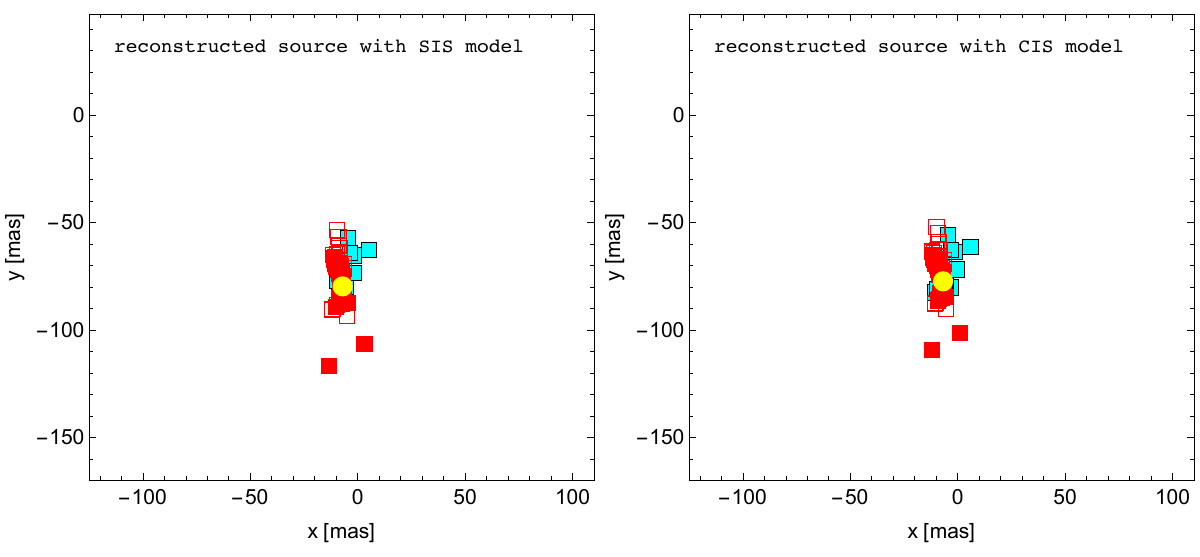}}
    \caption{Top left panel: observed image-plane component positions at L-band (cyan), S-band epoch 2005/06/02 (filled red), and S-band 2005–2022 (open red), with the adopted lens position (black dot) and the dashed Einstein circle with radius $\theta_{\rm E} = 80$ mas. Other panels: reconstruction of the source-plane positions of VLBI model components obtained using different lens models (PML, SIS, and CIS).}
    \label{fig:reconstruction}
\end{figure}

%%%%%%%%%%%%%%%%%%%%%%%%%%%%%%%%%%%%
\subsubsection{Delensed flux density of the radio core}
In addition to the source position reconstruction, we also consider the effect of the gravitational lens on the observed radio light curve of the core component. Since gravitational lensing conserves surface brightness, the observed flux-density of an unresolved component is magnified by a factor $\mu$, which strongly depends on the chosen lens mass profile and the image position relative to the lens center. To recover the intrinsic, delensed light curve of the core, we divide the observed flux-density by the corresponding magnification factor for each lens model.

Based on the core position and the previously established lens parameters, the total unresolved magnifications are calculated to be $\mu$ = 16.9 for the CIS model, $\mu$ = 131.1 for the PML model, and $\mu$ = 262.7 for the SIS model. Fig.~\ref{fig:flux_reconstruction} shows the observed temporal evolution of the core brightness, alongside the reconstructed source-plane light curves. While the temporal variability is intrinsic to the AGN, the absolute magnitude of these flux variations is scaled down significantly in the source plane. 
It is important to note that the choice of the lens mass profile yields an order-of-magnitude difference in the inferred intrinsic luminosity. The more realistic CIS model, with its finite central density, provides the most conservative magnification. 

\begin{figure}
%    \centering
 \subfigure{\includegraphics[width=7.4cm]{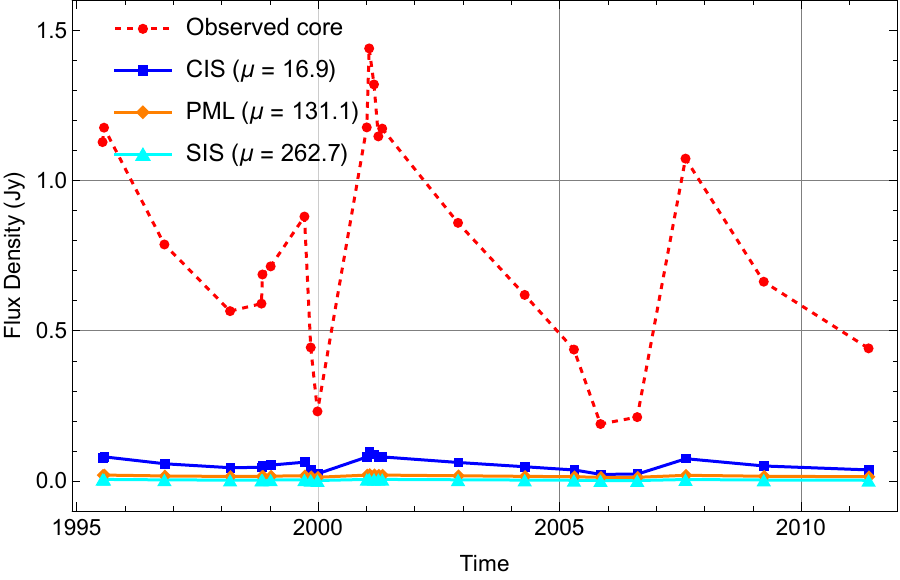}}
  \subfigure{\includegraphics[width=7.4cm]{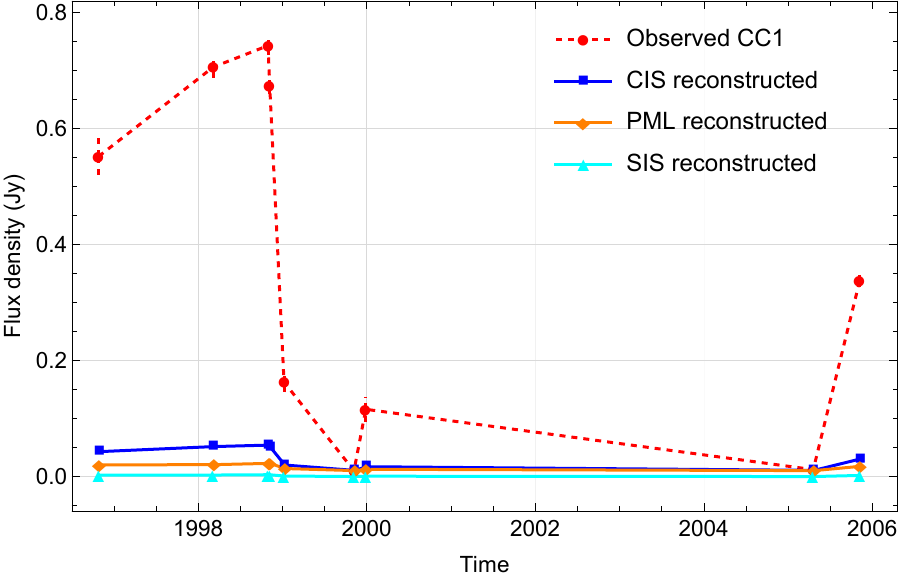}}
\caption{Observed and delensed 15 GHz light curves of the radio core (left) and the counter-jet component CC1 (right) in PKS\,1413+135. The red dashed lines represent the observed flux-density over time. The solid lines show the intrinsic, delensed flux density reconstructed under three different lens models: CIS, PML, and SIS with corresponding magnification factors $\mu$ of the core. }
\label{fig:flux_reconstruction}
\end{figure}

%%%%%%%%%%%%%%%%%%%%%%%%%%%%%%%%%%%%

The radio core of a blazar is typically the most compact, and bright flat-spectrum radio feature located at the base of the relativistic jet close to the supermassive black hole. The radio core is not identical with the central supermassive black hole.
The position of the flat spectrum radio core in PKS\,1413+135 is confirmed by MOJAVE spectral studies\footnote{https://www.cv.nrao.edu/MOJAVE/spmaps\\/1413+135.2006\_08\_09\_alpha\_paper\_gray.png}. 
Thus, a confusion of the radio core with a lensed jet component can be ruled out.

%%%%%%%%%%%%%%%%%%%%%%%%%%%%%%%%%%%%
\subsubsection{Determination of the source redshift} 
\label{sec:redshift}
%%%%%%%%%%%%%%%%%%%%%%%%%%%%%%%%%%%%

Using the three source-reconstruction models discussed above, we find a consistent Einstein radius of approximately $\theta_{\rm E} \simeq 80$ mas. Since the three models yield essentially the same Einstein scale, they also imply the same effective lensing mass. We therefore estimate the lens mass as a function of the unknown source redshift $z_s$, while fixing the lens redshift to the value of the intervening spiral galaxy at $z_{\rm lens}=0.247$.

Figure\,\ref{fig:lens-mass-z} shows the resulting dependence of the effective lensing mass on source redshift for $\theta_{\rm E}=82.3\pm 9.3$ mas. The inferred mass decreases as $z_s$ moves away from the lens approaching a broad plateau at $\sim 10^{9} M_{\odot}$ for sources well behind the lens. This implies that these reconstructions rule out a low-mass compact lens. 

On the other hand, larger lens masses move the required source redshift closer to the lens redshift. For $M_{\rm lens} \sim 10^{10} M_{\odot}$, the source may lie only slightly behind the lens plane. Interestingly, for $M_{\rm lens} \gtrsim 10^{11} M_{\odot}$ the required source-lens separation becomes very small, so that the emitting jet and the lensing mass could plausibly belong to the same galactic system. 
We therefore conclude that our models favor an effective lensing mass in the range $\sim 10^{9}$--$10^{11} \, M_{\odot}$, depending on the unknown location of the source relative to the foreground spiral galaxy.

According to \cite{combes}, the spiral galaxy located in front of the blazar PKS\,1413+135 has an order-of-magnitude estimated total mass of approximately 3$\times 10^{10}$ M$_{\odot}$, inspired
by \cite{McHardy}, who performed precise HST photometry of PKS\,1413+135.
However, due to a strong dust lane in this edge-on galaxy and because the true central brightness is not known, the exponential scale-length derived might be too large.

\cite{combes} derived R$_{D}$= 7.8\,kpc by applying a disk-only interpretation (see \cite{McHardy}, their Table~1). 
\cite{combes} adopt the Freeman law, since this High-Surface Brightness (HSB) galaxy must fit the constant $\mu_{0}$ of 21.65 $mag/sec^{2}$. 
Making use of the relation -M$_{\rm disk}$ = 16.93 + 5 log(R$_D$) 
(cf Eq.~(22) in \cite{freeman}),
M$_{\rm disk}= -21.39$ is obtained, resulting in a luminosity of 3$\times 10^{10}$ L$_{\rm sun}$.
Then, assuming M/L = 1, this gives a mass of 3$\times 10^{10}$ M$_{\rm sun}$, however with large uncertainties, since M/L etc. are not known (F. Combes, private communication).

Considering this lens mass and the uncertainties in the L-band ring size of 82.3 $\pm$ 9.3 mas, the new estimate for the redshift of PKS\,1413+135, for a spiral-galaxy lens mass of $3\times 10^{10} M_\odot$, is $z=0.253\pm 0.001$. 

\section{Neutrino candidate counterpart blazars appear to be gravitationally lensed}
\label{neutrinos}
The origin of high-energy cosmic neutrinos is still debated (e.g., \cite{abbasi,ambrosone,guo,halzen,herrera,plotko}). Neutrino emission originating from shocks in relativistic AGN jets considering a numerical multizone framework for leptohadronic modeling has been recently demonstrated by \cite{Bhuyan2026}. 

PKS\,1413+135 is reported to be gravitationally lensed \cite{garrappa}. We indicate the time of the neutrino detection in Fig.\,\ref{aller}. Although gravitational lensing is a rare phenomenon, signatures of gravitational lensing have been detected in four IceCube neutrino emitting candidate counterpart blazars so far \cite{britzen_1717, britzen_txs, britzen_2233,britzen_0735}. It seems we are more likely to observe a neutrino from a gravitationally lensed source because photons as well as neutrinos are lensed. Lensing enhances the neutrino flux. This signal amplification is the main observable signature of neutrino lensing.

To study these lensed neutrinos further is of utmost importance for fundamental physics. Cosmic neutrinos experiencing gravitational lensing offer a complementary means to investigate the properties of curved space–times e.g., \cite{wang}. Lensing-affected oscillation probabilities exhibit a clear dependence on the neutrino mass hierarchy and the absolute value of the lightest neutrino mass. Strong-field gravitational lensing seems to amplify these effects.

While the details of the neutrino generating mechanism can not be determined based on the here presented analysis, lensed blazars appear more likely to be detected as neutrino emitters compared to the un-lensed blazars which might - intrinsically - produce neutrinos as well.

\section{Conclusions}
\label{conclusions}
The BL Lac Object PKS\,1413+135 displays several atypical phenomena from radio rings, jet component position angle and apparent velocity variations, recurrent dips in the radio light curves, to neutrino emission. Based on the here presented analysis, we infer the following conclusions: 
\begin{itemize}
\item PKS\,1413+135 is gravitationally lensed by an intervening spiral galaxy at z=0.247. This is suggested based on two rings detected in VLBA images observed at S- and L-band. In particular, the size of the observed ring at L-band (2010/08/23) matches the Einstein radius of the lensing galaxy under the assumption that the spiral galaxy is $3 \times 10^{10} M_{\odot}$ and PKS\,1413+135 is at z=0.253 $\pm$ 0.001.
Additionally, the size of the observed ring at S-band (2005/06/02) is indicative of strong lensing by a supermassive black hole with mass 10$^8$ M$_{\odot}$. 
We conclude that PKS\,1413+135 is located \textit{behind} the spiral galaxy.
Modeling and delensing illustrates that gravitational lensing can make a blazar-jet appear to have a counter-jet.
While lensing is certainly achromatic, the geometrically structured source pattern, together with a variation in emission frequency, will naturally lead to a complex
lensing image, that may look different at different frequencies (see also \cite{britzen_0735}).
\item Delensing the flux-density reveals a rather flat light-curve with little intrinsic variability. In particular, delensing removes the accentuated and atypical dip in flux-density observed between 1999 and 2000. This finding nicely confirms our result derived from the kinematic analysis of the VLBA observations of the jet. The counter-jet is an image of the jet caused by gravitational lensing.  The dip is caused by this lensed first counter-jet component dropping in flux-density. We thus solve the enigma regarding the atypical flux-density dips in PKS\,1413+135. At least the 1999-2000 dip is due to gravitational lensing. 
\item Our detailed study of the jet kinematics at 15 GHz reveals evidence for apparent superluminal motion which increases steadily with time for jet components C0 - C7. To the best of our knowledge, this has only been observed in rare cases before, e.g., for OJ\,287 \cite{britzen_oj287}. Similar to OJ\,287, a precessing jet explains this phenomenon. In addition, we find apparently stationary features, which move on bow-like paths (almost perpendicular to the main jet ridge line), which resemble parts of rings. Indeed, one of these stationary features appears as part of the S-band ring-structure. We consider the atypical motion, as well as the coincidence with the higher flux-density, and the cross-identification with a feature on the S-band ring, as further signatures of gravitational lensing.
\item Based on modeling of jet precession we find that jet precession (+ nutation) reproduces the general trend of the light-curve. To model the 15 GHz light-curve in more detail, a model taking precession as well as gravitational lensing into account, is required. We assume, that gravitational lensing causes bigger effects (i.e., light bending, magnification, arcs).
\end{itemize}

Finally, an IceCube neutrino (IC
220205A, \cite{garrappa}) is detected from the direction towards PKS\,1413+135. PKS\,1413+135 is the fifth IceCube neutrino emitting blazar candidate, found to be gravitationally lensed (after TXS\,0506+056 \cite{britzen_txs}, PKS\,1717+177 \cite{britzen_1717}, PKS\,0735+178 \cite{britzen_0735}, and PKS\,2233-148 \cite{britzen_2233}). Gravitational magnification could introduce a selection bias favoring the detection of neutrinos from lensed blazars. 

% --------------------------------------------x----------------
\section*{Acknowledgements}
We appreciate the comments by M. Aller which helped to improve this manuscript. The authors thank S. Dzib, A. Eckart, O. Wucknitz, J. McKean, and A. Witzel for very helpful discussions. We thank F. Combes for kindly sharing details on obtaining the mass estimate for the spiral galaxy. This publication makes use of data obtained at the Mets\"ahovi Radio Observatory, operated by Aalto University in Finland (private communication). This research has made use of data from the OVRO 40-m monitoring program \cite{Richards2011b} which is supported in part by NASA grants NNX08AW31G, NNX11A043G, and NNX14AQ89G and NSF grants AST-0808050 and AST-1109911. 
This research has made use of data from the MOJAVE database that is maintained by the MOJAVE team \cite{lister2018}. 
Based on observations obtained with XMM-Newton, an ESA science mission with instruments and contributions directly funded by ESA Member States and NASA.
The National Radio Astronomy Observatory is a facility of the National Science Foundation operated under cooperative agreement by Associated Universities, Inc. 
This research was supported in part by NASA Fermi Guest Investigator awards NNX09AU16G, NNX10AP16G, NNX11AO13G, and NNX13AP18G, and by a series of grants 
from the NSF, most recently AST-0607523, which made the long-term UMRAO program possible. 
Additional support for the operation of UMRAO was provided by the University of Michigan. 
We used in our work the Astrogeo VLBI FITS image database, DOI: 10.25966/kyy8-yp57, maintained by Leonid Petrov. MZ and HB acknowledge the GA\v{C}R Junior Star grant No. GM24-10599M for support. FJ acknowledges funding by the Austrian Science Fund (FWF) [P35920].
This research made use of hips2fits,\footnote{https://alasky.cds.unistra.fr/hips-image-services/hips2fits} a service provided by CDS.
C.F. acknowledges the support of the Deutsche Forschungsgemeinschaft (DFG, German Research Foundation), project number 443220636, via the Research Unit FOR\,5195. 
A.T. is co-funded by the European Union under the Marie Skłodowska-Curie Actions (Physics for Future – Grant Agreement No. 101081515).

% --------------------------------------------x----------------
\begin{appendix}
\counterwithin{figure}{section}
\counterwithin{table}{section}
\section{Statistical significance of the S- and L-band rings }
\label{statistics}
In section\,\ref{images_lensing} we reported the observations of rings in S-, and L-band data of PKS\,1413+135. In this section, we probe the statistical significance of these rings. In particular, we calculate asymmetric uncertainties (Sect.\,\ref{sec:elliptical_errors}), test the significance by checking different realizations with Monte-Carlo simulations (Sect.\,\ref{monte_carlo}), and fit ellipses to the rings (Section\,\ref{ellipses}) to determine the ring sizes.
%%%%%%%%%%%%%%%%%%%%%%%%%%%%%%%%%%%%%%%%%%
\begin{figure}
\centering
\includegraphics[width=7.0cm, clip]{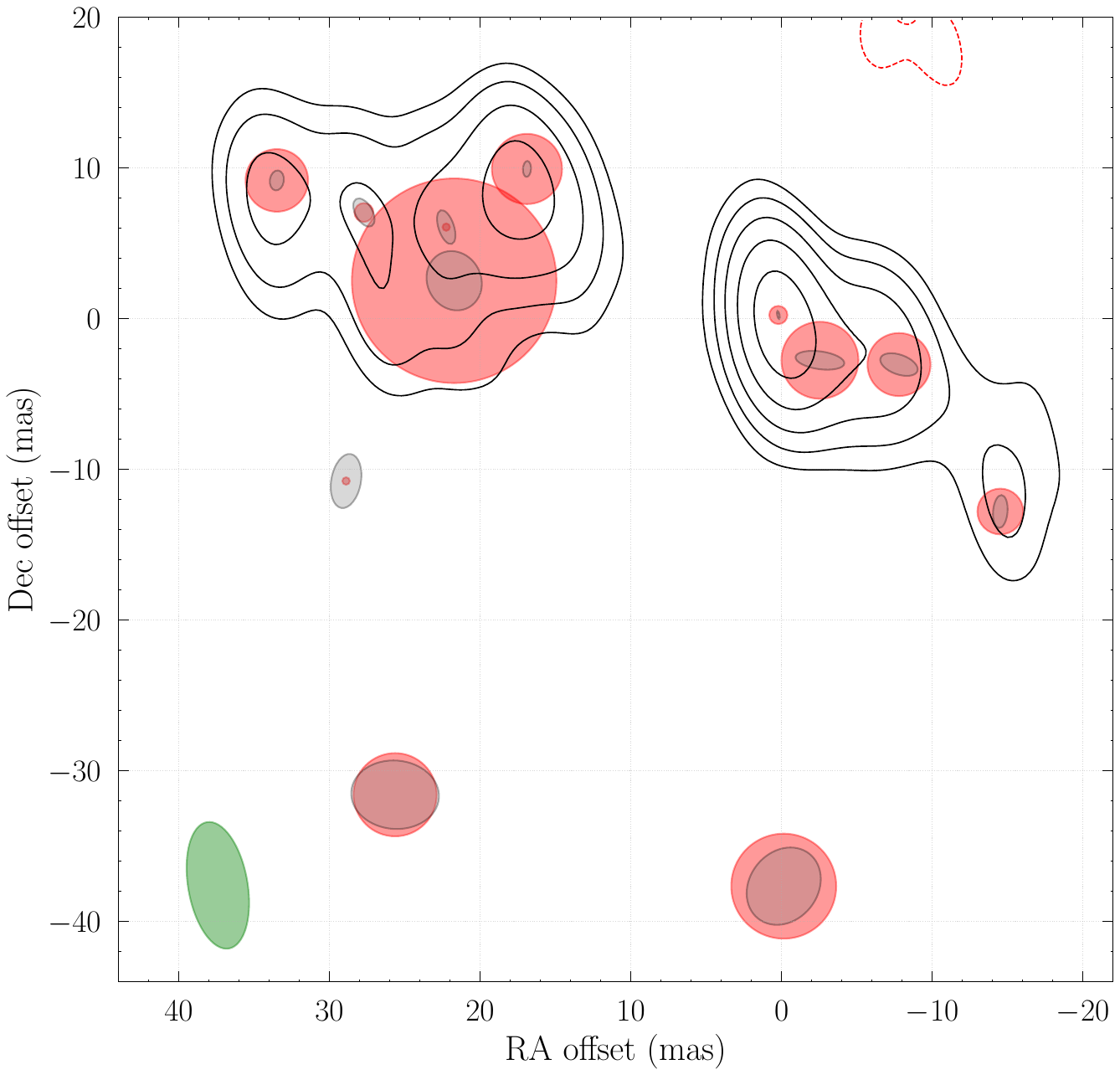}
\caption{Uncertainties for the S-band map with a ring. }
\label{s-band_unc}
\end{figure}
%%%%%%%%%%%%%%%%%%%%%%%%%%%%%%%%%%%%%%%%%%

%----------------------------------------------------------------------------------------
\subsection{Uncertainties for the ring structure components}
\label{sec:elliptical_errors}

Components in the ring structures are faint, thus, the traditional uncertainty estimates, based on the image plane analysis, can not be accurate. To obtain more accurate uncertainties for the ring components at S and L-band, we employed the likelihood profiling method (see \cite{2020A&A...640A..62A,2026MNRAS.548ag291B}) for estimating the uncertainties of \textit{Difmap} models]{cox1970,1976ApJ...208..177L,10.2307/2347496}. This method involves varying a parameter's value (e.g., position of the component along a given position angle, its flux density or size) incrementally, by a small, but progressively increasing amount, from its best-fit value, allowing other model parameters to vary until the $\chi^2$ of the model increases by unity. For each component we estimated the positional uncertainties in several slices along different position angles. This resulted in an asymmetric 2D set of positional errors, described by ellipses (see \autoref{s-band_unc}).

%---------------------------------------------------------------------

\subsection{Significance of the ring structures (Monte Carlo simulations)}
\label{monte_carlo}

To assess the significance of the ring structures in S and L-band further, we used Monte-Carlo simulations. 
First, we removed the ring components from the model and created many visibility data realizations by adding the thermal noise estimated from the data with the successive differences
approach \cite{1995PhDT.......238B} to the visibility model predictions of the remaining model components. 
Each simulated data set was fitted in \textit{Difmap} with the initial guess being the original best fit model, where the parameters of the non-ring components were kept fixed. 
We count the number of times when the remaining components fall within a beam distance to the ring and a fraction of such simulations was considered as a $p$-value. Thus, using the original model as an initial guess makes the test more conservative.
The null hypothesis, which is tested, is that given a non-ring structure of PKS\,1413$+$135, the distinct faint ring components do not represent some actual structure, but result from some 
specific combination of the $uv$-coverage and noise that favored the observed ring structure. For the S-band we obtained a $p$-value 0.0023, while for the L-band we obtain an upper limit of $p \le 0.001$.
This means we can confidently reject the null hypothesis and conclude that the ring-structures are not caused by a specific combination of the $uv$-coverages and noise.

%%%%%%%%%%%%%%%%%%%%%%%%%%%%%%%%%%%%%%%%%%

%--------------------------------------------------------------------------
\subsection{Ellipse-fitting to the observed ring structure}
\label{ellipses}
Some of the data points of the S- and L-band data, shown in Fig.~\ref{collage}, seem to follow the geometric shape of ellipses. In order to quantify this visual impression, we fit ellipses to the data, making use of the numerically stable direct least squares ellipse fitting method, introduced by \cite{Halir1998}, and implemented as a Python package least-squares-ellipse-fitting by \cite{Hammel2020}. The resulting fit parameters are listed in Table~\ref{tab:param} and the ellipses themselves are shown in the form of dashed lines in Fig.~\ref{collage}.

%%%%%%%%%%%%%%%%%%%%%%%%%%
\begin{figure}
\centering
\includegraphics[width=0.98\textwidth]{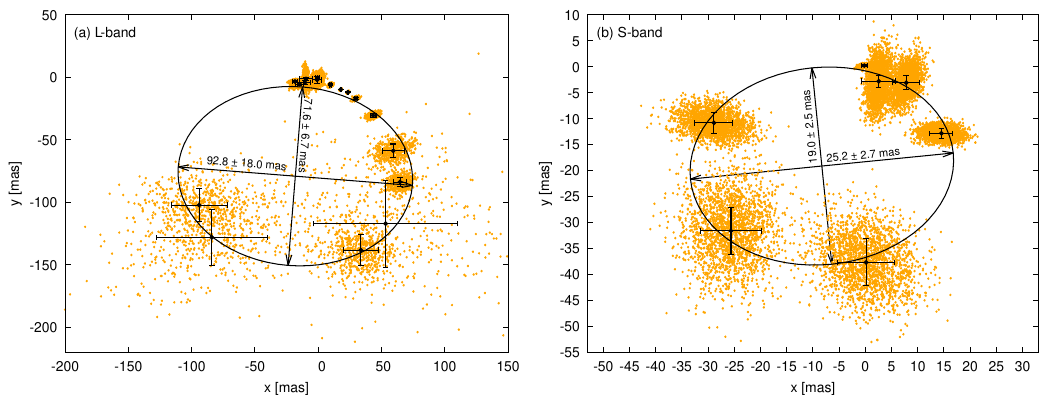}
    \caption{Components (black dots) that follow the geometrical shape of ellipses  and their randomized positions (orange dots). The fitted ellipses are shown for the L-band (left) and for the S-band (right).}
    \label{fig:ellipses}
\end{figure}

\begin{figure}
%\centering
\subfigure[]{
    \includegraphics[width=1.1\textwidth]{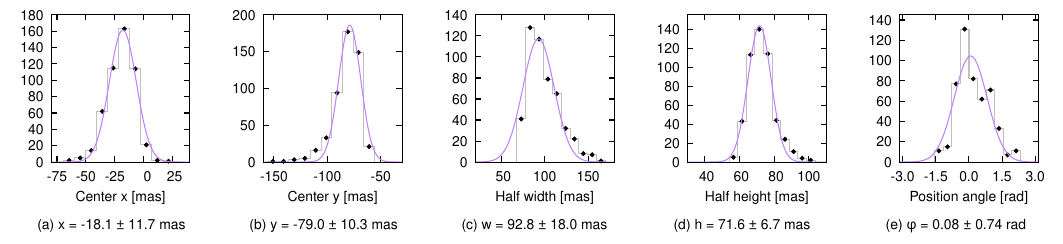}}\\
\subfigure[]{\includegraphics[width=1.1\textwidth]{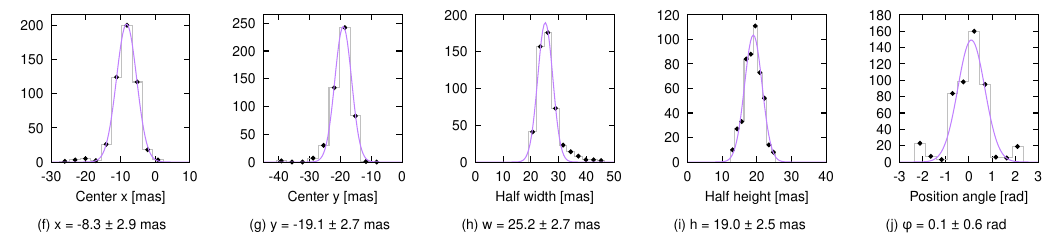}}
    \caption{Statistical distributions of the parameters resulting from fitting the randomized data points with ellipses. The upper row (a) shows the results for L-band, and the lower row (b) for S-band.}
    \label{fig:fit-S-band}
\end{figure}
%%%%%%%%%%%%%%%%%%%%%%%%%%

In order to estimate uncertainties for the ellipse parameters we made use of a Monte Carlo approach. 
    In particular, this allows us to quantify the significance of the ellipse diameters. 
    We first generated 500 datasets of randomized component positions, as shown in Fig.~\ref{fig:ellipses} (orange dots). 
    These randomized positions result from a two-dimensional Gaussian probability distribution with standard deviations corresponding 
    to the asymmetric positional uncertainties (Sect.~\ref{sec:elliptical_errors}), as shown by the error bars in the figure. 
    We then performed an ellipse fit, as described above, to each of these randomized datasets. 
    The histograms of the statistical distributions of the resulting fit parameters are shown in Figure~\ref{fig:fit-S-band}.  
    The histograms were fitted with Gaussian functions in order to determine the corresponding parameters and their uncertainties. 
    The ellipses derived from the best-fit parameters are shown in the form of solid curves in Fig.~\ref{fig:ellipses}, 
    where panel~(a) shows the results for L-band and panel~(b) shows those for S-band.

    For the estimation of the redshift of the intervening galaxy (subject of Sect.~\ref{sec:redshift}), the radius at L-band is determined. 
    The average of the semi-minor and semi-major axes of the L-band data is $82.3 \pm 9.3$\,mas. At S-band we derive $22.1 \pm 3.7$\,mas.
%%%%%%%%%%%%%%%%%%%%%%%%%%%%%%%%%%%%%%%%%%%%%%%%%%%
\begin{table}
    \centering
    \caption{Parameters for the ellipses shown in Fig.~\ref{collage}, that were fitted to the L- (2010/08/23) and S-Band (2005/06/02) data for the two epochs respectively. The coordinates~$x_0$ and~$y_0$ refer to the center of the ellipse, $a$ is the half width, and~$b$ is the half height, and~$\psi$ is the position angle. 
        }
    \begin{tabular}{lrrrrr}
    \hline
    \hline
         Band & $x_0$ [mas] & $y_0$ [mas] & $a$ [mas] & $b$ [mas] & $\psi$ [\textdegree{}]\\
    \hline
         L & -7.496 & -79.707 & 78.205 & 80.895 & -43.831\\
         S & -7.390 & -19.260 & 19.731 & 23.375 & 90.986\\
  %       15~GHz & 0.646 & 0.304 & 3.192 & 1.057 & 84.053\\
    \hline
    \end{tabular}
    \label{tab:param}
\end{table}
%%%%%%%%%%%%%%%%%%%%%%%%%%%%%%%%%%%%%%%%%%
%\section[\appendixname~\thesection]{}

\clearpage
\section{Jet kinematics}
\label{jet_kinematics}

%\section{Tabulated jet component motion}
%
Here we provide the identification of the jet and the counter-jet components and stationary features. Their characteristics are summarized in Table~\ref{speeds} including the estimated ejection times, proper motions, apparent speeds for the three adopted redshifts ($z=0.247$, $z=0.253$, and $z=0.5$), and the position angles at the first appearance.

\begin{table}
 \caption{Identification of the jet and counter-jet features, the estimated times of ejection, proper motions (based on linear regression), apparent speeds of the jet components (calculated for the three redshifts of 0.247, 0.253, and 0.5), and the position angles (at first appearance) are listed.}
 %\centering
 \label{speeds}
 \scriptsize
\begin{tabular}{ccccccc}
\hline
 Id. & ${\rm Ejection\,time}$\,[\rm yr] & $\mu\,[\rm mas\,yr^{-1}]$ & $\beta_{\rm app}\,[c]$ & $\beta_{\rm app}\,[c]$ & $\beta_{\rm app}\,[c]$  &$\eta_0[^{\circ}]$ \\
 \hline
     &                          &                           & z=0.247                & z=0.253&z=0.5                  &                   \\
 \hline
 C0 &  $2004.4 \pm  0.1$ &  $0.122 \pm 0.004$ & $1.91 \pm 0.06$& $1.95\pm0.06$ & $3.63 \pm 0.12$ & $-62.93\pm 10.00$\\
 C1 &  $2001.5 \pm  0.1$ & $0.131 \pm 0.031$ & $2.05 \pm 0.48$ &  $2.09\pm0.50$  & $3.90 \pm 0.92$ &$-48.90 \pm  10.00$\\
 C2 &  $2001.7 \pm  0.1$ & $0.180 \pm 0.006$ & $2.81 \pm 0.09$ &  $2.88\pm0.10$   & $5.36 \pm 0.18$ &$-102.65 \pm 10.00$\\
 C3 &  $2001.0 \pm  0.1$ & $0.241 \pm 0.010$ & $3.77 \pm 0.16$ &  $3.85\pm0.16$  & $7.17 \pm 0.30$ &$-110.11 \pm 10.00$\\
 C4 & $1999.9 \pm  0.1$ & $0.293 \pm 0.016$ & $4.58 \pm 0.25$ &  $4.68\pm0.26$  & $8.72 \pm 0.48$ &$-113.86 \pm 10.00$\\
 C5 &  $1998.6 \pm  0.1$ & $0.309 \pm 0.007$ & $4.83 \pm 0.11$ &  $4.94\pm0.11$  & $9.19 \pm 0.21$ & $-116.59 \pm  10.00$\\
 C6 &  $1997.2 \pm  0.1$ & $0.299 \pm 0.014$ & $4.67 \pm 0.22$ &  $4.78\pm0.22$  & $8.90 \pm 0.42$ & $-108.75 \pm 10.00$\\
 C7 &  $1996.3 \pm  0.1$ & $0.383 \pm 0.017$ & $5.98 \pm 0.27$ &  $6.12\pm0.27$  & $11.40 \pm 0.51$ & $-109.25 \pm 10.00$\\
 C8 &  $1990.69 \pm 0.1$ & $0.230 \pm 0.009$ & $3.59 \pm 0.14$ &  $3.68\pm0.14$  & $6.84 \pm 0.27$ & $-44.48 \pm 10.00$\\
 C9 &  $1990.65 \pm 0.1$ & $0.354 \pm 0.116$ & $5.53 \pm 1.81$ &  $5.66\pm1.85$  & $10.53 \pm 3.45$ & $-77.39 \pm 10.00$\\
 C10 &   $1952.3 \pm  0.1$ & $0.087 \pm 0.009$ & $1.36 \pm 0.14$ &  $1.39\pm0.14$  & $2.59 \pm 0.27$ & $-109.80 \pm 10.00$\\
 C11 &  $1970.3 \pm  0.1$ & $0.231 \pm 0.024$ & $3.61 \pm 0.38$ &  $3.69\pm0.38$  & $6.87 \pm 0.71$ & $-110.40 \pm 10.00$\\
  \hline
% a&--&  $-0.005 \pm 0.003$ & $-0.06 \pm 0.04$&$-1.79 \pm $&--\\
% b&--& $ 0.002 \pm 0.014$  & $0.03 \pm 0.18$ &&--\\
% c&--& $ 0.109 \pm 0.035$  & $1.37 \pm 0.44$ &&--\\
% d&--&  $-0.015 \pm 0.011$ & $ -0.19 \pm 0.14$&&--\\
  a&--&  $-0.005 \pm 0.003$ & $-0.08 \pm 0.05$& $-0.08\pm0.05$ &$-0.15 \pm 0.09$&--\\
 b&--& $ 0.002 \pm 0.014$  & $0.03 \pm 0.22$ &  $0.03\pm0.22$   &$0.06 \pm 0.42$&--\\
 c&--& $ 0.109 \pm 0.035$  & $1.71 \pm 0.55$ &   $1.74\pm0.56$  &$3.24 \pm 1.04$&--\\
 d&--&  $-0.015 \pm 0.011$ & $ -0.23 \pm 0.17$&   $-0.24\pm0.18$  &$-0.45 \pm 0.33$&--\\
 %CC1 &  -- & $ -0.011\pm 0.010 $ & $ \pm $ & $ \pm $ & $ \pm $&--\\ 
 CC2 &  -- &  $ -0.062\pm 0.074 $ & $ -0.97\pm1.16 $ & $ -0.99\pm1.18 $ & $ -1.84\pm2.20 $&--\\ 
 CC7 &  -- &  $ -0.008\pm 0.016 $ & $ -0.13\pm0.25 $ & $ -0.13\pm0.26 $ & $ -0.24\pm0.48 $&--\\ 
 CC20 &  -- & $ -0.004\pm 0.014 $ & $ -0.06\pm0.22 $ &  $ -0.06\pm 0.22$  & $ -0.12\pm0.42 $&--\\ 
\hline
		\end{tabular}
	\noindent
\end{table}

\begin{figure}
\centering
\subfigure[]{\includegraphics[trim=15mm 15mm 8mm 25mm,width=4.5cm,angle=-90,clip]{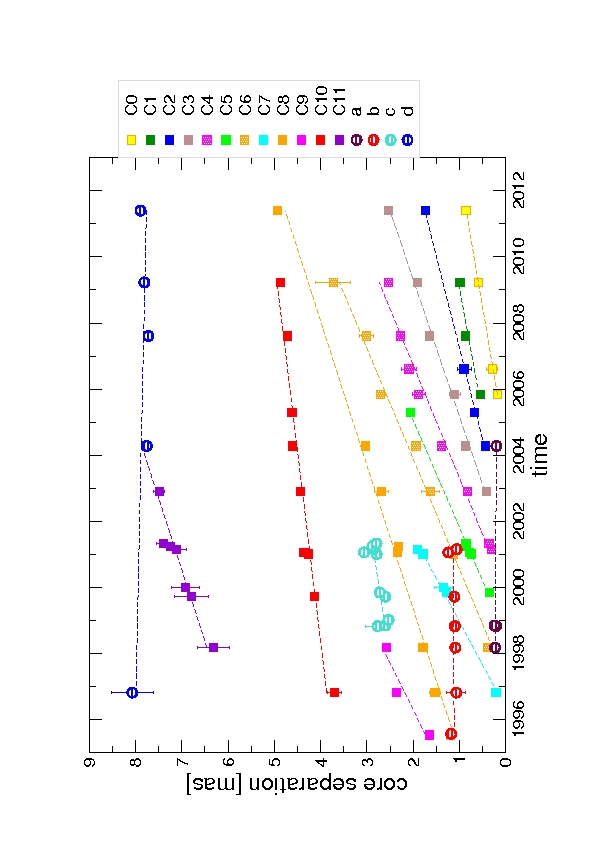}}
\subfigure[]{\includegraphics[trim=15mm 10mm 8mm 25mm,width=4.5cm,angle=-90,clip]{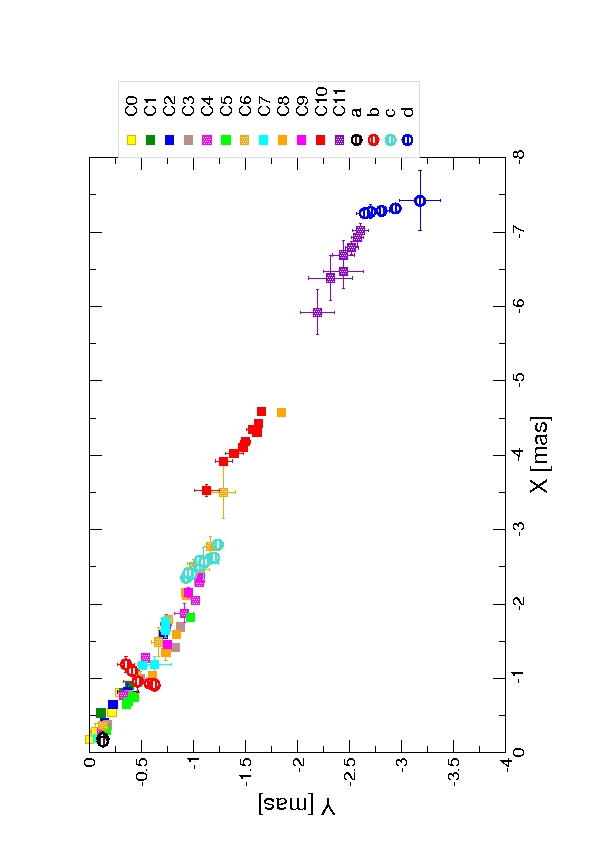}}\\
\subfigure[]{\includegraphics[trim=1mm 10mm 8mm 14mm,width=4.4cm,angle=-90,clip]{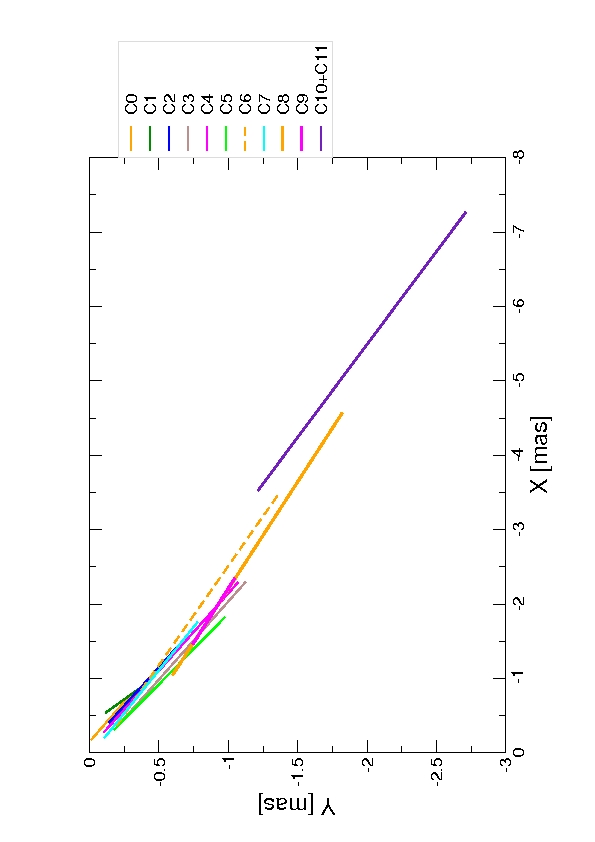}}
\subfigure[]{\includegraphics[trim=1mm 10mm 8mm 14mm,width=4.4cm,angle=-90,clip]{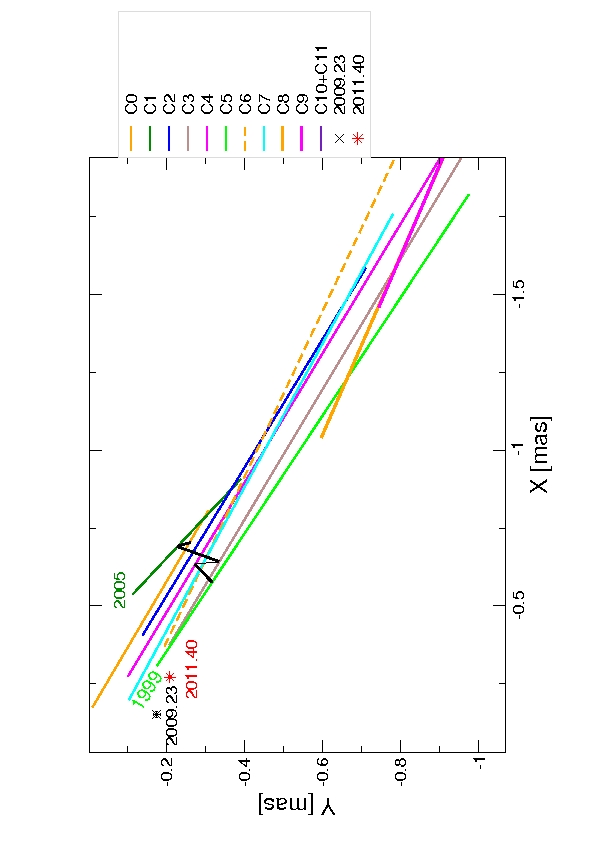}}\\
\subfigure[]{\includegraphics[trim=15mm 42mm 35mm 90mm,width=9.0cm,clip]{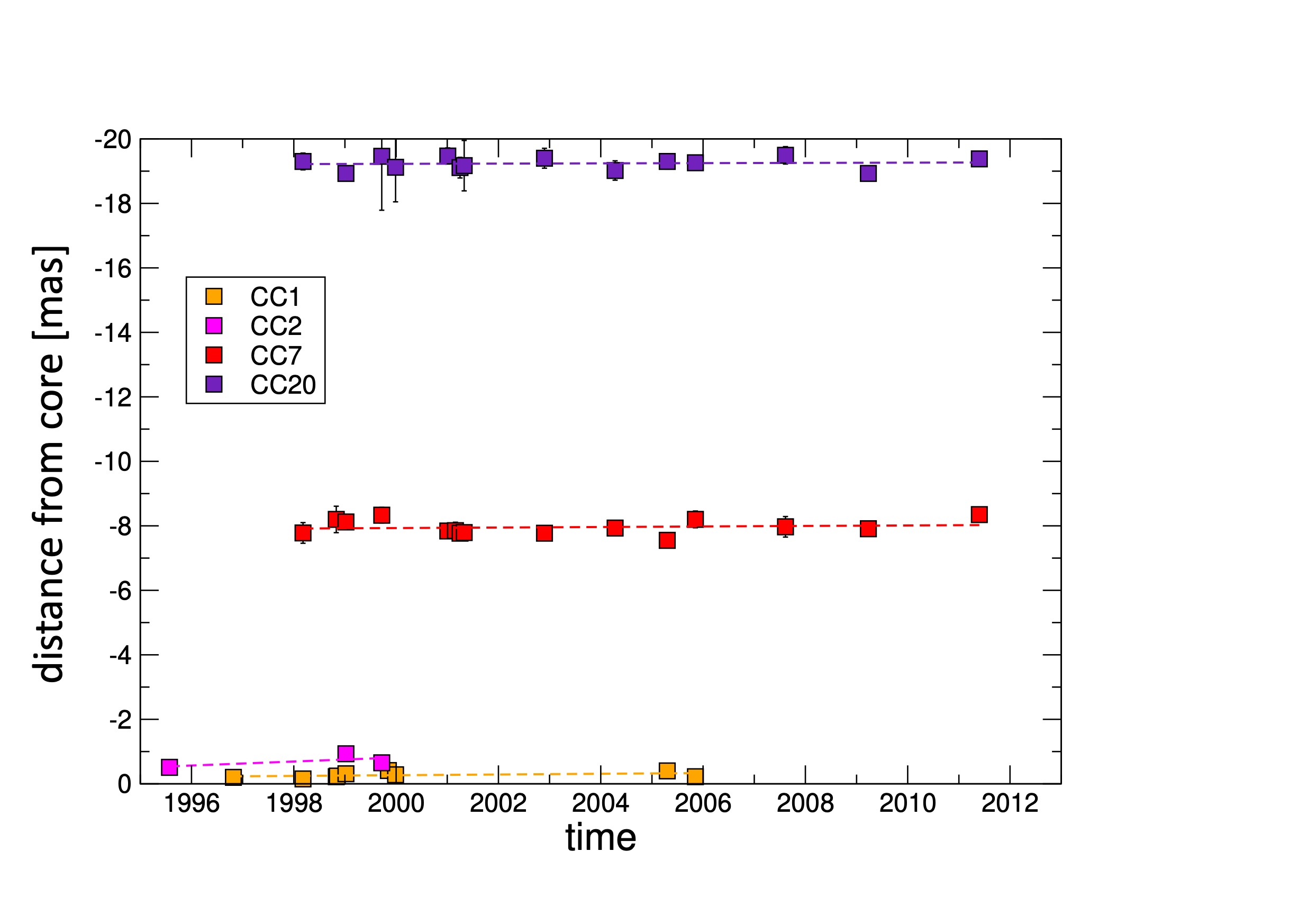}}
\caption{(a): Core distances of the identified jet components with time. (b) Component paths in xy-coordinates. (c): To indicate the displacement in xy-coordinates of the component paths with time, we show the linear regression fitted to the individual component paths. For C10 and C11 we show the regression of the joint data set. 
  [d]: This is a zoom into the most recent component paths. The black solid line indicates the time sequence of the component paths. It starts with the orange line. [e]: No motion is detected at larger scales on the counter-jet side. 
  %\textcolor{red}{d: points back to different origin}
  }
\label{xy}
\end{figure}
%%%%%%%%%%%%%%%%%%%%%%%%%%%%%%%%%%%%%%%%%%

\begin{figure}
\centering
 \includegraphics[width=8cm]{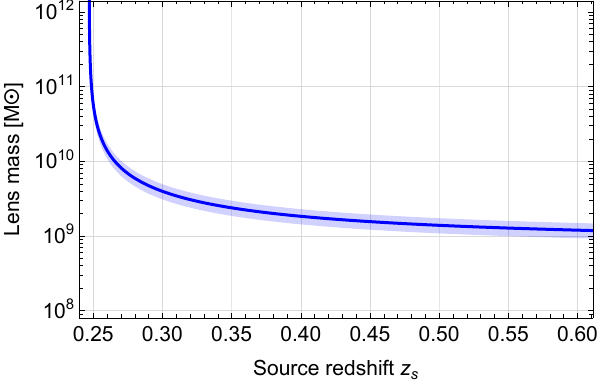}
\caption{Effective lens mass as a function of the source redshift for $\theta_{\rm E}=82.3\pm 9.3$ mas. 
}
\label{fig:lens-mass-z}
\end{figure}

%%%%%%%%%%%%%%%%%%%%%%%%%%%%%%%%%%%%%%%%%%
\clearpage
\section{Modeling Jet Precession}
\label{section:precession_model}
In the following, we display Figs.\,\ref{fig_corner_eta}, \ref{fig_corner_beta}, \ref{fig_temp_evolution_eta_bapp}, \ref{fig_obs_orbital_period}, and \ref{fig_LT_period} resulting from modeling jet precession in PKS\,1413+135.
\begin{figure*}
    \includegraphics[width=\textwidth]{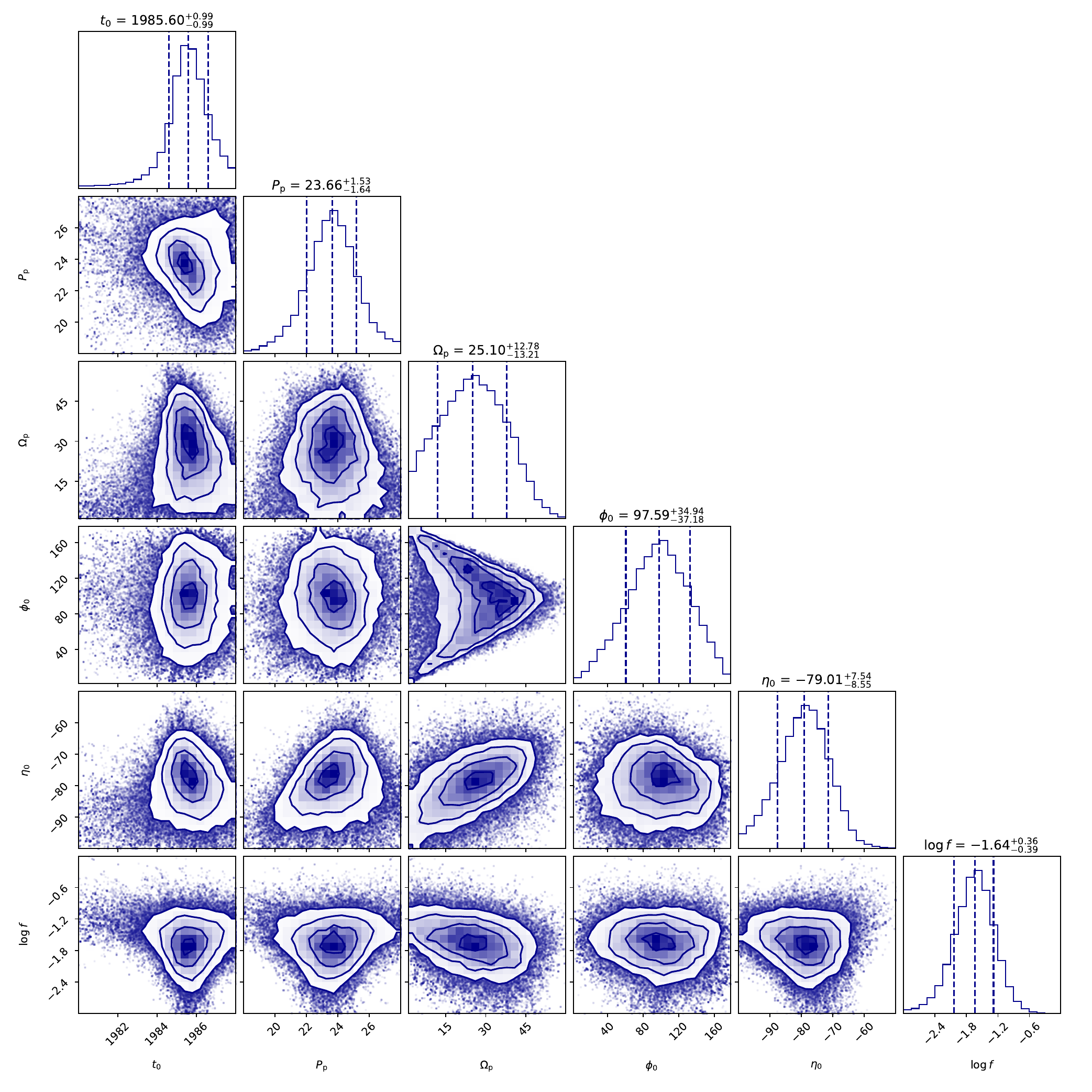}
    \caption{One-dimensional posterior precession parameter distributions and two-dimensional parameter contours based on the inference from position angles. }
    \label{fig_corner_eta}
\end{figure*}

\begin{figure*}
    \includegraphics[width=\textwidth]{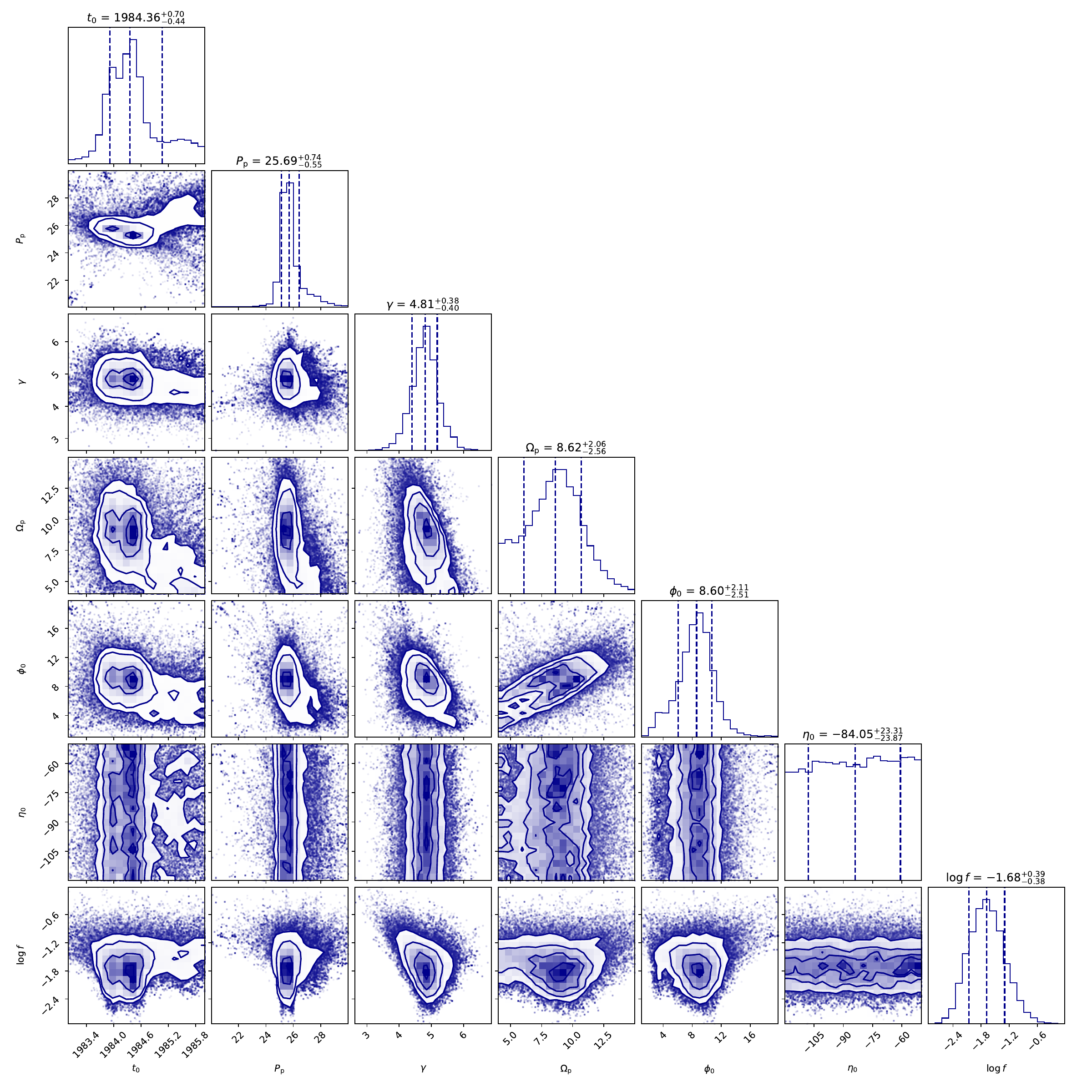}
    \caption{One-dimensional posterior precession parameter distributions and two-dimensional parameter contours based on the inference from apparent velocites.}
    \label{fig_corner_beta}
\end{figure*}

\begin{figure*}
    \includegraphics[width=0.49\textwidth]{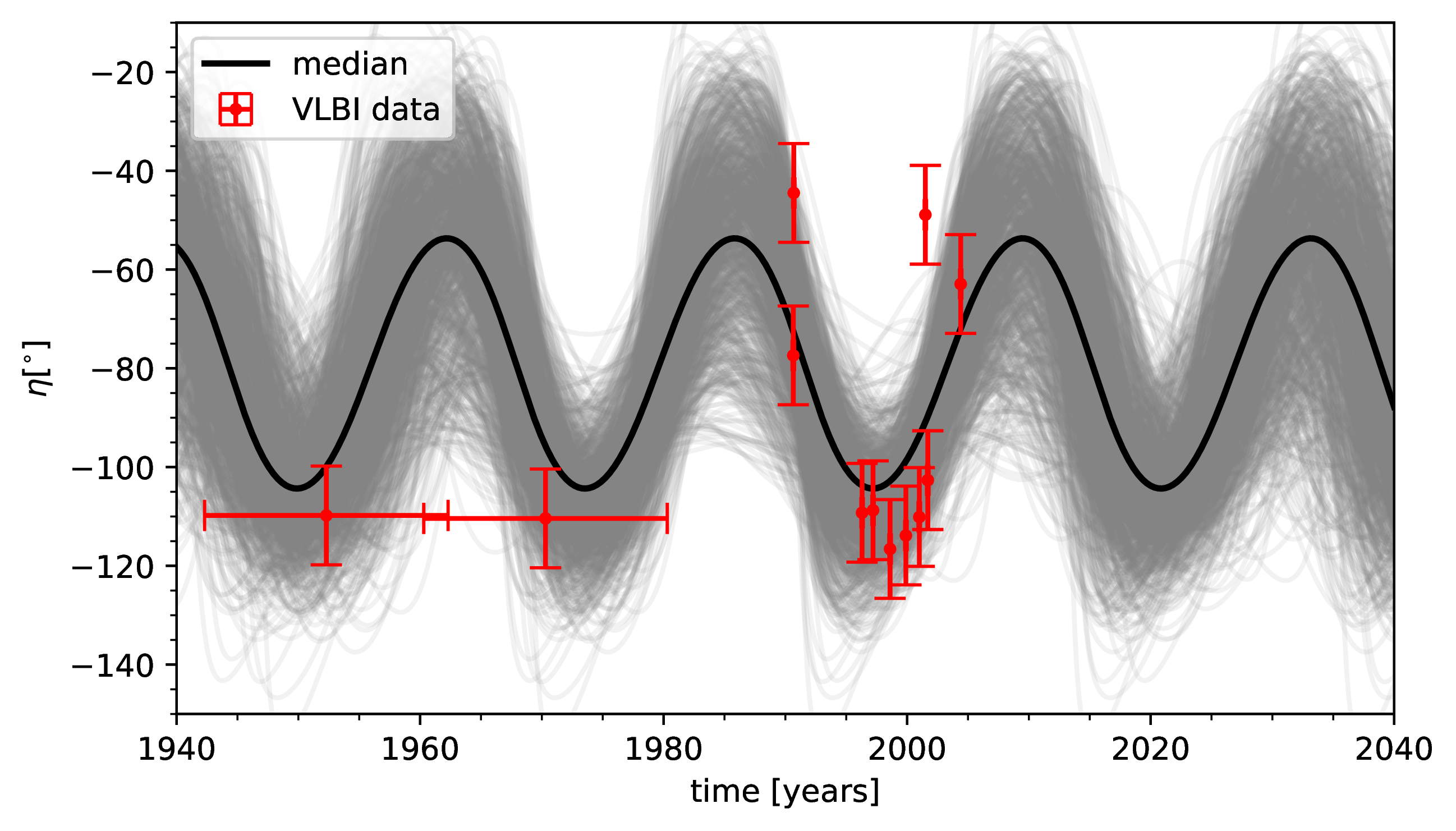}
    \includegraphics[width=0.49\textwidth]{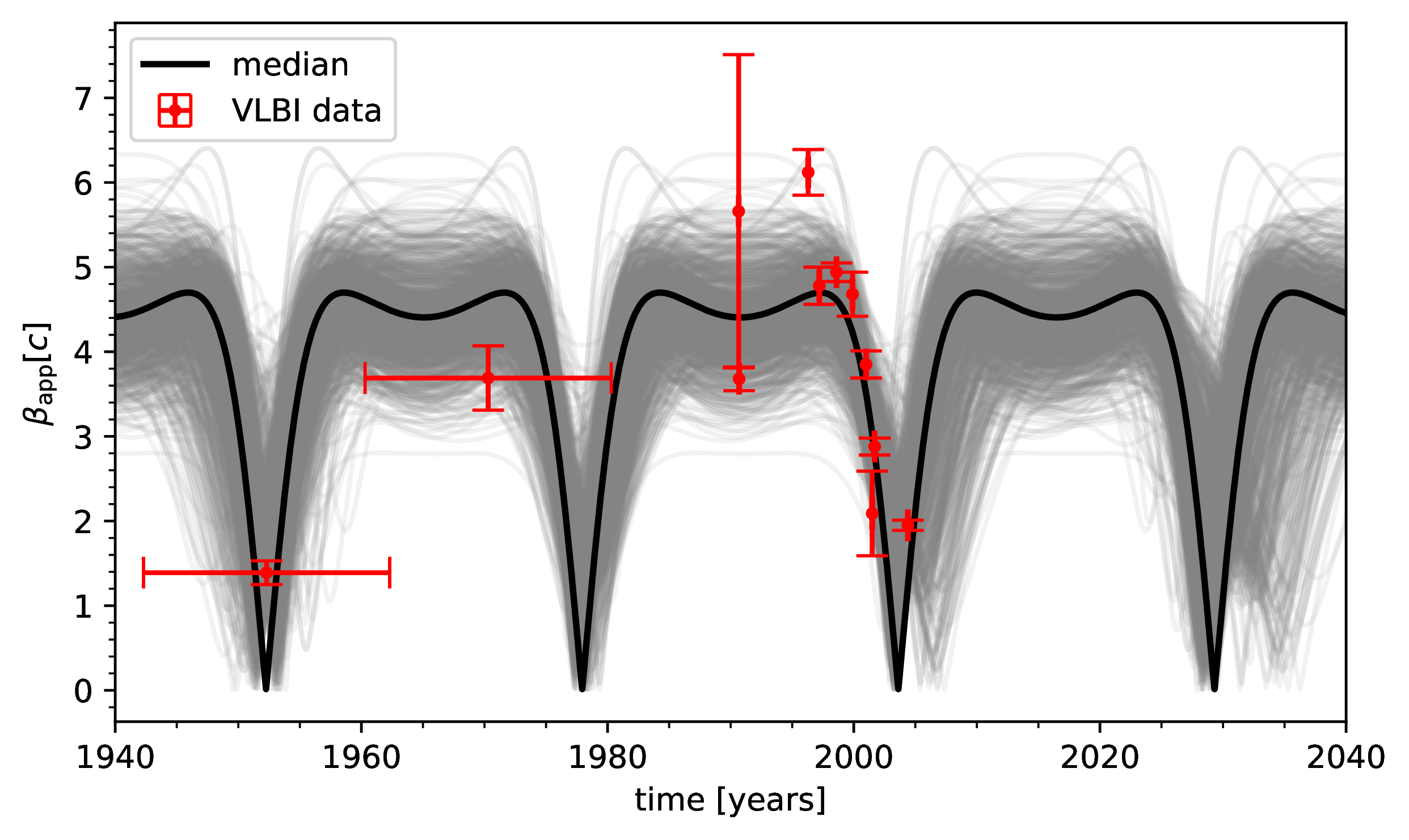}
    \caption{Precession modeling: temporal evolution of the jet component position angles and apparent velocities. 
    {\bf Left panel:} Time evolution of the position angle (in years). 
    The solid black line depicts the precession model based on the median precession-parameter values, while gray lines stand for the model representations based on 1000 samples of parameter chains. 
    The red points with error bars represent inferred values of position angles of detected components at the time of ejection based on the VLBI data.
    {\bf Right panel:} Same as left panel but for apparent velocities.}
    \label{fig_temp_evolution_eta_bapp}
\end{figure*}

\begin{figure*}
    \includegraphics[width=0.48\textwidth]{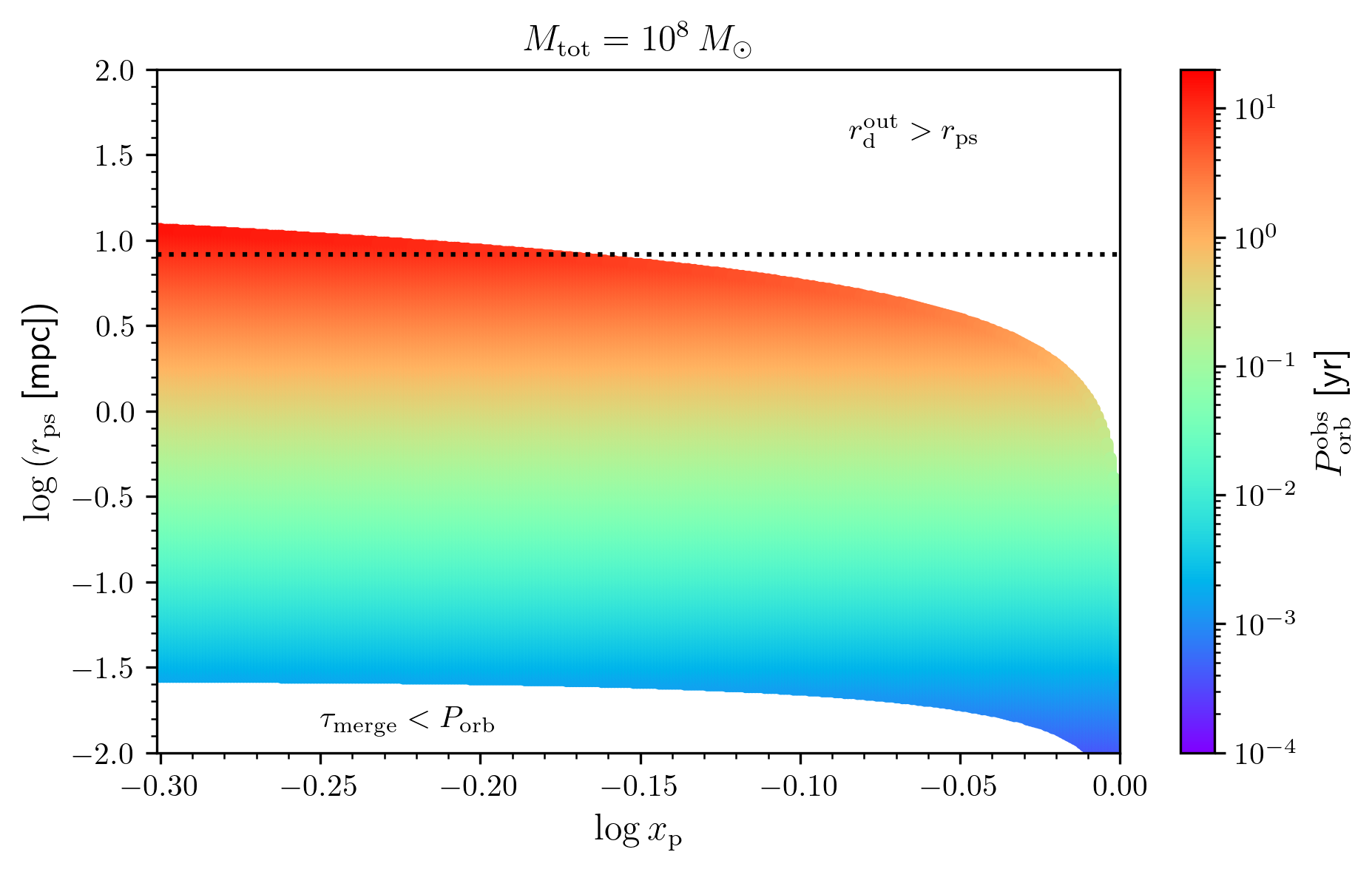}
    \includegraphics[width=0.48\textwidth]{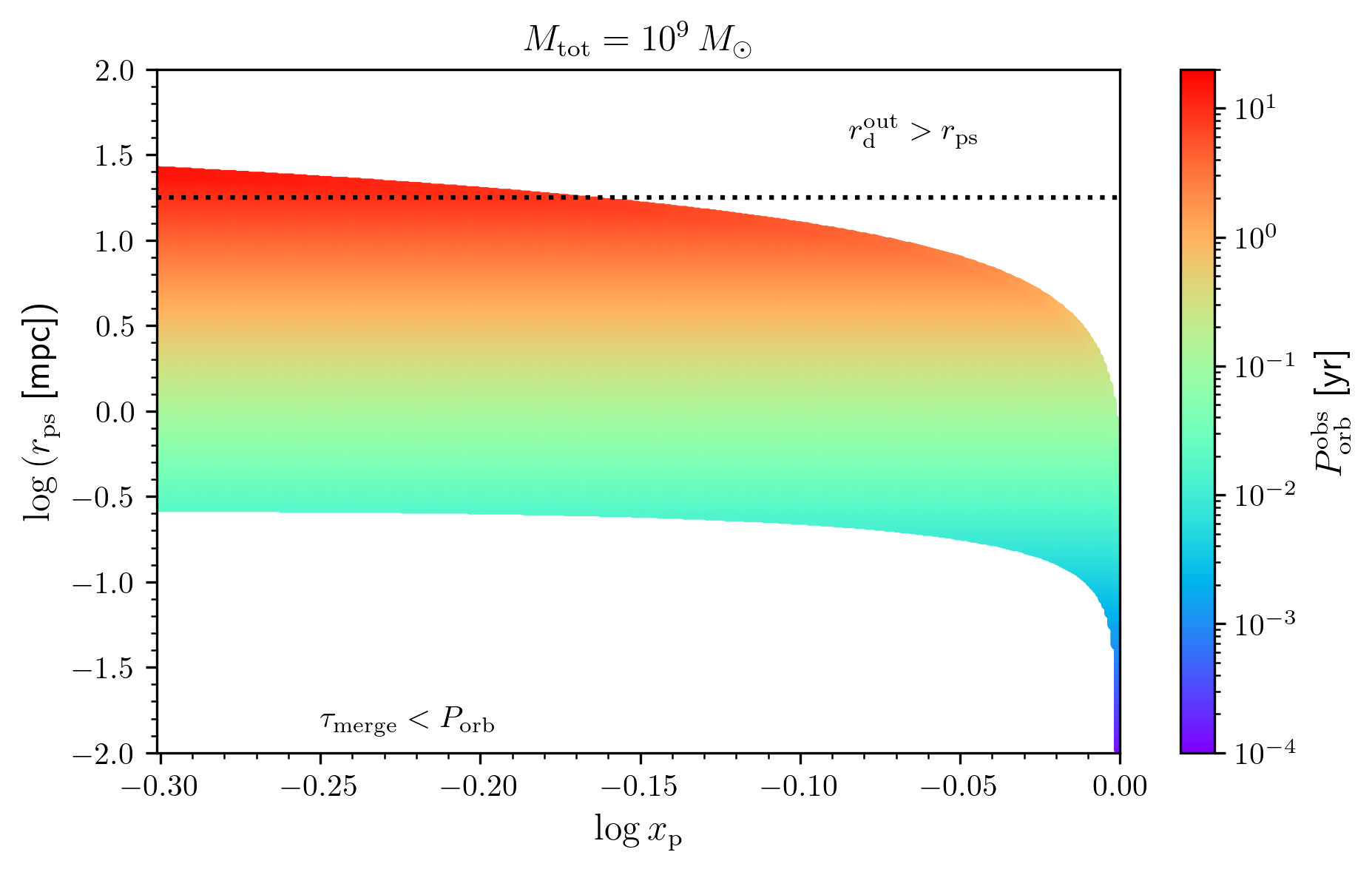}
    \includegraphics[width=0.48\textwidth]{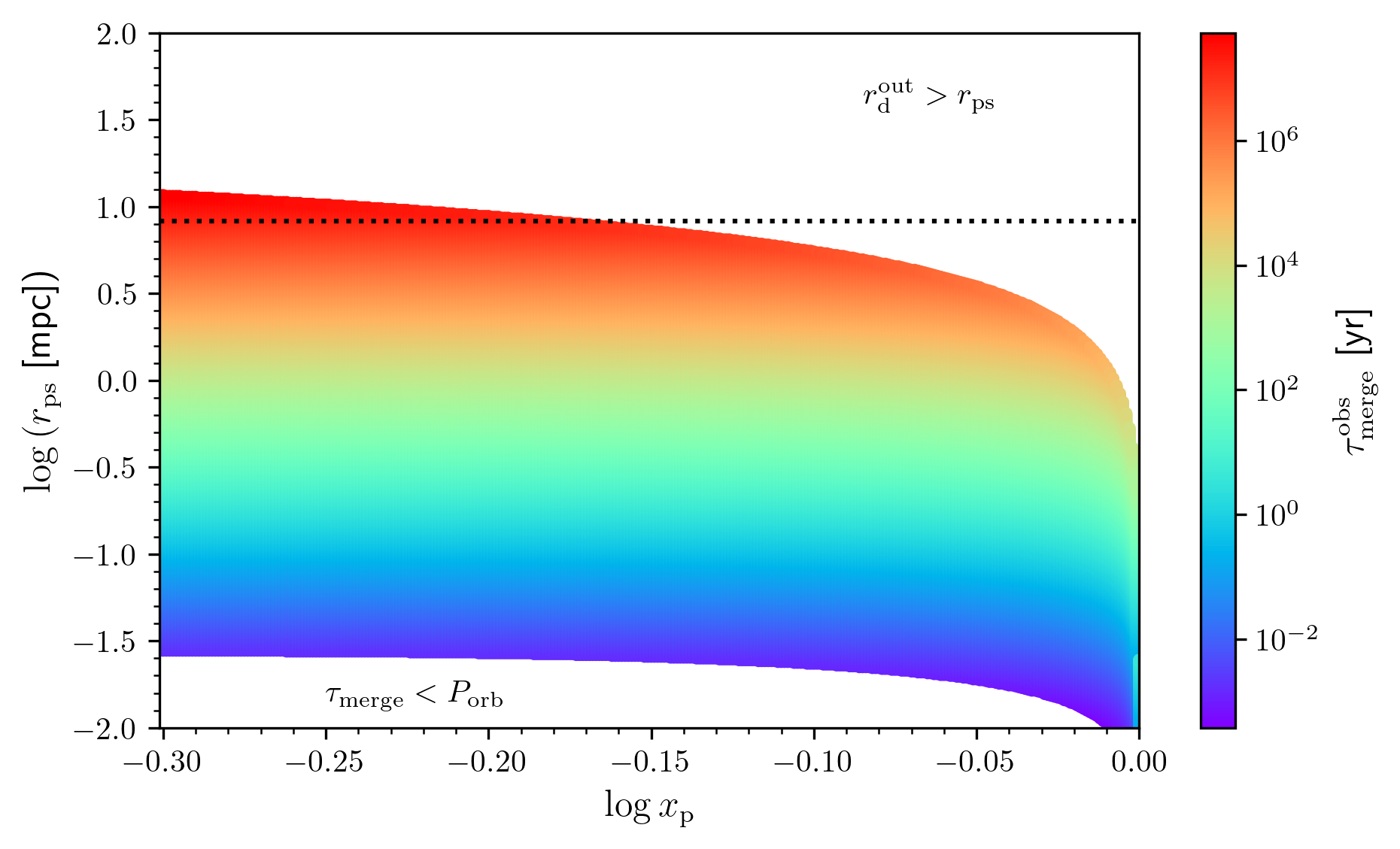}
    \includegraphics[width=0.48\textwidth]{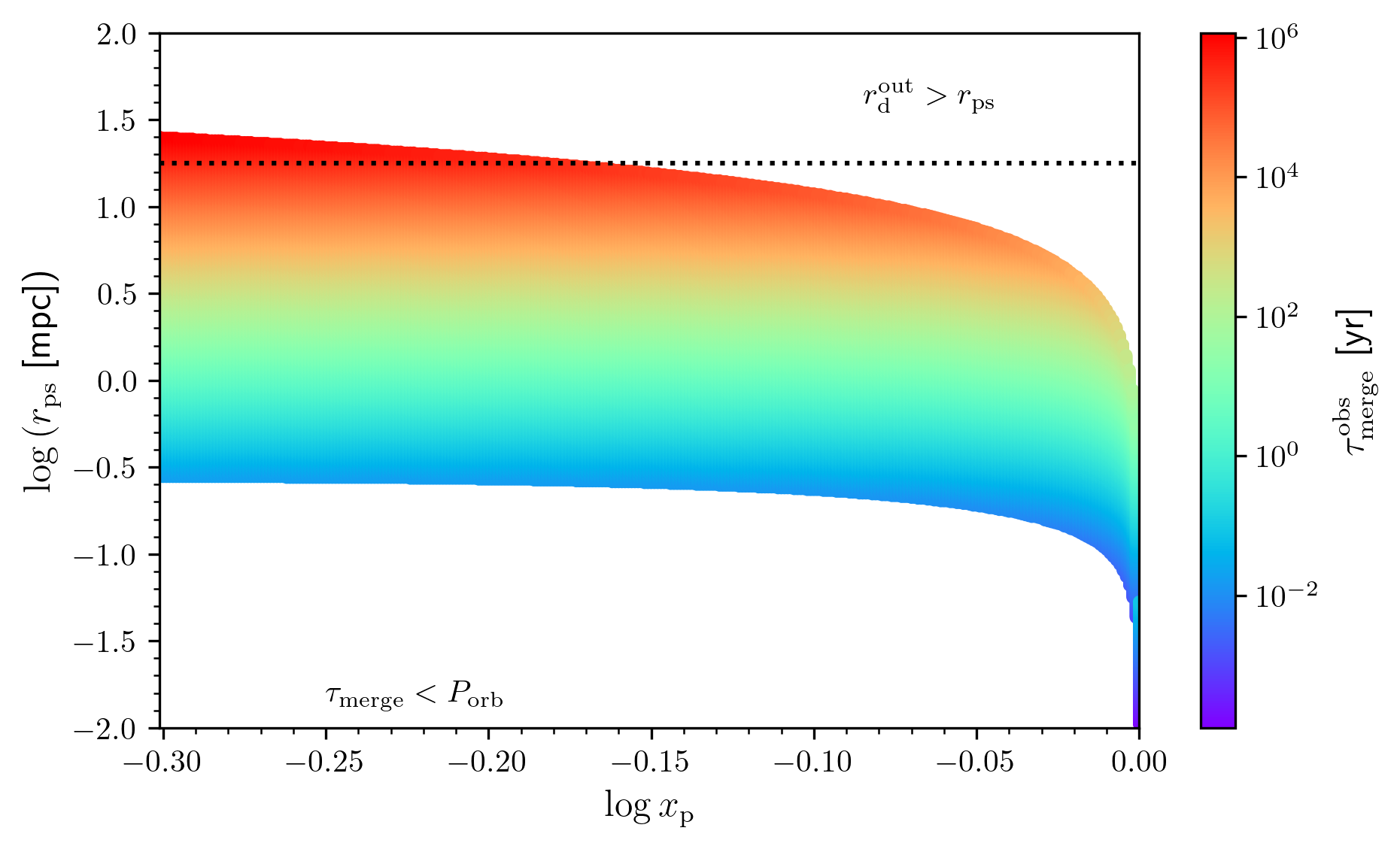}
    \caption{Observed orbital period of the SMBH binary (top panels) and observed merger timescale (bottom panels) for the two assumed values of the binary SMBH total mass of $M_{\rm tot}=[10^8,10^9]\,M_{\odot}$ in the left and the right panels, respectively. 
    {\bf Top panels:} The observed orbital period of the SMBH binary (in years) as a function of the primary SMBH mass fraction, $x_{\rm p}=M_{\rm p}/M_{\rm tot}$, or rather is logarithm, corresponding to the range (0.5, 1), and the mutual distance between the components expressed in milliparsecs. 
    The upper right region corresponds to the case when $r_{\rm d}^{\rm out}>r_{\rm ps}$, hence the rigid precession of the disc is not possible for this disc size, and the lower left region represents the case when $\tau_{\rm merge}<P_{\rm orb}$, hence the merger of the binary is imminent. The dotted line depicts the inferred observed orbital period of the binary of $P_{\rm orb}^{\rm obs}=8.8$ years corresponding to the nutation timescale of $3.25$ years. 
    {\bf Bottom panels:} Same quantities as in the top panels, but the colour-coded quantity is the merger timescale in the observer's frame in years.}
    \label{fig_obs_orbital_period}
\end{figure*}

\begin{figure*}
    \includegraphics[width=0.48\textwidth]{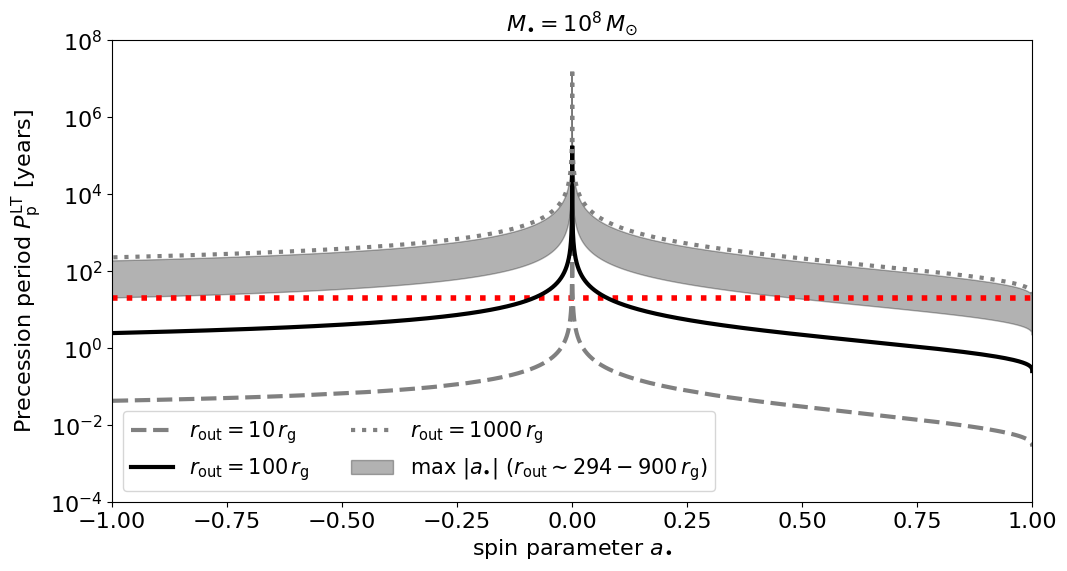}
    \includegraphics[width=0.48\textwidth]{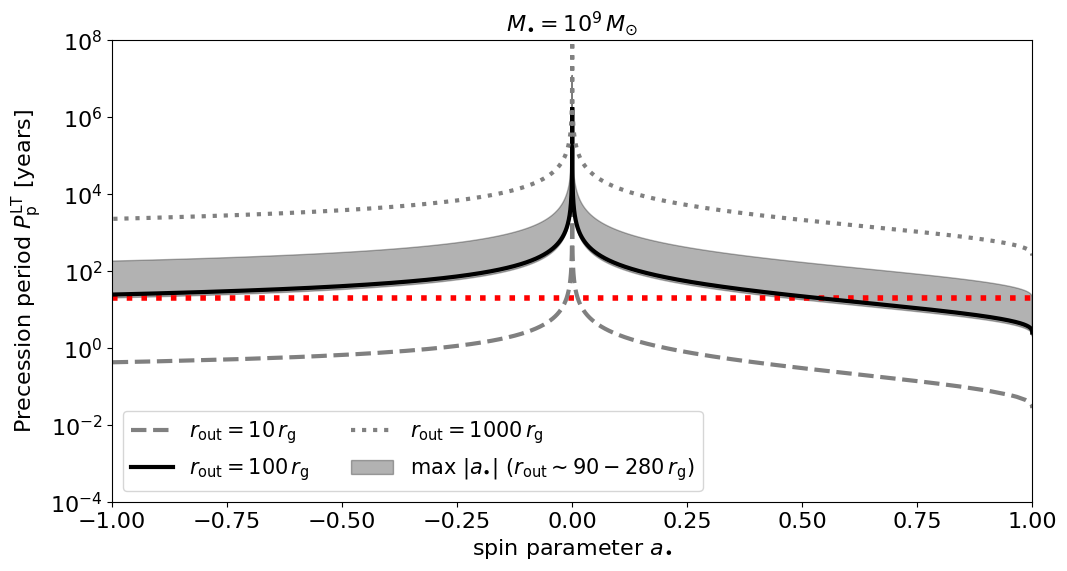}
    \caption{Lense-Thirring precession period for the advection-dominated accretion flow (ADAF). Left panel: The precession period of the accretion flow for $M_{\bullet}=10^8\,M_{\odot}$ and three different outer radii of the precessing disc (10, 100, 1000 $r_{\rm g}$). The red dotted line depicts the inferred jet precession period of $\sim 19.7$ years in the rest frame. The gray-shaded area corresponds to the case of a precessing disc size range of $r_{\rm out}\sim 294-900\,r_{\rm g}$ for $|a_{\bullet}|=1$. 
    Right panel: Same as in the left panel but for $M_{\bullet}=10^9\,M_{\odot}$. The gray-shaded area represents the range of the outer radius of the precessing disc, $r_{\rm out}=90-280\,r_{\rm g}$, for $|a_{\bullet}|=1$.}
    \label{fig_LT_period}
\end{figure*}
%%%%%%%%%%%%%%%%%%%%%%%%%%%%%%%%%%%%%%%%%%
\clearpage
\section{MCMC fitting procedure}
\label{MCMC_appendix}

Markov Chain Monte Carlo is a standard method of fitting data to a high dimensional set of parameters.
Within the gravitational lens fitting procedure, we made the assumption that gravitational lensing produces the observed S-band morphology of the radio source in PKS-1413.
For simplicity, we took the pre-lensed radio source flux profile to have a S\'{e}rsic profile, and defined two lenses to have SIE mass distributions such that one lens is dominant.

We started by defining our priors such that they cover a large portion of parameter space, and are listed in Table~\ref{Full_priors_lensing}.
We then initialized 2000 (2k) chains with values chosen from a uniform distribution which covers the range of priors and discard the first 30k iterations to let them burn-in to their initial positions.
Each chain's vector in parameter space was then recorded for 20k iterations and makes up the posterior distributions of 40000000 (40 million) points presented in Figs.~\ref{full_posterior_1} and~\ref{full_posterior_2}.
The fitting procedure is complicated by the fact that there are many regions in parameter space which provide similar fits to the data and the fact that our models for the source emission and lenses do not likely represent the true morphologies.
However, by using a large number of chains compared to the number of parameters we are able to effectively explore this parameter space and provide a fit based on our assumptions.
We present the most important parameters in Fig.~\ref{fig_jet_splitting_model_posteriors}.

Figs.~\ref{full_posterior_1} and~\ref{full_posterior_2} illustrate the posterior distribution of parameters.
Some parameters have regions which do not provide good fits, such as the gap in $200 \leq \theta_{\rm{E, l1}} \leq 450$ mas or certain ranges of ellipticities.
We split these plots for readability, and note that the correlation histograms between parameters in Fig.~\ref{full_posterior_1} and Fig.~\ref{full_posterior_2} are not presented. 
However, we do not expect significant correlation between parameters presented within these figures.

\begin{figure*}
    \centering
    \includegraphics[width=0.95\linewidth]{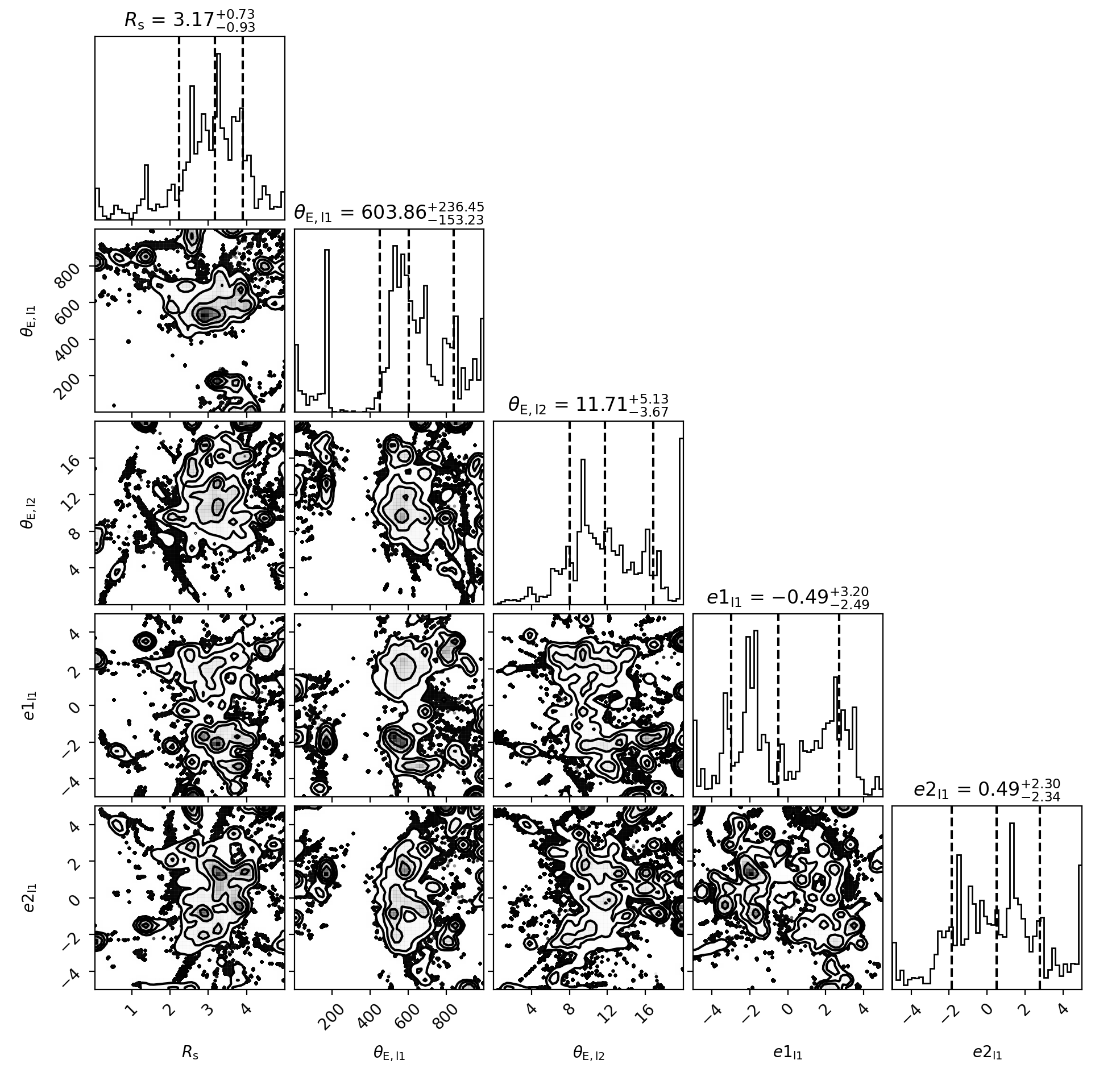}
    \caption{Posteriors of the MCMC fit for selected parameters. Histograms represent the cumulative time the chain ensemble spent at each position in parameter space, calculated from the burn-in time through the termination of the fitting procedure.}
    \label{fig_jet_splitting_model_posteriors}
\end{figure*}

\begin{figure*}
    \centering
    \includegraphics[width=\linewidth]{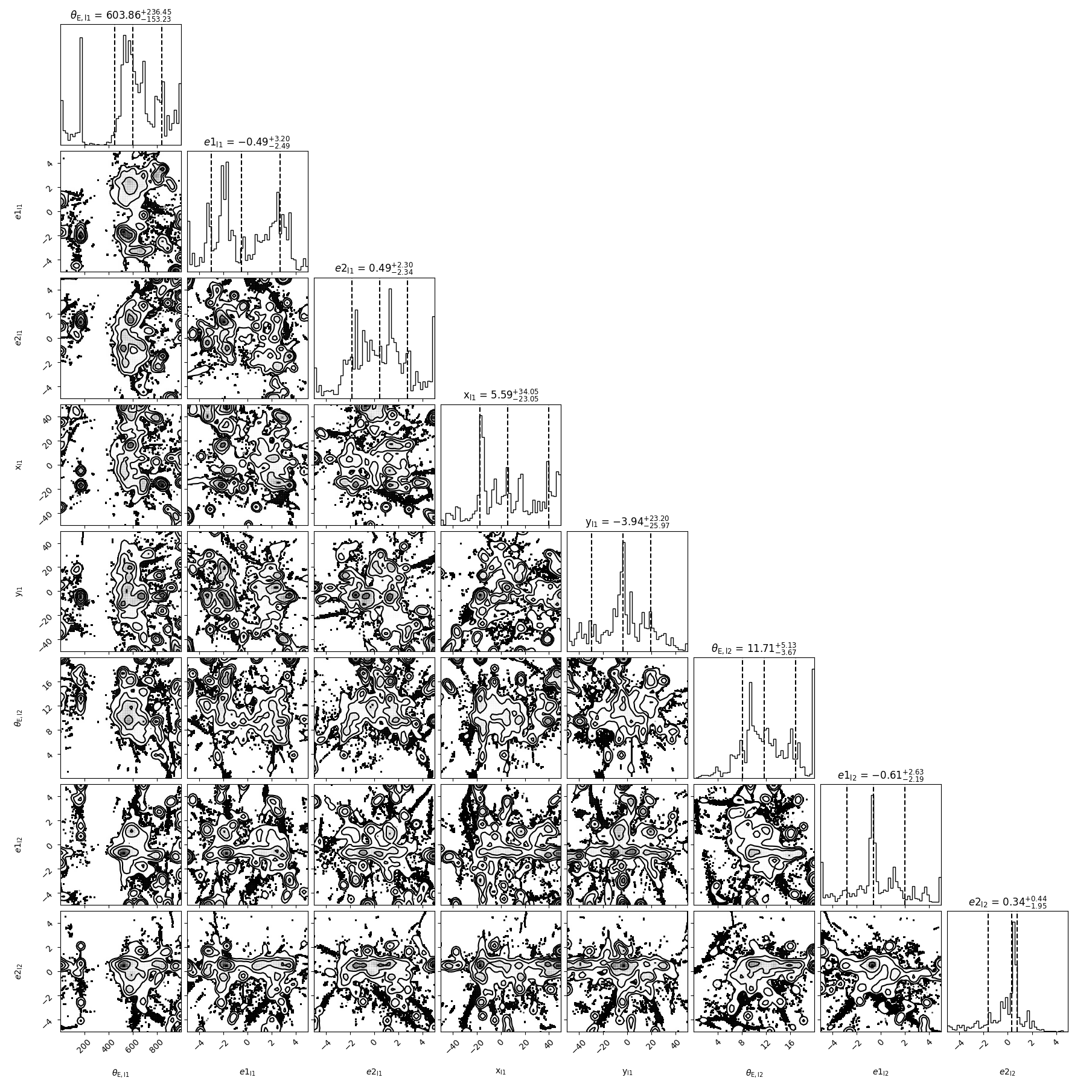}
    \caption{Posterior distribution of MCMC chains for the first 8 parameters.}
    \label{full_posterior_1}
\end{figure*}

\begin{figure*}
    \centering
    \includegraphics[width=\linewidth]{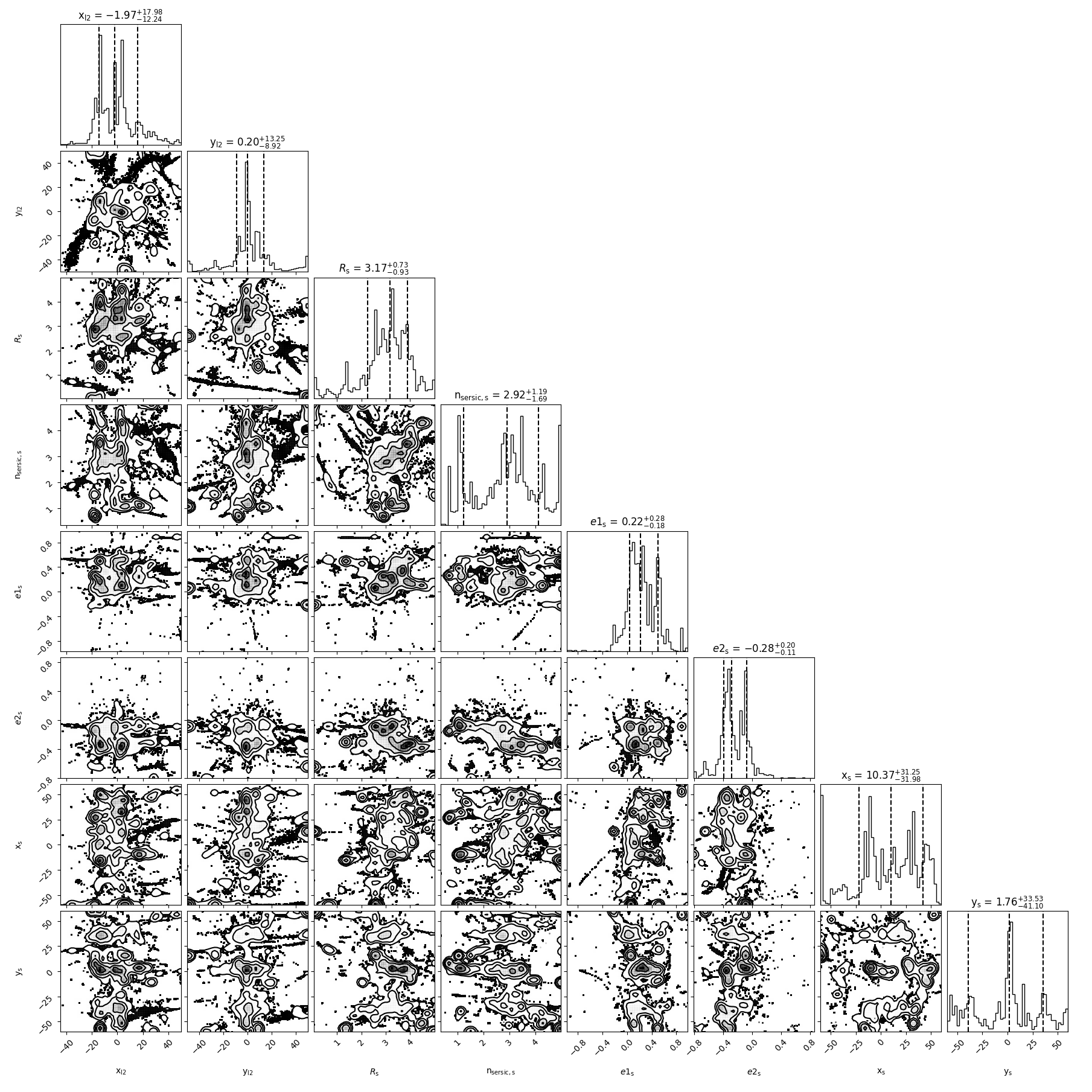}
    \caption{Posterior distribution of MCMC chains for the remaining 8 parameters. }
    \label{full_posterior_2}
\end{figure*}

\begin{table}[]
    \centering
    \caption{Full list of lensing priors}
    \begin{tabular}{c|c|c}
        
        parameter & range & unit \\
        \hline
        $\theta_{\rm{E, l1}}$ & [2, 1000] & mas \\
        e1$_{\rm{l1}}$ & [-5, 5] & -- \\
        e2$_{\rm{l1}}$ & [-5, 5] & -- \\
        x$_{\rm{l1}}$ & [-50, 50] & mas \\
        y$_{\rm{l1}}$ & [-50, 50] & mas \\

        $\theta_{\rm{E, l2}}$ & [0, 20] & mas \\
        e1$_{\rm{l2}}$ & [-5, 5] & -- \\
        e2$_{\rm{l2}}$ & [-5, 5] & -- \\
        x$_{\rm{l2}}$ & [-50, 50] & mas \\
        y$_{\rm{l2}}$ & [-50, 50] & mas \\

        R$_{\rm{s}}$ & [0, 5] & mas \\
        n$_{\rm{sersic, s}}$ & [0.25, 5] & -- \\
        e1$_{\rm{s}}$ & [-1, 1] & -- \\
        e2$_{\rm{s}}$ & [-1, 1] & -- \\
        x$_{\rm{s}}$ & [-60, 60] & mas \\
        y$_{\rm{s}}$ & [-60, 60] & mas \\
    \end{tabular}
    \label{Full_priors_lensing}
\end{table}

\end{appendix}
\clearpage
% --------------------------------------------x----------------
%\usepackage[style=authoryear]{biblatex}
%\bibliographystyle{abbrvnat}
%\bibliography{1413}
%\usepackage[backend=biber, style=authoryear, natbib=true]{biblatex}
%\addbibresource{1413.bib}
\printbibliography

\end{document}